\documentclass[11pt]{article}
\usepackage[utf8]{inputenc}
\usepackage[T1]{fontenc}
\usepackage{amsmath,amssymb,amsfonts,amsthm,mathtools}
\usepackage[tt=false, type1=true]{libertine}
\usepackage[varqu]{zi4}
\usepackage[libertine]{newtxmath}
\usepackage[margin=1in]{geometry}
\usepackage{microtype,parskip}
\usepackage{placeins}
\usepackage{float}
\usepackage{graphicx,xcolor}
\definecolor{ink}{HTML}{173F52}
\definecolor{link}{HTML}{005A78}
\definecolor{pale}{HTML}{E7EFF2}
\definecolor{ForestGreen}{rgb}{0.1333,0.5451,0.1333}
\definecolor{DarkRed}{rgb}{0.65,0,0}
\usepackage{enumitem,booktabs}
\usepackage[ruled,vlined,noend]{algorithm2e}
\SetAlgoNoLine
\DontPrintSemicolon
\LinesNumbered
\SetKw{Continue}{continue}
\SetKwComment{AlgoComment}{\textcolor{link}{\normalfont// }}{}
\SetCommentSty{AlgoCommentStyle}

\usepackage{tikz}
\usetikzlibrary{arrows.meta,positioning,decorations.pathreplacing,patterns}
\definecolor{figureaccent}{HTML}{8D4819}
\tikzset{
  paper diagram/.style={font=\small,line cap=round,line join=round},
  paper edge/.style={draw=black!75,line width=.75pt},
  paper arrow/.style={paper edge,-{Latex[length=1.8mm,width=1.25mm]}},
  paper guide/.style={draw=black!48,line width=.6pt,dash pattern=on 2pt off 1.5pt},
  paper blue/.style={draw=link,line width=1.15pt},
  paper dashed accent/.style={draw=figureaccent,line width=1.05pt,dash pattern=on 3.5pt off 2pt},
  paper interval/.style={line width=2.2pt},
  paper vertex/.style={circle,draw=black!65,fill=white,inner sep=0pt,minimum size=2.1mm},
  paper marked vertex/.style={paper vertex,draw=figureaccent,fill=figureaccent!20,line width=.65pt},
  paper dot/.style={circle,fill=black!65,inner sep=0pt,minimum size=1.35mm},
  paper terminal/.style={draw=ink,fill=ink,inner sep=0pt,minimum size=2mm}
}

\usepackage[
  colorlinks=true,
  linkcolor=DarkRed,
  citecolor=ForestGreen,
  filecolor=magenta,
  urlcolor=cyan,
  linktocpage=true,
  bookmarks=true,
  bookmarksopen=true,
  bookmarksnumbered=true,
  pdftitle={A 1.94281-Approximation for k-MST},
  pdfauthor={Iman Gholami, MohammadTaghi Hajiaghayi, Peyman Jabbarzade, Mohammad Mahdavi, Changki Yun}
]{hyperref}
\usepackage{aliascnt}
\usepackage[nameinlink]{cleveref}
\usepackage{csquotes}
\usepackage{xurl}
\theoremstyle{plain}
\newtheorem{theorem}{Theorem}
\newaliascnt{lemma}{theorem}
\newtheorem{lemma}[lemma]{Lemma}
\aliascntresetthe{lemma}
\newaliascnt{proposition}{theorem}

\aliascntresetthe{proposition}
\newaliascnt{claim}{theorem}

\aliascntresetthe{claim}
\newaliascnt{corollary}{theorem}
\newtheorem{corollary}[corollary]{Corollary}
\aliascntresetthe{corollary}
\theoremstyle{definition}
\newaliascnt{definition}{theorem}
\newtheorem{definition}[definition]{Definition}
\aliascntresetthe{definition}
\crefname{lemma}{Lemma}{Lemmas}
\crefname{proposition}{Proposition}{Propositions}
\crefname{claim}{Claim}{Claims}
\crefname{corollary}{Corollary}{Corollaries}
\crefname{definition}{Definition}{Definitions}

\theoremstyle{plain}
\newtheorem{innerrestatedthm}{Theorem}
\makeatletter
\@ifundefined{theHinnerrestatedthm}{}{}
\makeatother
\newenvironment{restatedtheorem}[2][]{%
  \renewcommand\theinnerrestatedthm{\ref*{#2}}%
  \if\relax\detokenize{#1}\relax
    \innerrestatedthm
  \else
    \innerrestatedthm[#1]%
  \fi
}{%
  \endinnerrestatedthm
}
\crefname{algocf}{Algorithm}{Algorithms}
\Crefname{algocf}{Algorithm}{Algorithms}

\newcommand{\OPT}{\mathrm{OPT}}
\DeclareMathOperator{\st}{st}
\DeclareMathOperator{\cl}{cl}
\newcommand{\cD}{\mathcal{D}}
\newcommand{\cH}{\mathcal{H}}
\newcommand{\dd}{\,\mathrm{d}}
\newcommand{\E}{\mathbb{E}}

\newcommand{\prizeIneq}{%
  c(H)\le 2\bigl(p(H)-p(O)+(1-\kappa)c(O)\bigr)%
}

\newcommand{\thmMainBody}{%
There is a deterministic polynomial-time $1.94281$-approximation
algorithm for $k$-MST on connected undirected graphs with nonnegative
rational edge costs. More generally, for every fixed $\delta>0$,
there is a deterministic polynomial-time
$(1+2\sqrt{2}/3+\delta)$-approximation algorithm.
For every $1\le k\le |V|$, each algorithm returns a tree on exactly
$k$ vertices in the input graph. Its running time is polynomial in
the total binary input length for fixed accuracy parameters.%
}

\newcommand{\thmPrizeBody}{%
Fix a rational $\kappa$ with $0<\kappa<3/2-\sqrt{2}$.
Let $G=(V,E)$ be a connected undirected graph with nonnegative rational
edge costs $c$, a distinguished root $r\in V$, and nonnegative rational
vertex prizes $p$ satisfying $p_r=0$. There is a deterministic
polynomial-time algorithm that returns a rooted tree $H$ in $G$ such
that every rooted tree $O$ in $G$ satisfies
\begin{equation*}
  \prizeIneq.
\end{equation*}
Here polynomial time is measured in the total binary input length for
fixed $\kappa$.%
}

\newcommand{\thmReductionBody}{%
Fix a rational saving parameter $\kappa\in(0,1/2)$, set $d=\kappa/3$,
and fix a rational accuracy parameter $\eta\in(0,d/10)$. Suppose a
deterministic polynomial-time subroutine returns, on every rooted
prize-collecting instance, a rooted tree satisfying the inequality in
\Cref{thm:prize} for this value of $\kappa$. Then there is a
deterministic polynomial-time algorithm for $k$-MST on connected
undirected graphs with nonnegative rational edge costs and
$1\le k\le |V|$ whose approximation ratio is
\begin{equation*}
  2-\frac{2\kappa}{3}+20\eta.
\end{equation*}
The algorithm returns a tree on exactly $k$ vertices in the input
graph, runs in time polynomial in the total binary input length for
fixed $\kappa$ and $\eta$, and invokes the prize-collecting subroutine
at most once per guess.%
}

\title{A 1.94281-Approximation for $k$-MST}
\author{
  Iman Gholami\qquad
  MohammadTaghi Hajiaghayi\qquad
  Peyman Jabbarzade\\
  Mohammad Mahdavi\qquad
  Changki Yun\\[1.5ex]
  {\normalsize University of Maryland, College Park}
}
\date{}

\begin{document}
\maketitle
\begingroup
\renewcommand{\thefootnote}{}
\begin{NoHyper}
\footnotetext{\raggedright \texttt{igholami@umd.edu}, \texttt{hajiagha@cs.umd.edu}, \texttt{peymanj@umd.edu}, \texttt{mahdavi@umd.edu}, \texttt{ckyun@umd.edu}.}
\end{NoHyper}
\endgroup

\begin{abstract}
The $k$-minimum spanning tree problem ($k$-MST) asks for a minimum-cost
tree on exactly $k$ vertices of an edge-weighted graph. We give a
deterministic polynomial-time $1.94281$-approximation for connected
undirected graphs with nonnegative rational edge costs.

The algorithm uses past component growth to pay for new connections.
It then varies a common vertex budget and reuses a single purchased
tree to preserve part of the saving while adjusting the output to
exactly $k$ vertices.
\end{abstract}

\newpage

\section{Introduction}\label{sec:intro}

The $k$-minimum spanning tree problem, or $k$-MST, combines vertex
selection with network connectivity. The input is a connected undirected
graph $G=(V,E)$ with nonnegative rational edge costs $c_e$ and an
integer \emph{quota} $k$. The quota satisfies $1\le k\le n$, where
$n=|V|$. The goal is to find a
minimum-cost tree in $G$ containing at least $k$ vertices. Because edge
costs are nonnegative, repeatedly deleting leaves from any tree on more
than $k$ vertices produces a subtree on exactly $k$ vertices without
increasing its cost. The optimal values of the at-least-$k$ and
exact-$k$ formulations therefore coincide, and our algorithm returns a
tree on exactly $k$ vertices in $G$.

Ravi, Sundaram, Marathe, Rosenkrantz, and Ravi~\cite[Theorems~2.1 and~3.1]{RSMRR}
showed that deciding whether a $k$-vertex tree meets a cost budget is
$\mathrm{NP}$-complete. Their reduction starts from graph Steiner tree,
which minimizes the cost of a tree connecting all designated terminals.
They credited an independent hardness proof to Lozovanu and Zelikovsky
and gave a $2\sqrt{k}$-approximation (SODA~1994). Awerbuch, Azar, Blum, and
Vempala~\cite{AABV} reached $O(\log^2 k)$ (STOC~1995), followed by an
$O(\log k)$-approximation by Rajagopalan and Vazirani, as reported by
Chudak, Roughgarden, and Williamson~\cite[Section~1]{CRW}.

The first constant factors came for rooted $k$-MST, which requires
a designated vertex in the tree. Blum, Ravi, and Vempala~\cite{BRV}
achieved a factor of $17$ (STOC~1996), and Garg~\cite{Garg96} reached
$5$ and then $3$ (FOCS~1996). Trying each vertex as the root and keeping
the cheapest tree transfers any rooted guarantee to the unrooted problem.
Arya and Ramesh~\cite{AR} improved the unrooted factor to $2.5$ by
contracting a guessed edge of an optimum tree (1998). Arora and
Karakostas~\cite{AK} reached $2+\epsilon$ for rooted $k$-MST for every
fixed $\epsilon>0$ (SODA~2000).

Chudak, Roughgarden, and Williamson~\cite{CRW} analyzed the
$5$-approximation through a Lagrangian relaxation that replaces the
quota with a common penalty for each omitted vertex (2004).
Garg~\cite{Garg} reached factor $2$ for $k$-MST (STOC~2005) by
developing the growth and pruning method of Goemans and
Williamson~\cite{GW}. In that method, one starts with singleton
components and uses the common penalty as a growth budget, called the
\emph{price}. A growing component adds load to every edge with one
endpoint inside it. When an edge joining two components becomes
\emph{tight}, meaning its load reaches its cost, it merges the
components and pools their remaining funds. Pruning deletes pendant subtrees whose components exhausted
their funds. When the common price changes, the pruned tree's vertex
count can jump across $k$. Garg's algorithm handles these jumps,
and Breen, Mirka, Wang, and Williamson~\cite[Sections~3, 5, and~6 in the
full version]{BMWW} reconstructed the growth, pruning, and tie handling
(SOSA~2023).

\subsection{Main results}

We use past component growth to pay for new connections and retain
part of the saving when the pruned tree's size jumps across $k$.

\begin{theorem}\label{thm:main}
\thmMainBody
\end{theorem}

The limit $1+2\sqrt{2}/3$ is approximately $1.94280904$. Positive slack
$\delta$ permits rational parameter choices and covers the errors from
rounding edge costs, guessing the optimum, making connections, and
adjusting the tree size.
The polynomial may depend on the accuracy parameters.
\Cref{sec:parameters} gives the explicit rational choices
that certify $1.94281$.

Our first building block is a guarantee for \emph{rooted
prize-collecting Steiner tree} (PCST). A rooted tree must contain
the designated root $r$. Its objective is the edge cost plus a
penalty of $p_v$ for each omitted vertex $v$.
For a tree $T$, write $c(T)$ for its edge cost and $p(T)$ for the
sum of its collected prizes. We improve the classical factor-$2$
prize comparison by discounting the comparison tree's edge cost
by a fixed rational saving parameter $\kappa$.

\begin{theorem}[Prize-collecting guarantee]\label{thm:prize}
\thmPrizeBody
\end{theorem}

When $H$ collects more prize than $O$, the difference $p(H)-p(O)$
can pay for extra edge cost in $H$. The coefficient on $c(O)$ is $2(1-\kappa)$. A PCST instance has no
size quota. The second building block is a reduction that preserves
part of the saving while meeting the quota. It compares the same $H$
with an unknown optimal $k$-vertex tree, so the guarantee must hold
for every rooted comparison tree. \Cref{sec:prizes} proves
the prize guarantee using the test of \Cref{sec:metric}.

Each guess in the reduction consists of a cost estimate and a
constant-size set of \emph{compulsory vertices} that the growth and
pruning procedures must keep. One of them serves as the root.
An accuracy parameter $\eta$ controls the losses in the reduction.

\begin{theorem}[Reduction from the prize guarantee]\label{thm:reduction}
\thmReductionBody
\end{theorem}

\Cref{sec:reduction} proves \Cref{thm:reduction}. As $\kappa$ approaches
$3/2-\sqrt{2}$ and $\eta$ goes to zero, its ratio approaches
$1+2\sqrt{2}/3$.

We also obtain a $1.93135$-approximation by exchanging two purchased
trees. For simplicity, we give the full analysis for the one-purchase
algorithm and sketch the two-tree refinement in \Cref{sec:boost-sketch}.

A Lean formalization is available at
{\hypersetup{urlcolor=link}\url{https://github.com/mo-ma/kmst-formalization}}.

\subsection{Algorithm overview}\label{sec:approach}

We combine the prize-collecting guarantee of
\Cref{thm:prize} with the one-purchase reduction of
\Cref{thm:reduction}. We first derive the
penalty form of \Cref{thm:prize}, then explain how a single
purchased tree remains useful as the price rises. Finally, we describe
how reassigning past growth yields the saving in \Cref{thm:prize}.

\paragraph{The penalty form of the prize guarantee.}
The guarantee in \Cref{thm:prize} can also be read in standard
penalty form. Assign each vertex $v\in V$ a nonnegative rational
omission penalty $\pi_v$, with $\pi_r=0$, and write
$\pi(S)=\sum_{v\in S}\pi_v$ for any subset $S\subseteq V$. Define
\begin{equation*}
  \tau=2(1-\kappa).
\end{equation*}
Apply \Cref{thm:prize} to the scaled prizes $p_v=(1-\kappa)\pi_v$.
Adding $\tau\pi(V\setminus V(H))$ to both sides of the prize comparison and
canceling $\tau\pi(V(H))$ yields
\begin{equation*}
  c(H)+\tau\pi(V\setminus V(H))
  \le \tau\bigl(c(O)+\pi(V\setminus V(O))\bigr)
\end{equation*}
for every rooted tree $O$. This is a Lagrangian-multiplier-preserving
(LMP) guarantee against the integral optimum in the convention of
K\"onemann, Sadeghian, and Sanit\`a~\cite{KSS}. As $\kappa$ approaches
$3/2-\sqrt{2}$, the LMP factor $\tau$ approaches $2\sqrt{2}-1\approx
1.8284$. The reduction uses the separate coefficient on vertex prizes
in \Cref{thm:prize}.

\paragraph{Preserving the saving while meeting the quota.}
We now outline how \Cref{alg:reduction} achieves the ratio in \Cref{thm:reduction}.
A component of zero-cost edges with at least $k$ vertices gives a
zero-cost solution. Otherwise, add edges in nondecreasing order of cost
until a component has at least $k$ vertices. The last edge cost
$\tau_k$ bounds the optimum from below, and $(k-1)\tau_k$ bounds it
from above. We use this scale to round the edge costs once to
$O(\log k)$-bit integers for fixed $\eta$.

Use the \emph{shortest-path pseudometric} of $G$ under the rounded
costs. The distance between two vertices is their least path cost,
which may be zero even for distinct vertices. Each metric edge can
be expanded to a shortest path in $G$. For the analysis, fix an optimum
metric tree $O$ on $k$ vertices and let $C=c(O)>0$ be its cost.
The algorithm tries $O(1+\eta^{-1}\log k)$ integer cost guesses $B$,
independently of the range of the input costs. Some guess satisfies
$B\le C\le(1+\eta)B$. For each cost guess the
algorithm also enumerates nonempty compulsory sets $A\subseteq V$
of constant size. For a correct guess $A\subseteq V(O)$, every vertex
of $O$ lies within distance $\rho=\eta^2 B$ of $A$. Every vertex of
degree at least three in the minimal subtree of $O$ spanning $A$ also
belongs to $A$. To see why such a constant-size set
exists, take a maximal subset of $V(O)$ with pairwise distances greater
than $\rho$ and add the branch vertices of its connecting subtree
(\Cref{sec:reduction}). The algorithm chooses
the first vertex of $A$ as root $r$ and retains only the vertices
within distance $\rho$ of $A$. Each retained vertex outside $A$
gets a designated compulsory edge to a neighbor in $A$ at distance
at most $\rho$ (\Cref{sec:ordinary}).

Let $n$ denote the number of retained vertices. In \Cref{sec:ordinary},
the ordinary primal-dual growth procedure (\Cref{alg:ordinary}) gives
each noncompulsory vertex a common initial balance $\lambda\ge 0$,
called its \emph{price}. Components grow simultaneously. A component meeting $A$ stays active for free. A component
disjoint from $A$ grows while it has positive funds, paid for by
one member at a time in a fixed order. When the accumulated growth
across an edge reaches its length, the edge becomes tight and merges
its endpoint components. After all vertices join the root component,
pruning repeatedly removes recorded inactive components attached by a
single edge and avoiding $A$.

Call the total active duration of components not containing the root
the \emph{nonroot growth} $Y_\lambda$. Define the lower bound
\begin{equation*}
  L_\lambda=Y_\lambda-\lambda(n-k).
\end{equation*}
The subtracted term bounds the total spending of the $n-k$ vertices
outside $O$. Every remaining unit of nonroot growth meets $O$ and
therefore crosses an edge of $O$, so feasible edge loads give
$L_\lambda\le C$. The contracted degree-sum bound of \Cref{sec:pruning} gives an
ordinary pruned tree of size $s$ cost at most
$2L_\lambda+2\lambda(s-k)$. The obstacle is that $s$ can jump across
$k$ as $\lambda$ varies.

Our size interpolation lemma (\Cref{lem:transition}, proved in
\Cref{sec:interpolation}) resolves such jumps deterministically even when pruned sizes are nonmonotone or events happen at the same
time. The record of a run's event and pruning decisions is its
\emph{growth trace} (\Cref{sec:continuity}). A limiting trace preserves
those decisions as the parameter tends to a boundary value. When two
endpoint sizes bracket $k$, \Cref{alg:trace-search} finds a common
parameter where the limiting traces agree on every active component
during intervals of positive length. Their inactive families and
recorded trees can differ.
\Cref{sec:interpolation} transforms one pruned tree into the other by
changing one pruning permission or one tree edge at a time. A
\emph{pruning permission} allows a specified inactive set to be omitted.
The \emph{pruning closure} is the smallest connected set containing
the required vertices that omits only unions of permitted sets
(\Cref{sec:pruning}). The insertion order of \Cref{lem:order} fills
each resulting pruning closure one vertex at a time. That order confines all exceptional inactive
leaves and omitted-vertex payments to the last inserted vertex and at
most one temporary required vertex. Their designated edges to $A$, each
of length at most $\rho$, pay for the entire error, giving an exact
$k$-vertex tree of cost at most $2L_\lambda+2\rho$.

This interpolation already beats factor $2$ whenever the lower bound
$L_\lambda$ stays below a threshold $T=(1-d)B$ for a fixed decrement
$d>0$. Otherwise, the algorithm locates a price $\mu$ with
$L_\mu\ge T$ and invokes \Cref{alg:prize} (\Cref{thm:prize}) once. To construct its prizes, assign every unit of nonroot growth at price
$\mu$ to a vertex, sending paid growth to its payer and free nonroot
growth to a compulsory vertex in its component. This defines the
\emph{assigned-growth vector} $w_\mu$ (\Cref{sec:carry}). Its root
entry is zero, and $w_\mu(S)$ is the sum of its entries over a set $S$. Calling \Cref{thm:prize} on the slightly reduced prizes
$(1-\eta)w_\mu$ returns a rooted tree $H$ with vertex set $X=V(H)$. We
buy connected pieces of $H$ and a link from each piece to $A$.
During growth these purchases are represented by zero-length edges
to $A$. The \emph{purchase bill} records the actual cost of the
pieces and their links (\Cref{sec:pieces}).

The crucial question is why this single tree $H$ remains useful as the
price rises to any $\lambda\ge\mu$. Let $Z_\lambda(X)$ be the
\emph{covered paid growth}, the total growth at price $\lambda$ of
components disjoint from $A$ that meet $X$. Let $e_\lambda=C-L_\lambda$
be the lower-bound slack. The two-price comparison (\Cref{lem:carry})
establishes
\begin{equation*}
  L_\lambda-Z_\lambda(X)\le C+e_\lambda-w_\mu(X),
\end{equation*}
and shows that adding zero-length edges from $X\setminus A$ to $A$
reduces the ordinary lower bound at $\lambda$ to at most
$L_\lambda-Z_\lambda(X)$. Both prices are compared against the same minimal subtree $P$ of $O$
spanning $A\cup(X\cap V(O))$. The compulsory components meeting $P$
contribute at least two units of load per nonroot component to edges
of $P$. The proof uses this extra load to bound the surviving growth
by $e_\lambda$. The ordering
$\lambda\ge\mu$ controls the contribution of vertices outside $O$, with
no monotonicity assumption on individual payments.

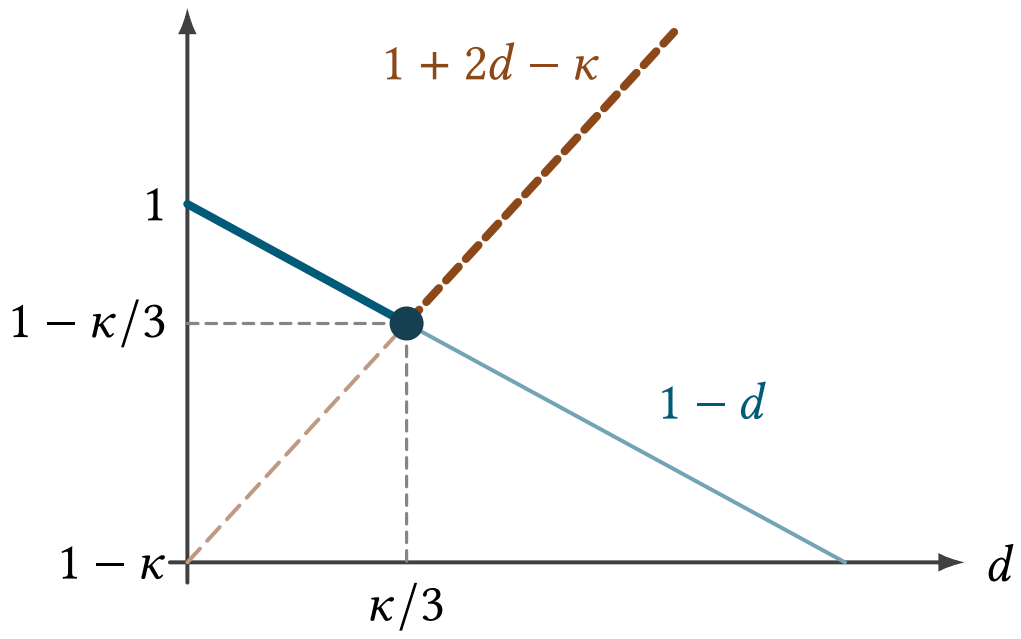
\begin{figure}[tbp]
\centering
\begin{tikzpicture}[paper diagram,x=1.45cm,y=.79cm]
 \draw[paper arrow] (0,-.17)--(0,4.65);
 \draw[paper arrow] (-.08,0)--(3.55,0) node[right]{$d$};
 \draw[paper guide] (0,2)--(1,2)--(1,0);
 \draw[paper blue,line width=.75pt,draw=link!55] (1,2)--(3,0);
 \draw[paper dashed accent,line width=.75pt,draw=figureaccent!55] (0,0)--(1,2);
 \draw[paper blue,line width=1.55pt] (0,3)--(1,2);
 \draw[paper dashed accent,line width=1.55pt] (1,2)--(2.22,4.44);
 \node[paper dot,fill=ink,minimum size=2.25mm] at (1,2) {};
 \node[left] at (0,3) {$1$};
 \node[left] at (0,2) {$1-\kappa/3$};
 \node[left] at (0,0) {$1-\kappa$};
 \node[below] at (1,0) {$\kappa/3$};
 \node[above right,text=link] at (2.05,1.03) {$1-d$};
 \node[left=5pt,text=figureaccent] at (2.1,4.2) {$1+2d-\kappa$};
\end{tikzpicture}
\caption{Leading bounds on half the cost divided by $C$ in
\Cref{thm:reduction}, before the errors in $\eta$. The solid blue line gives
the empty-purchase bound $1-d$, and the dashed orange line gives the
full-purchase bound $1+2d-\kappa$. The heavier segments trace the
larger bound. It attains its minimum $1-\kappa/3$ at the marked
intersection, where $d=\kappa/3$.}
\label{fig:balance}
\end{figure}

At every later price $\lambda\ge\mu$, the threshold determines
which graph to use. Whenever $L_\lambda\le T$, ordinary
growth without the purchase gives half-cost at most $(1-d)C$ up to
error terms in $\eta$. Whenever $L_\lambda\ge T$, both slacks
$C-L_\mu$ and $e_\lambda$ are at most $(d+\eta)C$. The two-price
comparison and the prize guarantee then bound the
augmented lower bound plus half the purchase bill by
$(1+2d-\kappa)C$ up to error terms in $\eta$. Setting
\begin{equation*}
  d=\frac{\kappa}{3}
\end{equation*}
equates the two leading half-cost bounds $1-d$ and $1+2d-\kappa$, as
shown in \Cref{fig:balance}. Accounting for rounding, guessing, linking,
and interpolation yields the factor $2-2\kappa/3+20\eta$ of
\Cref{thm:reduction}.

Finally, the algorithm must switch cleanly between the empty purchase
and the full purchase whenever $L_\lambda$ crosses $T$. We partition
$H$ into edge-disjoint connected pieces of cost below $3h$ (with
$h=\eta B$), assign each vertex of $H$ to one piece, and link each
piece to a nearest compulsory vertex at cost at most $\rho$. At a
threshold price where $L_\lambda=T$, we assign each unit of
$Z_\lambda(X)$ to a piece meeting its component. We first buy the pieces
whose assigned growth covers at least half their bill, then buy the
remaining pieces. We undo purchases in reverse order. Because partial sums of
net gains first rise and then fall, every prefix stays bounded by the
worse of the two endpoints, plus one piece bill during a continuous
edge-length switch. Since the same tree $H$ is used throughout, no
exchange between unrelated purchases is ever needed.

\paragraph{Paying for connections by reassigning past growth.}
We now outline how \Cref{alg:prize} proves \Cref{thm:prize}. Run
ordinary growth with the root $r$ as the only compulsory vertex and
with prizes $p_v$ as initial balances. At selected event times, the algorithm buys a connecting tree and
merges the components of the vertices it was chosen to connect.
For purchase $j$, denote the tree by $H_j$ and its set of designated endpoints by $E_j$. At every earlier time
$u$, the accounting also merges the groups containing those endpoints. The resulting unions are \emph{retrospective groups}
(\Cref{sec:groups}). Such a group is active at time $u$ if it
contains an active growth component.

Let $D_j>0$ be the decrease in the integral of the number of active
groups over the elapsed time caused by identifying $E_j$. Fix a
rational parameter $\alpha\in(1,2)$, permit operation $j$ only when
$c(H_j)\le\alpha D_j$ and some vertex of $E_j$ has belonged to active
groups throughout the past interval, and define the replenishment
fraction
\begin{equation*}
  \beta=1-\frac{\alpha}{2}.
\end{equation*}
Because the contracted degree-sum bound saves $2D_j$ when the
integrated active count drops by $D_j$, spending at most
$\alpha D_j$ on $H_j$ leaves an allowance of at least $2\beta D_j$. The algorithm therefore adds
$\beta D_j$ as a fresh balance to the merged component, whose future
growth is still paid by the factor-$2$ degree bound during final
pruning. Our accounting adapts Gupta and Traub's analysis of the
savings from contracting components in a timed primal-dual
algorithm~\cite[Section~3 in the full version]{GT}. We use part of
these savings to replenish the merged component's balance.

To charge this saving against an arbitrary rooted comparison tree $O$,
we maintain an explicit deterministic distribution over valid
representative histories (\Cref{sec:histories}). In each row of the
distribution, every active group has a representative whose active
times form an initial interval starting at $0$. A vertex is \emph{live} while it represents a current active
component and \emph{retired} otherwise. The nonroot vertex's
\emph{representative account} is its total representative time plus,
if it is live, the remaining balance of its component. Ordinary growth trades
balance for representative time at equal rate and leaves every account
unchanged. When operation $j$ merges past groups, \Cref{lem:net}
reassigns past representative intervals and the new bonus $\beta D_j$
together so that no vertex's expected account increases. Every account
loss occurs inside the merged component, and the losses sum to only the
\emph{net} loss $(1-\beta)D_j$ plus any balance frozen at the root.
After each update, the support reduction in \Cref{sec:prize-runtime}
keeps at most $n+1$ histories with positive probability and preserves
the expected account vector.

In each row, assign each retired vertex a label equal to its elapsed
representative time if that time is positive. Write $h(S)$ for the sum
of labels in a set $S$. For designated endpoints $E$, the
\emph{available label weight} $W(E)$ is the sum of their labels, with
a largest label subtracted when $r\notin E$ (\Cref{sec:metric}).
These labels are the input to the multiscale metric test of \Cref{lem:scale}
(\Cref{alg:metric-test} in \Cref{sec:metric}). For a fixed rational
accuracy parameter $\xi\in(0,(\alpha-1)/4)$, define
\begin{equation*}
  \gamma=\alpha-4\xi.
\end{equation*}
The test partitions labels into geometric scales, runs constant-size
direct tests within each scale, and compresses failed scales into an
adjusted pseudometric via a bounded-memory dynamic program
(\Cref{lem:distance}) that prevents double-crediting labels. If the
test is positive, it returns a tree $H_j$ of cost at most
$\alpha W(E_j)\le\alpha D_j$ and tracks a decreased distance from the
prior negative test so that $E_j$ contains a changed (and hence
always-active) label. If the test is negative, it certifies that every
tree spanning $r$ and any subset $S$ of labeled vertices has cost at
least $\gamma h(S)$.

At termination, all nonroot representatives are retired and every row
passes the negative metric test. Fix any rooted comparison tree $O$.
Let $U$ be the total balance frozen at $r$, let $D_O$ be the sum of
$D_j$ over operations whose merged component meets $O$ at selection
time, and put $X=p(O)-U$. Charging initial funds and bonuses on $O$ to edge loads of $O$, and
combining the rowwise negative tests with the expected net-loss bound
of \Cref{lem:net}, give the two complementary inequalities
\begin{equation*}
  X\le c(O)-\beta D_O
  \qquad\text{and}\qquad
  X\le \frac{c(O)}{\gamma}+(1-\beta)D_O.
\end{equation*}
Taking their convex combination with positive weights $1-\beta$ and
$\beta$ cancels $D_O$ and yields $X\le(1-\kappa)c(O)$, with the saving parameter given by
\begin{equation*}
  \kappa=\beta\left(1-\frac{1}{\gamma}\right).
\end{equation*}
Final pruning builds a rooted tree $H$ with $c(H)\le 2(p(H)-U)$.
Substituting the bound on $p(O)-U$ proves \Cref{thm:prize}. As
$\xi\to 0$ and $\alpha\to\sqrt{2}$, the saving $\kappa$ approaches
$3/2-\sqrt{2}$, driving the $k$-MST ratio of \Cref{thm:reduction} to
$1+2\sqrt{2}/3$.

\subsection{Related work}\label{sec:related}

\paragraph{Roots, terminals, and weights.}
Rooted $k$-MST requires the tree to contain a designated vertex $r$.
In $k$-Steiner tree, a tree must contain at least $k$ vertices from a
specified terminal set $R$. Both problems have exact reductions to
unrooted $k$-MST~\cite[Section~5]{BHL}. Conversely, one can solve
unrooted $k$-MST by trying each possible root and keeping the cheapest
solution, or by designating every vertex as a terminal.

\begin{corollary}\label{cor:variants}
The approximation guarantees of \Cref{thm:main} extend to rooted $k$-MST
and $k$-Steiner tree on connected undirected graphs with nonnegative
rational edge costs.
\end{corollary}
\begin{proof}
For rooted $k$-MST on $n$ vertices, attach $n$ zero-cost leaves to $r$
and raise the quota to $n+k$. Adding all new leaves extends any
rooted solution at the same cost. Conversely, a tree meeting the new
quota must contain $r$, since a tree omitting $r$ has at most
$\max\{n-1,1\}$ vertices. After removing the new leaves, at least $k$
original vertices remain. Delete nonroot leaves until exactly $k$ remain.

For $k$-Steiner tree, a single terminal suffices when $k=1$.
For $k\ge2$, attach $n$ private zero-cost leaves to each terminal
and use quota $(n+1)k$. Any feasible solution extends at the same
cost by adding the leaves of $k$ terminals. Conversely, a tree meeting
the new quota and containing $j$ original terminals has at most $n+jn$
vertices, since each included leaf needs its parent. Hence $j\ge k$.
Removing the new leaves preserves these terminals and the cost.

Both constructions have polynomial size. Applying \Cref{thm:main} and
removing the extra vertices therefore preserves the approximation ratio.
\end{proof}

Setting $k=|R|$ in $k$-Steiner tree gives graph Steiner tree.
By the reduction above and the hardness result of Chleb\'{\i}k and
Chleb\'{\i}kov\'a~\cite{CC}, $k$-MST admits no polynomial-time
$96/95$-approximation unless $\mathrm{P}=\mathrm{NP}$. Iterative randomized
rounding and local search both give $(\ln 4+\epsilon)$-approximations
for graph Steiner tree~\cite{BGRS,TZ}. Weighted quota Steiner tree,
also called partial Steiner tree, requires the tree to collect a
given total vertex weight. Terminal indicators recover $k$-Steiner
tree. For integer quotas of at least two and polynomially bounded
integer weights, private terminal leaves can represent the weights,
one per unit. For general
binary-encoded weights, the rounded-copy reduction of Bateni et
al.~\cite[Section~5]{BHL} trades a small quota loss for polynomial size.

In multiroot $k$-MST, one seeks a minimum-cost forest in which each
component containing a designated root has at least $k$ vertices.
Zhao and Xiao~\cite[Corollary~1]{ZX} gave an $(8+\epsilon)$-approximation
for every fixed $\epsilon>0$.

\paragraph{Restricted graphs and node costs.}
Mitchell~\cite[Section~4.3]{Mitchell} gave a polynomial-time approximation scheme (PTAS) for planar Euclidean
$k$-MST. For shortest-path metrics of fixed-minor-free graphs,
Cohen-Addad~\cite{CohenAddad} gave a quasi-polynomial-time approximation
scheme. For graphs excluding a fixed minor $H$,
Le~\cite[Theorems~2 and~3 and Section~6]{Le} obtained a randomized
PTAS via a stochastic embedding into graphs of treewidth
$O_H(\log n/\epsilon)$. When costs are on vertices,
Könemann, Sadeghian, and Sanità~\cite{KSS} gave an $O(\log n)$-LMP
algorithm for node-weighted PCST on general graphs. For planar graphs,
Byrka, Lewandowski, and Spoerhase~\cite{BLS} used a $3$-LMP algorithm
and tree merging to obtain a $(4+\epsilon)$-approximation for
node-weighted $k$-MST.

\paragraph{Prize collection.}
The Goemans--Williamson primal-dual algorithm gives a $2$-LMP bound
for rooted PCST. Ausiello et
al.~\cite[Theorem~40.3]{ABLM} present the LMP form of the
Goemans--Williamson bound~\cite[Theorem~4.1]{GW}.
For the edge-cost-plus-penalty objective, Archer et
al.~\cite{ABHK} obtained a factor below $1.9672$, and Ahmadi et
al.~\cite[Theorem~23 in the full version]{AH} achieved $1.7994$.
With the same order for assigning growth in both runs, adding zero-cost
edges from the root does not increase the growth assigned to any
vertex~\cite[Lemma~6 in the full version]{AH}. We extend this comparison to compulsory vertices
and compare assigned growth at one price with edge slack at higher
prices. Pedrosa and Rosado~\cite[Theorem~32 in the full version]{PR}
gave a $2$-approximation for rooted $k$-prize-collecting Steiner tree ($k$-PCST), which adds the
cardinality quota to PCST. Setting all penalties to zero gives
rooted $k$-MST, and setting $k=1$ gives rooted PCST.

\paragraph{Steiner forests.}
Steiner forest connects every specified demand pair at minimum edge
cost. Its prize-collecting variant charges a penalty for each
disconnected pair, and Steiner $k$-forest requires connecting at least
$k$ pairs. If every pair has the same endpoint, connecting a quota of
pairs requires reaching a quota of terminals from that root.
Agrawal, Klein, and Ravi~\cite{AKR} gave a primal-dual factor of $2$
for Steiner forest. Ahmadi et al. obtained a deterministic factor of
$2$ for its prize-collecting version~\cite{AGHJM25pcsf} and broke
the factor of $2$ for Steiner forest via moat growth and local
search~\cite{AGHJM25sf}. Gupta and Traub~\cite[Section~1.1 in the full
version]{GT} achieved a factor of $1.994$. Starting from $\epsilon$-extended
moat growth, they seek improvements in two ways. One uses improving
components in a timed primal-dual algorithm, and the other uses
autarkic pairs. Their analysis of component contractions motivates
our prize algorithm. For edge-weighted Steiner $k$-forest,
Chlamt{\'a}{\v c}~\cite[Theorem~1.1]{Chlamtac} gave a randomized
$n^{0.3+\epsilon}$-approximation for every fixed $\epsilon>0$.

\paragraph{Tours and budgets.}
In a complete metric, $k$-TSP minimizes the length of a tour through
at least $k$ vertices. Removing an edge gives a tree, and doubling
and shortcutting a tree gives a tour, so the tour optimum lies between
the tree optimum and twice that value. Garg~\cite{Garg} gave a direct
$2$-approximation for metric $k$-TSP. Quota TSP requires a minimum
total vertex weight~\cite[Section~40.3]{ABLM}. In prize-collecting
TSP, the objective is the length of a tour through the root plus the
penalties for unvisited vertices. Blauth, Klein, and
N{\"a}gele~\cite[Theorem~1 in the full version]{BKN} bounded this
objective by $1.599$ times the optimum of their linear programming
relaxation. Their algorithm uses tree decomposition, pruning, and
parity correction. Li~\cite[Theorem~1]{Li} improved the LP-relative
factor to $1.55576$.

Under a fixed edge budget, Paul et al.~\cite[Theorem~4]{PFFSW} gave
a $2$-approximation for maximizing the total vertex weight visited
by a rooted tour. Their Theorem~5 gives a $2$-approximation for
maximizing the number of vertices spanned by a rooted tree under
the same budget constraint.
Disser et al.~\cite{DGKL} studied nested rooted trees under increasing
budgets. On trees, their algorithm matches the optimal prize at
budget $B$ when given $B$ plus the greatest distance from the root to
any vertex~\cite[Theorem~1]{DGKL}.

\subsection{Paper organization}
\Cref{sec:prelim} fixes the notation. \Cref{sec:ordinary} describes
ordinary growth, and \Cref{sec:interpolation} proves size interpolation.
\Cref{sec:metric} develops the metric test used to prove the
prize-collecting guarantee in \Cref{sec:prizes}.
\Cref{sec:reduction} uses these results to prove the one-purchase
reduction. \Cref{sec:parameters} verifies the explicit factor $1.94281$.

\Cref{sec:colors} gives a color-coding implementation of the metric
test whose polynomial degree is independent of the scale width.
\Cref{sec:boost-sketch} sketches how exchanging two purchased trees
improves the approximation factor to $1.93135$.

\section{Preliminaries and notation}\label{sec:prelim}

This section fixes the shared graph, metric, and complexity conventions
used throughout the paper. Section-specific notation is introduced
where it is first needed.

\begin{definition}[Graphs, additive weights, and cuts]\label{def:graph}
Unless stated otherwise, a graph $G=(V,E)$ is connected and undirected,
with nonnegative rational edge costs $c_e$ for $e\in E$. In the growth
sections we allow parallel edges and also write $\ell_e$ for edge
lengths. For a subgraph $H$ of $G$, write $V(H)$ and $E(H)$ for its
vertex and edge sets. For any vertex weight function
$f\colon V\to\mathbb{Q}_{\ge 0}$ (such as prizes $p$, payments $q$,
assigned weights $w$, or labels $h$) and any subset $S\subseteq V$,
write $f(S)=\sum_{v\in S}f_v$, and abbreviate $f(H)=f(V(H))$.
Similarly, write $c(H)=\sum_{e\in E(H)}c_e$ and
$\ell(H)=\sum_{e\in E(H)}\ell_e$. For $S\subseteq V$, let $\delta(S)$
denote the set of edges with exactly one endpoint in $S$.

\end{definition}

\begin{definition}[Shortest-path pseudometric]\label{def:shortest-path}
For a graph $G$ as in \Cref{def:graph}, the \emph{shortest-path
pseudometric} on $V$ assigns to each pair $u,v\in V$ the minimum
cost of a $u$--$v$ path in $G$. For any pseudometric $d$ on $V$ and
nonempty $B\subseteq V$, let $\st_d(B)$ be the minimum cost of a tree
spanning $B$ in the complete graph with edge lengths $d$, allowing
vertices outside $B$ as Steiner vertices.
\end{definition}

\begin{lemma}[Metric closure and exact cardinality]\label{lem:metric-closure}
Let $G=(V,E)$ be a connected undirected graph with nonnegative
rational edge costs, let $k\in\{1,\ldots,|V|\}$, and let $d$ be its
shortest-path pseudometric. Let $H$ be a connected subgraph of $G$
or of the complete graph with edge lengths $d$. In the latter case,
measure $c(H)$ using $d$. If $|V(H)|\ge k$, one can compute a tree
$S\subseteq G$ in polynomial time with $|V(S)|=k$ and $c(S)\le c(H)$.
Consequently $\OPT_G(k)=\OPT_d(k)$, where the
subscripts denote the graphs used for the two $k$-MST optima.
\end{lemma}
\begin{proof}
Shortest-path distances are rational, nonnegative, symmetric, and
zero on the diagonal. Concatenating paths gives the triangle inequality.
Distinct vertices may have distance zero. These distances and paths
can be found in polynomial time by shortest-path algorithms.

In the metric case replace each edge $uv$ of $H$ by a shortest
$u$--$v$ path $Q_{uv}$ in $G$. The union $R$ of these paths and the
vertices of $H$ is connected, $V(H)\subseteq V(R)$, and
\begin{equation*}
 c(R)\le\sum_{uv\in E(H)}c(Q_{uv})=\sum_{uv\in E(H)}d(u,v)=c(H).
\end{equation*}
The inequality uses nonnegative costs on edges shared by paths.
In the input-graph case take $R=H$. Take any spanning tree of $R$
and remove $|V(R)|-k$ leaves successively. Each removed edge has
nonnegative cost, so the resulting tree $S$ satisfies
$c(S)\le c(R)$ and $|V(S)|=k$. This gives $\OPT_G(k)\le\OPT_d(k)$.
For each edge $uv\in E$ we have $d(u,v)\le c_{uv}$, so an input
optimum gives $\OPT_d(k)\le\OPT_G(k)$.
\end{proof}

\begin{definition}[Laminar family]\label{def:laminar}
A family $\mathcal{F}$ of subsets of $V$ is \emph{laminar} if for every
pair $S_1,S_2\in\mathcal{F}$, either $S_1\cap S_2=\varnothing$,
$S_1\subseteq S_2$, or $S_2\subseteq S_1$.
\end{definition}

\begin{definition}[Running time]\label{def:runtime}
The algorithms proved here are deterministic and use exact rational
arithmetic. For fixed accuracy parameters, polynomial running time means
time polynomial in the total binary input length. That length counts
the encoding of the graph, its rational edge costs (and rational prizes
where applicable), and $k$.

\end{definition}

\section{Ordinary growth}\label{sec:ordinary}

We define the growth procedure and bound the length of the pruned tree.
We also record the growth assigned to individual vertices and the growth
covered by a set of vertices.

\begin{definition}[Ordinary growth instance]\label{def:growth-instance}
Fix a connected undirected graph with vertex set $V$
and let $n$ denote its number of vertices. Each edge $e$ has a nonnegative
rational length $\ell_e$. The length of a tree is the sum of its edge lengths.
Parallel edges are allowed. A nonempty set $A$ consists of compulsory
vertices, and a root $r$ is chosen in $A$. The quota $k$ is an integer between
the number of compulsory vertices and $n$, inclusive.

Fix a nonnegative rational number $\rho$ that bounds the designated edge lengths. For each vertex outside $A$, choose a direct edge of length at most
$\rho$ to a vertex in $A$. Call this its \emph{designated compulsory
edge}.
\end{definition}

\subsection{The growth rule}

\begin{definition}[Ordinary growth]\label{def:growth}
The price $\lambda$ is a nonnegative rational number. Each vertex outside
$A$ receives this amount of initial funds. Fix orders on the vertices and
edges once and for all. Each vertex starts in its own component, and a
component is \emph{active} when it meets $A$ or has positive remaining
funds. Otherwise it is \emph{inactive}.
For every component $S$ that occurs, the nonnegative variable $y_S$ records
its total active duration. During an interval of duration $t$ with unchanged
components, each active component increases its variable by $t$.

An active component disjoint from $A$ pays for this growth at unit rate.
Its payer is the first member with remaining funds in the fixed vertex
order. When that member's funds are exhausted, the next eligible member
becomes the payer. A component meeting $A$ grows without payment and
permanently freezes all funds that it contains. Pooling funds on a merger
means making all unfrozen members available in the same fixed order.

For a vertex set $S$, let $\delta(S)$ denote the edges with exactly one
endpoint in $S$. The \emph{load} of an edge is the sum of the variables
whose cuts contain it. An edge is \emph{tight} when its load reaches its
length. As soon as a tight edge joins two different components, record
that edge and merge the components. Exhaustion makes a component disjoint
from $A$ inactive until a later merger provides it with funds or joins it
to a compulsory component. The appearance of a tight edge between components and the exhaustion of
a payer's funds are the \emph{growth events}. At each event time, complete
all tight mergers before advancing time. Use the fixed edge order to
resolve ties, including those from zero-length edges at time zero.

For each vertex $v$, let $q_v$ be its total payment, zero for compulsory
vertices. For a set or tree, let $q$ of that set or tree be the sum of
its vertex payments.
\end{definition}

\begin{algorithm}[H]
\caption{Ordinary growth at a fixed price}
\label{alg:ordinary}
\KwIn{Graph with edge lengths $\ell$, compulsory set $A$ with root $r$, price $\lambda$, and protected vertices. In an ordinary run the protected set is $A$.}
\KwOut{Pruned tree, growth variables, individual payments, and recorded inactive sets.}
Give each noncompulsory vertex $\lambda$ funds. Start with singleton components, zero growth, and no recorded edges\;
\Repeat{all vertices belong to the root component}{
  Complete all tight mergers in the fixed edge order\;
  Freeze funds in components meeting $A$. Identify the next payer in each remaining component with funds\;
  \If{a component still avoids the root}{
    Advance to the next edge-tightening or payer-exhaustion event\;
    Record all components inactive throughout this positive interval\;
    Update the growth variables and individual balances\;
  }
}
Let $F$ be the tree of recorded edges\;
\While{a remaining part of a recorded inactive component has one incident edge and contains no protected vertex}{
  Delete that part and its incident edge from $F$\;
}
\Return the remaining tree, growth, payments, and recorded inactive sets\;
\end{algorithm}

\begin{lemma}[Properties of ordinary growth]\label{lem:growth}
Consider ordinary growth on a connected graph with nonnegative
edge lengths and compulsory set $A$. Suppose each vertex outside $A$
has a designated edge of length at most $\rho$ to $A$.
\begin{enumerate}[label=(\alph*)]
\item The run terminates with a recorded spanning tree $F$. Every growth component
induces a subtree of $F$, and the family of these components is
laminar.
\item If $g_e(t)$ denotes the load on edge $e$ at time $t$, then
$0\le g_e(t)\le\ell_e$, with $g_e(t)=\ell_e$ once $e$ is recorded.
For $e=uv$ joining distinct components at $t$, let $a_v(\tau)$ be
the indicator that the component of $v$ is active at time $\tau$,
and define $a_u$ likewise. Then
\begin{equation*}
 g_e(t)=\int_0^t\bigl(a_u(\tau)+a_v(\tau)\bigr)\dd\tau.
\end{equation*}
\item If the run lasts until time $\rho$, every component present
at time $\rho$ meets $A$. The total payments satisfy $q_v\le\rho$
for all $v\in V$.
\end{enumerate}
\end{lemma}
\begin{proof}
\begin{enumerate}[label=(\alph*)]
\item The root component is always active, so connectedness guarantees finite
termination. Each merger records one edge between different components, so
the recorded edges form a spanning tree $F$. Every component that appeared
during the run induces a connected subtree of $F$. Components only merge,
so their family is laminar by \Cref{def:laminar}.
\item An edge load cannot exceed its length because an edge joins its two
components as soon as it becomes tight. We refer to this property as
\emph{edge-load feasibility}. A recorded edge remains tight
because subsequent growth is on sets containing either both of its endpoints
or neither. If the endpoints of $e$ are in distinct components at
time $t$, they have been distinct throughout $[0,t)$ because
components only merge. Each active endpoint contributes one unit
of load per unit time, so integrating the two indicators gives
the formula for $g_e(t)$.
\item Every component meets $A$ by time $\rho$ if the run lasts that long. Indeed, until a vertex joins the component of its designated
compulsory neighbor, the edge to that neighbor gains load at rate at least
one. Its length is at most $\rho$, so the endpoints must have merged by
that time. Consequently each vertex pays at most $\rho$: it pays at rate
at most one and ceases paying once it meets $A$.
\end{enumerate}
\end{proof}

\subsection{Pruning and bounds}\label{sec:pruning}

Ordinary growth records a spanning tree. Removing pendant parts of
exhausted components gives the pruned tree, whose length we bound in
terms of the same growth that yields the quota lower bound.

\begin{definition}[Pruning and pruning closure]\label{def:pruning}
Let $F$ be a tree and let $\cD$ be a laminar family of connected
vertex sets. In an ordinary run, $\cD$ consists of the components
inactive during a positive interval. Fix a nonempty requirement set $Z$.
A connected superset of $Z$ is \emph{closed} if its complement is a union
of members of $\cD$. The \emph{pruning closure} $\cl_F(Z)$ is the
least closed superset of $Z$. Pruning deletes the remaining part of
any member of $\cD$ that has exactly one edge leaving it in the
current tree and avoids $Z$.
\end{definition}

\begin{lemma}[Pruning finds the closure]\label{lem:pruning-closure}
Let $F$ be a tree, let $\cD$ be a laminar family of connected
vertex sets, and let $Z$ be a nonempty set of required vertices.
Let $\mathcal K$ consist of all $R\supseteq Z$ for which $F[R]$
is connected and $V(F)\setminus R$ is a union of members of $\cD$.
Every maximal pruning sequence with permissions $\cD$ and
requirements $Z$ returns the vertex set
$\cl_F(Z)=\bigcap_{R\in\mathcal K}R\in\mathcal K$.
For an ordinary run with root $r$ and compulsory set $A$,
$\cl_F(\{r\})=\cl_F(A)$.
\end{lemma}
\begin{proof}
A nonempty intersection of subtrees of a tree is connected. Each pruning
deletion thus removes a connected part attached by a single edge, and
the remaining subtree is connected and contains $Z$. The least closed
set exists because the intersection of connected subtrees containing
$Z$ is connected and its complement is again a union of members of
$\cD$.

Pruning while protecting $Z$ produces this least set. For one direction,
suppose a permissible deletion met the least closed superset. Its intersection
with that superset could also be removed: connectedness is preserved, $Z$
is untouched, and adding the deleted member of $\cD$ to the complement
preserves closedness. This contradicts minimality. Hence pruning never
removes a vertex of the least set. For the other direction, partition the
complement of the least set into maximal, and therefore disjoint, members
of $\cD$. If the current tree is larger than the least set, contract the
least set and its nonempty intersections with those members. The resulting
tree has a leaf distinct from the contracted least set, and the corresponding
member permits another deletion. This proves the characterization and
shows that the final set is independent of the pruning order. In an ordinary
run every member of $\cD$ avoids $A$ by \Cref{def:growth}, so
protecting just $r$ or protecting all of $A$ gives the same result.
\end{proof}

\begin{definition}[Nonroot growth and quota lower bound]\label{def:ordinary-bound}
Let $Y$ denote the nonroot growth, the total active duration of
components that do not contain the root. Subtract the maximum initial
funds of the $n-k$ omitted vertices to define the lower bound $L$.
\begin{equation*}
 Y=\sum_{S:\,r\notin S}y_S,\qquad
 L=Y-\lambda(n-k).
\end{equation*}
For a tree $O$ containing $A$ on exactly $k$ vertices, let $Y_O$ be the
nonroot growth of components that meet $O$:
\begin{equation*}
 Y_O=\sum_{S:\,r\notin S,\ S\cap V(O)\ne\varnothing}y_S.
\end{equation*}
\end{definition}

\begin{lemma}[Ordinary lower bound]\label{lem:ordinary-lower}
In an ordinary run with compulsory set $A$ and quota $k$, let $L$
be the quota lower bound. For any tree $O$ on exactly $k$ vertices
containing $A$, the nonroot growth meeting $O$ satisfies
\begin{equation*}
 L\le Y_O\le\ell(O),\qquad
 L\le q(O)\quad\text{when the root is the only compulsory vertex}.
\end{equation*}
Here $q(O)$ is the total payment by vertices of $O$.
\end{lemma}
\begin{proof}
Put $U=V\setminus V(O)$ and
$\mathcal S_O=\{S:r\notin S,\ S\cap V(O)\ne\varnothing\}$ for the
growth components contributing to $Y_O$. A component disjoint from
$O$ is disjoint from $A$ and spends only funds of vertices in $U$.
Thus $Y-Y_O\le q(U)\le\lambda|U|=\lambda(n-k)$, which gives
$L\le Y_O$. For each $S\in\mathcal S_O$, a path in $O$ from
$S\cap V(O)$ to $r$ crosses $\delta(S)$. Hence
\begin{align*}
 Y_O
 &\le\sum_{S\in\mathcal S_O}y_S|\delta(S)\cap E(O)|\\
 &\le\sum_{e\in E(O)}\sum_{S:e\in\delta(S)}y_S
 \le\ell(O),
\end{align*}
where the last inequality is \Cref{lem:growth}(b).
If $A=\{r\}$, then $Y=q(V)$ because every nonroot component pays.
It follows that $L=q(O)+q(U)-\lambda|U|\le q(O)$.
\end{proof}

\begin{lemma}[Pruned tree cost]\label{lem:pruned-cost}
In an ordinary run at price $\lambda$ and quota $k$, if the pruned
tree $T$ has $s$ vertices and the quota lower bound is $L$, then
\begin{equation*}
 \ell(T)\le 2L+2\lambda(s-k).
\end{equation*}
\end{lemma}
\begin{proof}
At time $t$, contract the nonempty intersections of $T$ with the
growth components. Each intersection is connected, since it is the
intersection of two subtrees of the recorded tree. Let $a(t)$ and
$i(t)$ be the numbers of active and inactive nodes in the resulting
tree. Every inactive node has degree at least two by the pruning
rule, since it avoids $A$. Thus the sum of active degrees is at most
\begin{equation*}
 2\bigl(a(t)+i(t)-1\bigr)-2i(t)=2\bigl(a(t)-1\bigr).
\end{equation*}
The left-hand degree sum is the total load rate on $E(T)$.
The edges of $T$ are tight by \Cref{lem:growth}(b). Consequently,
integrating through the end of the run gives
$\ell(T)\le 2\int(a(t)-1)\dd t$.

By \Cref{lem:pruning-closure}, each vertex outside $T$ lies in an
exhausted component contained in $V\setminus V(T)$. Its entire
payment $\lambda$ occurred inside that component, so none contributes
to $\int(a(t)-1)\dd t$. The root is active and meets $T$, so
that integral counts only nonroot growth. This gives
\begin{equation*}
 \ell(T)\le 2\int(a(t)-1)\dd t
 \le 2\bigl(Y-\lambda(n-s)\bigr)
 =2L+2\lambda(s-k).
\end{equation*}
\end{proof}

\subsection{Assigned and covered growth}

Two uses of the growth data will be needed. Assigning it to vertices
gives prizes for a purchase. Measuring the paid growth that meets a set
bounds how much growth the purchase can remove.

\begin{definition}[Assigned and covered growth]\label{def:assigned-growth}
Run ordinary growth at a rational price $\lambda$.
Subscripts indicate the price of a run. For a vertex set $I$, let
$Z_\lambda(I)$ be its \emph{covered paid growth}, the total growth
of active components disjoint from $A$ that meet $I$.

We also assign growth to individual vertices. For components disjoint from
$A$, use their actual payments. Assign the growth of a nonroot component
meeting $A$ to its first compulsory vertex in the fixed order. Let
$w_\lambda$ be the resulting \emph{assigned-growth vector}, extended to vertex sets
and to the vertex sets of trees by summation.
Its root coordinate is zero.
\end{definition}

\section{Interpolating the size}\label{sec:interpolation}

\Cref{sec:sweep} uses the size interpolation lemma
(\Cref{lem:transition}) to obtain exactly $k$ vertices when the pruned
tree's size jumps across $k$ as a price or an edge length varies.
We locate an exact parameter with limiting runs on opposite
sides of the quota, then connect their pruned trees by changes to
recorded edges and pruning permissions. Inserting vertices one at a
time reaches the quota and adds at most $2\rho$ to the cost bound.

Consider a rational affine segment of ordinary growth inputs. Along
the segment, vary either the price $\lambda$ or the lengths of
additional edges incident to $A$. The same bound $\rho$ applies to
the designated compulsory edges throughout.

\subsection{Continuity and the parameter search}\label{sec:continuity}

Discrete merger and pruning decisions can change at the parameter
where the size jumps. We record those decisions to locate the boundary
exactly and use common growth data to compare the runs on its two sides.

\begin{definition}[Heights and traces]\label{def:trace}
Keep the fixed merger and payment orders of \Cref{def:growth}.
The \emph{height} $b_v(t)$ of a vertex $v$ at time $t$ is the total
time before $t$ during which its component was active. For comparisons
of runs, continue the final root component's growth after termination.
A \emph{growth trace} records all discrete decisions of a run, including
payer changes, binary mergers, which intervals have positive length, and
pruning decisions. Its \emph{trace boundaries} are the endpoints of the
parameter interval where those decisions apply. At a point in the
closure of that interval, evaluating the trace data and retaining the
recorded tree and pruning family gives a \emph{limiting trace}.
\end{definition}

\begin{lemma}[Affine growth traces]\label{lem:trace-affine}
Suppose the price and edge lengths of an ordinary growth instance
vary rationally and affinely along a parameter segment. A fixed
growth trace has affine event times, heights, and balances. Its validity set
is an interval defined by linear comparisons. For a recorded edge,
the sum of endpoint heights is at least its length from the moment
it is recorded onwards.
\end{lemma}
\begin{proof}
A crossing edge has load equal to the sum of its endpoint heights
by \Cref{lem:growth}. A recorded edge is tight when it is recorded,
so the same sum equals its length then and cannot decrease later.
Continuing the growth of the final root component changes neither
payments nor nonroot growth.

There are at most $n-1$ mergers and $n$ payer exhaustions. Each event
increment is either a remaining individual balance or a crossing
edge's slack divided by its load rate, one or two. Within a fixed
trace these updates are affine in the parameter. The comparisons
selecting the trace, including the signs of its interval lengths
and the pruning decisions, give an interval that may have open ends
or consist of a single point. In a limiting trace some formerly
positive intervals may disappear. At the same parameter the
deterministic run is itself an admissible trace.
\end{proof}

\begin{lemma}[Common growth in limiting traces]\label{claim:continuous}
Let $\sigma_1,\sigma_2$ be two limiting traces at the same
parameter, allowing the trace of the deterministic run there. Write
$b_{i,v}(t)$ for the height of $v$ and $q_{i,v}(t)$ for its payment
up to time $t$ in $\sigma_i$. Then, for every $v$ and $t\ge0$,
\begin{equation*}
 b_{1,v}(t)=b_{2,v}(t),\qquad q_{1,v}(t)=q_{2,v}(t).
\end{equation*}
If $\mathcal A_i(t)$ is the family of active components in
$\sigma_i$, then $\mathcal A_1(t)=\mathcal A_2(t)$ for every $t$
in the interior of a positive interval of the common event subdivision.
\end{lemma}
\begin{proof}
At any time $t$, form a graph on all vertices as follows. For an edge $e$
with endpoints $u$ and $v$, include that edge whenever
\begin{equation*}
                              b_u(t)+b_v(t)\ge\ell_e.
\end{equation*}
This comparison defines the graph using accumulated active durations.
It also includes every recorded edge by \Cref{lem:trace-affine}.
On the interior of a positive interval, its components containing a
compulsory vertex or a vertex with positive remaining funds are exactly the
active components of the run.

To see this characterization, recorded edges connect every current block
and are present in the threshold graph, since their endpoint heights
already sum to at least their lengths. An edge between blocks has the sum of
its endpoint heights at most its length. Equality cannot persist inside a
positive interval if either side is active, because the sum would then
increase past the edge length. Every active noncompulsory block has a payer
with positive funds inside the interval, and every inactive block has no
funds. Thus a component of the threshold graph containing a source of
activity is precisely one active block. The same reasoning applies to a
limiting trace: take the linear inequalities defining its intervals to the
limit. The fixed payment order still determines the payer, because an
earlier eligible vertex has zero balance whenever a later one is paying.

Suppose the two traces have the same heights and balances at the start
of an interval in a common subdivision. Immediately to its right, no
positive edge slack can close instantaneously, and no positive balance can
vanish instantaneously. Since heights are nondecreasing, the threshold
graph is initially unchanged. The characterization therefore gives the
same active sets and payers in both traces, and hence the same slopes of
all heights and balances. Starting from the identical initial data and
inducting over the subdivision proves the claim.
\end{proof}

\begin{lemma}[Continuity of growth totals]\label{lem:growth-continuity}
Let $x\in[0,1]$ parameterize a rational affine segment of ordinary
growth instances on $V$. Write $q_v(x)$ for the payment of $v$,
$L(x)$ for the quota lower bound, and $Y(x)$ for the nonroot
growth. For each fixed $I\subseteq V$, let $Z_x(I)$ be the
covered paid growth and $w(x)$ the assigned-growth vector.
Then the map
\begin{equation*}
 x\longmapsto \bigl((q_v(x))_{v\in V},L(x),Y(x),Z_x(I),w(x)\bigr)
\end{equation*}
is continuous and piecewise affine.
\end{lemma}
\begin{proof}
The individual payments and $L$ agree across every boundary by
\Cref{claim:continuous}. For the total nonroot growth $Y$, integrate the
number of active components less one. The common root component is always
active. The same argument gives continuity of $Z_x(I)$ for fixed $I$,
and of $w(x)$ because compulsory assignments use the fixed rule
in \Cref{def:assigned-growth}. The
finitely many traces have affine final values by \Cref{lem:trace-affine},
and the limiting values agree.
\end{proof}

\begin{lemma}[Rational trace search]\label{lem:trace-search}
Consider a fixed number of ordinary growth runs along a rational
affine parameter segment. A predicate of their pruned sizes and
of comparisons of their quota lower bounds with rational thresholds
has opposite outcomes at the endpoints. A deterministic
polynomial-time search finds a common rational parameter with
limiting traces of both outcomes. The search may stop earlier
if a midpoint meets the application's size and cost requirements.
\end{lemma}
\begin{proof}
To run the search exactly, we first bound the binary length of each
parameter at which a trace decision can change.
Parameterize the segment by a scalar $x$ between zero and one. Let $M$ be
the total binary length of all rational affine input data, including slopes.
A common denominator of the affine data in any trace divides the product
of the input denominators times $2^{2n+2}$. Each event introduces at most
one additional division by two, which proves this denominator bound.
The absolute values of the intercepts and slopes of heights and balances
are at most $4^{2n+2}$ times the maximum of one and the absolute values
of the input affine coefficients. Each event increment uses at most
three such terms. Adding or subtracting it therefore multiplies the
current bound by at most four.
Event-time and comparison expressions require only a further polynomial
factor. Thus every trace boundary is a ratio of integers with polynomial
bit length.

For definiteness, let $J$ be the integer $100(M+n+1)^2$. The preceding
bounds imply that $J$ bounds the binary lengths of the numerator and
denominator of every boundary. For distinct boundaries $p/q$ and $p'/q'$ in lowest terms,
\begin{equation*}
 \left|\frac pq-\frac{p'}{q'}\right|
   =\frac{|pq'-p'q|}{qq'}\ge\frac{1}{qq'}\ge2^{-2J}.
\end{equation*}
Bisect an interval $[x_-,x_+]$ with different predicate values
at its endpoints. At each midpoint replace the endpoint with the
matching value, unless the procedure makes an admissible early
return. After at most $2J+1$ bisections,
$x_+-x_-<2^{-2J}$. Let $I_-$ and $I_+$ be the parameter intervals
of the two endpoint traces, including the predicate comparisons.
If their closures were disjoint, the bracket would contain the
distinct upper boundary of $I_-$ and lower boundary of $I_+$,
contrary to the separation bound. Thus
$[x_-,x_+]\cap\overline I_-\cap\overline I_+\ne\varnothing$.
Replace the strict inequalities defining the intervals by weak
inequalities and solve their intersection. The intervals are
nonempty, so the weak systems give their closures, including
singletons. Their rational intersection yields the common
parameter and both limiting traces.

The same boundary search applies when the predicate includes a comparison
of $L$ with a rational threshold, or uses the sizes of two runs at the
same parameter. Include all of their comparisons in the trace and increase
$M$ by the length of the additional input. For such a composite predicate,
do not return an exact-size midpoint unless its cost bound separately
justifies that return. Otherwise continue to the common boundary.
The number of comparisons and their bit lengths remain polynomial.
\end{proof}

\begin{algorithm}[H]
\caption{Locate a common limiting parameter}
\label{alg:trace-search}
\KwIn{Rational parameter segment, growth runs, and a predicate with opposite outcomes at the two endpoints.}
\KwOut{An admissible early exit, or a common parameter and the two limiting traces there.}
Record the affine input and the boundary-bit bound $J$ of \Cref{lem:trace-search}\;
Evaluate the two endpoint traces\;
\While{the bracket has length at least $2^{-2J}$}{
  Evaluate the midpoint trace and record its decisions and linear comparisons\;
  \If{the application permits an early exit at the midpoint}{
    \Return its result\;
  }
  Replace the endpoint with the same predicate outcome by the midpoint\;
}
Intersect the weak comparison systems of the two endpoint traces\;
\Return a rational point in their common interval and both traces at that point, retaining their original trees and pruning families\;
\end{algorithm}

\subsection{Common active sets and different inactive sets}

At the common input found by the search, the two traces agree on
active components but may have different recorded trees and inactive
sets. Fix these traces and write $F_i$ and $\cD_i$ for the recorded tree
and pruning family of trace $i$, for $i=1,2$.

\begin{lemma}[Common hierarchy]\label{lem:common-hierarchy}
Consider two limiting ordinary growth traces at a common input with
recorded trees $F_1,F_2$. All their edges are tight for the common
growth on positive intervals. The common active blocks, singletons,
and the full vertex set form a laminar family $\cH$ connected in both
trees. At each positive interval, both inactive partitions admit a
common refinement by exhausted sets of $\cH$. Each vertex of an
original or refined inactive part spent its funds inside that part
by time $\rho$, the bound on designated edge lengths.
\end{lemma}
\begin{proof}
Every edge in either tree is tight for the common positive-interval
growth. This follows by continuity of its load in the corresponding trace.
Intervals that disappear contribute zero. Every member of $\cD_i$ is
still exhausted, even when its inactive interval has disappeared. Each of
its vertices spent all of its initial funds inside that member. The
time bound of \Cref{lem:growth} also holds at a limiting trace,
since it is a weak inequality on the event times, so all these
payments occurred by time $\rho$.

Let $\cH$ consist of the common active blocks on positive intervals,
all singleton sets, and the full vertex set. This is a laminar hierarchy
of sets connected in both recorded trees. Its nonsingleton sets occur in
both binary merger hierarchies.

At each positive interval, keep the common active blocks, but refine the
remaining vertices as follows. For each inactive vertex, take the largest
earlier positive-time active block containing it, or its singleton if it
has never been active. The resulting maximal sets partition the inactive
vertices. They refine both traces' inactive partitions, since components
never split. Each such part is exhausted, and every payment of one of its
vertices occurred inside it: the earlier active block in which that payment
occurred is contained in the largest such block by laminarity. Let $\cD_*$
be the family of these inactive parts over all intervals. It is a subfamily
of $\cH$. We refer to these partitions below as the partitions with refined
inactive parts.
\end{proof}

\begin{definition}[Pruning permissions]\label{def:permission}
A \emph{pruning permission} allows a set in the family defining
the pruning closure of \Cref{def:pruning}.
\end{definition}

\begin{lemma}[Connecting two pruning closures]\label{lem:closure-chain}
For two limiting ordinary growth traces at a common input with
compulsory set $A$, a polynomial sequence of pruning-permission
changes and tight-edge exchanges connects their pruning closures
of $A$. Each change reduces to adding or removing one required
vertex in a fixed tree. The accounting partitions have the
common active blocks of the two traces. Their inactive blocks
have pruning permission, and each vertex in such a block spent
its funds inside the block by time $\rho$, the bound on
designated edge lengths. Each completed closure requires at most
two vertices in addition to $A$, and the smaller requirement set
in each insertion has at most one such extra vertex.
\end{lemma}
\begin{proof}
Use the common hierarchy and its refined inactive parts from
\Cref{lem:common-hierarchy}. We connect the two pruned trees using the
following operations. For every operation we specify a partition for the
eventual degree count. Its active blocks are always the common active blocks.
\begin{enumerate}
\item Starting from $F_i$ and $\cD_i$, add the permissions in $\cD_*$
one at a time, using trace $i$'s original partition. Then remove the
permissions outside $\cD_*$ one at a time, using the partitions with
refined inactive parts. At every stage, all inactive blocks in the partition
being used have pruning permission. Each intermediate family lies in that
side's binary merger hierarchy.
\item With exactly $\cD_*$ permitted, transform $F_1$ into $F_2$
while keeping every node of $\cH$ connected. Inside a nonsingleton node
of the hierarchy, the edges between its maximal children form a spanning
tree of those children. Insert an edge of the target spanning tree and
delete an undesired edge from its fundamental cycle. Repeating this changes
one spanning tree into the other. Do this at every hierarchy node. Every
edge used is tight, and all refined inactive parts remain connected.
\item Reverse the permission changes for the second side to recover
$F_2$ with its original family $\cD_2$.
\end{enumerate}
All hierarchies and families have polynomial size, and spanning-tree exchanges
require only polynomially many operations. Recompute the pruning closure of $A$
after each operation.

Each resulting change in size can be reduced to adding one required vertex
in a fixed tree, or to reversing such an addition. For a permission removal,
suppose deleting permission for a set $Q$ enlarges the closure. The enlarged
closure must meet $Q$. Otherwise its omitted blocks cover $Q$ without
that permission, and the original smaller closure would still be legal.
Under the old permissions, require a vertex in the intersection of $Q$
with the enlarged closure. The resulting closure is contained in the
enlarged one and can no longer omit $Q$. It is therefore legal without
permission for $Q$, so the two closures coincide.

For a single edge exchange, first require the two endpoints of the entering
edge in the first tree, adding them one at a time. In the second tree,
require the two endpoints of the leaving edge. These enlarged closures
have the same vertex set. Indeed, a connected set in the first tree
containing the entering endpoints contains the whole path between them,
including the leaving edge. It remains connected after the exchange and
contains the endpoints required in the second tree. The reverse argument
is identical, and the pruning permissions have not changed. Remove the
temporary requirements in the second tree one at a time. At any step
there are at most two temporary requirements beyond $A$. The smaller
set in each change contains at most one of these two endpoints.
\end{proof}

\subsection{Filling in a pruning closure}\label{sec:closure}

We next insert the vertices introduced by one additional requirement.
Two difficulties must be controlled together: an intermediate tree may
leave an inactive set attached by a single edge, and an omitted vertex
may have paid for growth that meets the intermediate tree. The following
ordering confines both effects to the most recently inserted vertex.

\begin{figure}[tbp]
\centering
\begin{tikzpicture}[paper diagram,x=.92cm,y=.72cm]
 \foreach \x/\state in {0/0,4.45/1,8.9/2}{
   \begin{scope}[shift={(\x,0)}]
     \draw[paper guide] (1,0)--(2,0) (2,0)--(2.72,.8) (2,0)--(2.72,-.8)--(3.45,-.8);
     \draw[paper blue] (0,0)--(1,0);
     \ifnum\state>0 \draw[paper blue] (1,0)--(2,0);\fi
     \ifnum\state>1 \draw[paper blue] (2,0)--(2.72,.8);\fi
     \node[paper terminal] at (0,0) {};
     \node[paper terminal] at (1,0) {};
     \node[below] at (0,-.09) {$r$};
     \node[below] at (1,-.09) {$a$};
     \ifnum\state=1
       \node[paper marked vertex] at (2,0) {};
     \else
       \node[paper vertex] at (2,0) {};
     \fi
     \ifnum\state=2
       \node[paper marked vertex] at (2.72,.8) {};
     \else
       \node[paper vertex] at (2.72,.8) {};
     \fi
     \node[paper dot] at (2.72,-.8) {};
     \node[paper dot] at (3.45,-.8) {};
     \node[above left,inner sep=2pt] at (2,.03) {$b$};
     \node[above] at (2.72,.94) {$z$};
     \node[below] at (2.72,-.85) {$c$};
     \node[below] at (3.45,-.85) {$d$};
     \ifnum\state=1
       \node[circle,draw=figureaccent,dashed,inner sep=0pt,minimum size=3.8mm] at (2.72,.8) {};
     \fi
   \end{scope}
 }
 \draw[paper arrow] (3.63,0)--(4.19,0);
 \draw[paper arrow] (8.08,0)--(8.64,0);
\end{tikzpicture}
\caption{One-vertex insertions in a pruning closure. The left panel
shows the initial pruning closure of $\{r,a\}$. The permitted omitted
sets are $\{b,z,c,d\}$ and $\{c,d\}$. When $z$ is required, the middle
panel inserts $b$ first to keep the tree connected. The dashed ring
marks $z$, which is still omitted and belongs to no wholly omitted
permitted set. Inserting $z$ completes the new pruning closure at
right. Orange fill marks the vertex added in each step, and solid
edges give the current tree.}
\label{fig:closure}
\end{figure}
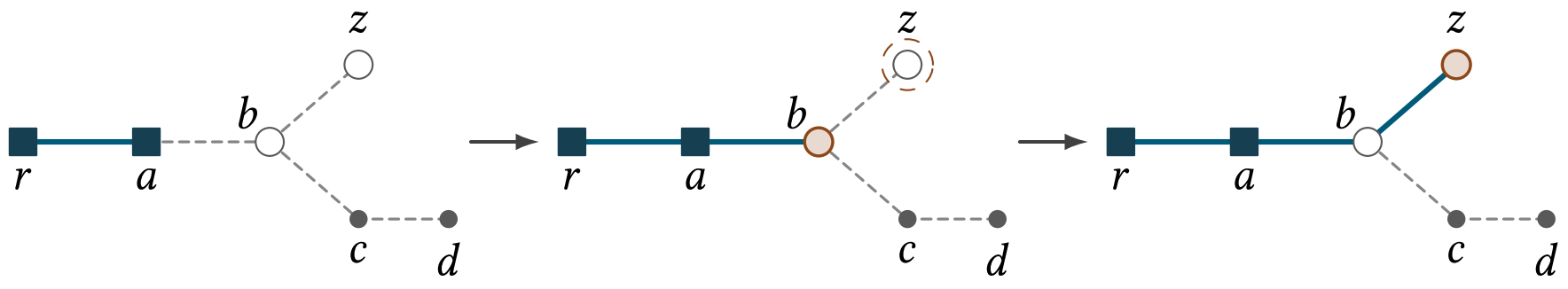

\begin{lemma}\label{lem:order}
Let $F$ be a tree with a laminar hierarchy of connected vertex
sets containing all singletons and the full vertex set. Let $\cD$
be a subfamily of the hierarchy and let $Z$ be a nonempty set of
required vertices. Its closure is the least connected superset of
$Z$ whose complement is a union of members of $\cD$.

When one requirement is added to $Z$, the vertices of the
larger closure can be added to the original closure one at a
time in polynomial time, preserving a connected current set $S$.
Let $\Omega(S)$ be the omitted vertices belonging to no wholly
omitted member of $\cD$. After each insertion, let $v$ be the
inserted vertex. The following properties hold:
\begin{enumerate}[label=(\alph*)]
\item Every member of $\cD$ that meets $S$, has exactly one boundary
edge in the induced tree $F[S]$, and avoids $Z$ contains $v$.
\item Every hierarchy node that meets both $S$ and $\Omega(S)$ contains $v$.
\end{enumerate}
\end{lemma}
\begin{proof}
We first specify an insertion, then check that the choice respects
both required properties.

\begin{enumerate}[label=(\roman*)]
\item Let $z$ be the new required vertex, and let $B$ be the closure after
requiring it. Begin with the old closure as $S$. Every vertex of $\Omega(S)$
belongs to $B$: a vertex omitted from $B$ is covered by a member of
$\cD$ disjoint from $B$, and that member is also disjoint from $S$.
Moreover, once a vertex enters $\Omega(S)$ it remains there until inserted,
because increasing $S$ cannot make an intersected set wholly omitted again.
If $\Omega(S)$ is empty and $S$ has not reached $B$, the vertex $z$ is still
missing. Otherwise $S$ would already be closed and would contain all the
new requirements, contradicting minimality of $B$.

Initially there are no sets described in either (a) or (b). Inductively,
all such sets contain the last inserted vertex and therefore form one
chain in the laminar hierarchy. If $\Omega(S)$ is nonempty, let $X$ be the
smallest hierarchy node meeting both $S$ and $\Omega(S)$. Otherwise take
$X$ to be the whole tree. We will choose a destination in $\Omega(S)$ within
$X$, or choose $z$ when $\Omega(S)$ is empty. Insert only the first vertex
outside $S$ on the path to that destination. Since both $B$ and $X$
are connected and meet $S$, this insertion lies in both sets. Store the
chosen destination whenever a member of $\cD$ is first entered.

\item To respect (a), first consider whether there is a set satisfying
that condition. If no set
satisfies (a), any proposed destination works. Otherwise let $Q$ be the
smallest set satisfying (a). If the intersection of $S$ and $X$ lies
inside $Q$, any path from $S$ to a destination in $X$ leaves $S$ at a
vertex of $Q$. In the remaining case, laminarity gives $Q$ strictly
inside $X$. Use the destination stored at the first insertion in $Q$.
We verify that it is still an admissible destination and that its path
leaves $S$ from $Q$.

Let $S_0$ be the set immediately before the first insertion in $Q$.
Then $Q$ was disjoint from $S_0$. Indeed, a member of $\cD$ avoiding
$Z$ cannot be an inactive leaf of the initial closure, and the number
of its boundary edges never decreases as the connected set grows.
Its first boundary edge is still its only one. Every intervening insertion
therefore lies inside $Q$: property (a) would otherwise have required
that insertion to create a second boundary edge. Consequently all growth
of $S$ since $S_0$ has occurred inside $Q$.

Suppose first that $\Omega(S)$ is nonempty. The assumption that the intersection
of $S$ and $X$ is not contained in $Q$ implies that $X$ already met
$S_0$. It also contained a vertex of $\Omega(S_0)$. To prove this second
assertion, suppose instead that $X$ contained no vertex of $\Omega(S_0)$.
Every current vertex of $\Omega(S)$ in $X$ was then formerly covered by a
wholly omitted member of $\cD$. Choose one
such vertex and a formerly covering member $D$. The set $D$ now meets
$S$, so it meets $Q$, where all new insertions occurred. Because $X$
met $S_0$ but $D$ did not, laminarity puts $D$ strictly inside $X$.
It meets $S$ and contains a vertex of $\Omega(S)$, contradicting the choice
of $X$ as the smallest such node.

At the first insertion in $Q$, the smallest eligible hierarchy node was
contained in $X$. The chosen destination therefore belonged to $\Omega(S_0)$
within $X$. It lay outside $Q$, since $Q$ was wholly
omitted then. It is still missing and still belongs to $\Omega(S)$, because
all intervening insertions were inside $Q$. The path to it entered $Q$
at that first insertion and still leaves the current $S$ at a vertex of
$Q$. This proves the required assertion when $\Omega(S)$ is nonempty.

If $\Omega(S)$ is empty, the stored destination must have been $z$. A stored
destination formerly in $\Omega(S_0)$ lay outside the wholly omitted $Q$,
and would still be missing and uncovered, contrary to the present case.
The vertex $z$ is still missing because $S$ has not reached $B$.
The same path argument shows that its path leaves $S$ from $Q$.
Thus the selection rule is valid in all cases.

\item The inserted vertex lies in every
previous hierarchy node described by (b), since it lies in the smallest
one. For every previous set described by (a), the path starts inside it.
The insertion either stays inside or creates a second boundary edge.
A new set described by (a) must contain the inserted vertex, because
boundary counts never decrease. Finally, consider a new hierarchy node
described by (b). If it has just begun meeting $S$, it contains the
insertion. Otherwise it contains a vertex newly entering $\Omega(S)$. A
previously wholly omitted member of $\cD$ covering that vertex has
just been entered. Since the hierarchy node already met $S$, laminarity
puts that member inside it, so it too contains the insertion. This proves
both properties.
\end{enumerate}

Each iteration inserts one vertex, and all required sets, paths, and stored
destinations can be found by scanning the polynomial-size hierarchy. The
construction is therefore polynomial and terminates at $B$.
\end{proof}

\subsection{Cost at the selected size}

Take the sequence of pruning closures from \Cref{lem:closure-chain}
with the insertion order of \Cref{lem:order}. The following bound
applies once the sequence reaches the quota.

\begin{lemma}[Cost at an intermediate closure]\label{lem:intermediate-cost}
Consider two limiting ordinary growth traces at a common input
with compulsory set $A$ and designated edge lengths at most
$\rho$. In the sequence connecting their pruning closures, let
$S$ be a completed closure or an intermediate set from the
one-vertex insertion order. If $|S|=k$ and $F$ is the current
recorded tree, then $F[S]$ has length at most $2L+2\rho$, where $L$
is the quota lower bound at the common input.
\end{lemma}
\begin{proof}
At a fixed positive time, contract the nonempty intersections of this
subtree with the accounting partition from \Cref{lem:closure-chain}. These intersections are
connected, since both sets are subtrees of the current tree. Let $a$
be the number of active nodes and let $i$ be the number of inactive leaf
nodes in the contraction. Let $m$ be the number of inactive nodes. The $m-i$ inactive
nonleaves have degree at least two, so the sum of the active
degrees is at most
\begin{equation*}
 2(a+m-1)-2(m-i)-i=2(a-1)+i .
\end{equation*}

During an insertion step, all omitted vertices lie outside the smaller
closure. By \Cref{def:pruning,lem:common-hierarchy}, they therefore
spent all of their initial funds by time $\rho$.
An active component meeting $S$ can charge an omitted vertex only when
that vertex belongs to $\Omega(S)$. Indeed, a vertex still covered by a wholly
omitted permitted set spent all its funds inside that set, which misses
$S$. By \cref{lem:order}(b), every such active component contains the
most recently inserted vertex. At any instant there can therefore be at
most one. Let $j$ be the number of these components at that time.

The integrated count of active nonroot nodes is bounded by
\begin{equation*}
             \int(a-1)\dd t
             \le Y-\lambda(n-k)+\int j\dd t.
\end{equation*}
To obtain this inequality, subtract from $Y$ all payments of the omitted
vertices. Their total is $\lambda(n-k)$. The only subtracted payments
that arose in a component meeting $S$ are paid at the rate counted by
$j$, so adding their integral restores a valid upper bound.

The inactive leaves during an insertion fall into two classes.

\begin{enumerate}
\item A leaf meeting the previous requirement set $Z$.
This set consists of $A$ and at most one temporary vertex. Since inactive
components avoid $A$, at most one inactive leaf can meet $Z$. Such a
leaf exists only before time $\rho$, so its integrated contribution is
at most $\rho$.

\item A leaf avoiding $Z$ contains the last inserted vertex $v$
by \cref{lem:order}(a). Use the designated edge from $v$ to its compulsory
neighbor. When $v$ is in such a leaf, the edge gains load at rate at least
one. When $j$ is one, the vertex $v$ is in a paying active component,
so the same edge gains load at rate two. The two kinds of event cannot
coincide. In either case the endpoints are in different components in
both limiting traces, because the component of $v$ contains no compulsory
vertex. Feasibility of the designated edge
(\Cref{def:growth-instance,lem:growth}) therefore bounds the integral of these remaining errors, with coefficient
two on $j$, by $\rho$.
\end{enumerate}

If the selected set is a completed pruning closure with at most two temporary
requirements, no omitted vertex belongs to $\Omega(S)$ and hence $j$ is
zero throughout. At most two inactive leaves can meet those requirements,
and all disappear by time $\rho$. This gives the same bound on the total
integrated error.

Every edge of the current tree is tight for the common positive-interval
growth by \Cref{lem:common-hierarchy,lem:closure-chain}. Integrating its load and using the preceding degree and payment
bounds yields
\begin{align*}
 \ell(F[S])&\le 2\bigl(Y-\lambda(n-k)\bigr)+\int(i+2j)\dd t\\
           &\le 2L+2\rho.
\end{align*}
The first inequality integrates the active-degree bound and restores the
possible omitted-vertex payments. The second substitutes the definition of
$L$ and uses the two separate error charges, each at most $\rho$.
\end{proof}

\subsection{The interpolation bound}

The common-input construction handles a jump at a parameter boundary.
The trace search locates such a boundary when the input varies along
a segment.

\begin{lemma}[Size interpolation]\label{lem:transition}
Consider ordinary growth with compulsory vertices $A$ on a rational
affine segment of prices or of additional edge lengths incident to $A$.
Suppose every vertex outside $A$ has a designated edge to $A$ of length
at most $\rho$ throughout the segment. Write $L$ for the ordinary
quota lower bound.
\begin{enumerate}[label=(\alph*)]
\item The function $L$ is continuous and piecewise affine along
the segment.
\item If the endpoint pruned sizes bracket
$k$, allowing equality, one can find a parameter and a tree containing
$A$ on exactly $k$ vertices of length at most $2L+2\rho$ there. The
computation is deterministic and polynomial in the binary input length.
\item If two limiting traces at one input have sizes bracketing $k$,
one can find a tree containing $A$ on exactly $k$ vertices of
length at most $2L+2\rho$ in deterministic time polynomial in
the binary input length.
\end{enumerate}
\end{lemma}
\begin{proof}
\begin{enumerate}[label=(\alph*)]
\item \Cref{lem:growth-continuity} gives continuity and piecewise affinity of
$L$.
\item In the segment case, apply the polynomial-time search of
\Cref{lem:trace-search}. If it finds an exact-size tree directly,
the bound follows from \Cref{lem:pruned-cost}. Otherwise, it
finds two limiting traces at a common input with sizes bracketing
$k$, so (c) applies.
\item At a common input, use \Cref{lem:closure-chain} and the insertion
order in \Cref{lem:order} to pass between the two sizes one vertex
at a time. The resulting $k$-vertex tree has the claimed cost by
\Cref{lem:intermediate-cost}. Each step takes polynomial time.
\end{enumerate}
\end{proof}

\section{Finding a cheap connection}\label{sec:metric}

The prize algorithm in \Cref{sec:prizes} uses the metric test of
\Cref{lem:scale} in two ways. A positive answer supplies a connection
whose cost is bounded by its designated labels (\Cref{lem:admissible-connection}).
A negative answer gives a lower bound on the cost of every rooted
comparison tree (\Cref{sec:rooted-comparison}). As the labels change,
we also need to ensure that a newly found connection involves a new
or changed label.

\begin{definition}[Metric test instance]\label{def:metric-test}
Let $d$ be a rational pseudometric on a finite
vertex set $V$, and let $r$ be a distinguished root. Let $n$ denote the
number of vertices. A subset of the nonroot vertices is labeled, and a
labeled vertex $v$ has a positive rational label $h_v$. For a set of
labeled vertices, write $h$ of the set for the sum of its labels.
The notation $\st_d$ is from \Cref{def:shortest-path}.
Fix rational test parameters $1<\alpha<2$ and $0<\xi<(\alpha-1)/4$.

A set of \emph{designated endpoints} consists of labeled vertices,
possibly together with the root, and contains at least two vertices.
For such a set $E$, define its \emph{available label weight} by
\begin{equation*}
 W(E)=
 \begin{cases}
 h(E\setminus\{r\}),&r\in E,\\
 h(E)-\max_{v\in E}h_v,&r\notin E.
 \end{cases}
\end{equation*}
\end{definition}

The test first considers labels whose magnitudes lie within a fixed
factor of one another. If no constant-size set admits a cheap connection,
those labels can be incorporated into a new metric by subtracting the
value of the labels collected along a walk. The main difficulty is to
prevent repeated collection of a label. A dynamic program remembers the
labels in two consecutive blocks of the walk. The analysis shows that
this limited memory is sufficient.

\subsection{Labels in a single scale}\label{sec:bucket}

We start with labels in a bounded range of magnitudes. Failure of the
tests on small sets then bounds the cost of trees with arbitrarily many
labels from that scale.

\begin{definition}[Single-scale tests]\label{def:scale}
Let $s$ and $S$ be positive rational lower and upper
bounds on all labels, with their ratio bounded by a fixed constant.
Define the integer
\begin{equation*}
 K=\left\lceil\frac{32S}{s\xi^2}\right\rceil .
\end{equation*}
The direct tests enumerate the designated endpoint sets $E$ with
at most $K$ labels, optionally including the root, and check
$\st_d(E)\le\alpha W(E)$. The reward rate at the scale is
$b=\alpha-2\xi$.
\end{definition}

\begin{lemma}[Computing direct tests]\label{lem:direct-tests}
Fix an integer $K\ge 1$. Given a rational pseudometric $d$ on
$V$ and $E\subseteq V$ with $1\le |E|\le K+1$, one can compute
$\st_d(E)$ and a tree attaining it in deterministic polynomial
time. In particular, the tests for all eligible designated endpoint
sets $E$ at one scale take deterministic polynomial time.
\end{lemma}
\begin{proof}
If $|E|=1$, the singleton tree has cost zero. For $|E|\ge2$,
start with a minimum tree spanning $E$. Delete leaves outside
$E$ and suppress degree-two vertices outside $E$. The triangle
inequality ensures that suppression does not increase cost.
If $b$ vertices outside $E$ remain, they have degree at least
three, and each vertex of $E$ has degree at least one. Hence
\begin{equation*}
 3b+|E|\le 2\bigl(b+|E|-1\bigr),\qquad b\le |E|-2 .
\end{equation*}
Enumerate the subsets of at most $|E|-2$ additional vertices
and take a minimum spanning tree on each resulting vertex set.
There are $n^{O(K)}$ choices of additional vertices and of
endpoint sets, with $n=|V|$. This proves both time bounds.
\end{proof}

\begin{lemma}[Single-scale cost bound]\label{lem:scale-cost}
Consider a single scale with labels between $s$ and $S$ and
$K=\lceil 32S/(s\xi^2)\rceil$. If all its direct tests fail, a
tree carrying labels of total weight $w$ has cost at least
$(\alpha-\xi)w-2S$. If it contains the root, its cost is at least
$bw$, where $b=\alpha-2\xi$.
\end{lemma}
\begin{proof}
Root the tree arbitrarily and assign each label to exactly one piece.
Working upwards, collect the child remainders and any local label,
closing a connected piece as soon as its assigned weight reaches
$2S/\xi$. The unclosed remainder at a vertex has smaller weight. An
individual local label has weight at most $S$. Thus each completed
piece has assigned weight less than $4S/\xi$, and the final remainder
has weight less than $2S/\xi$. These bounds follow respectively from
adding one item to a partial piece and from the stopping rule. In
particular, each piece carries fewer than $K$ assigned labels.
The pieces are edge-disjoint, although their vertex sets may meet.

For a piece of assigned weight $w'$, a failed direct test gives cost
at least $\alpha(w'-S)$, because the exempted label has weight at most
$S$. With zero or one assigned label, the same lower bound follows
from nonnegativity. For a completed piece,
\begin{equation*}
       \alpha(w'-S)\ge(\alpha-\xi)w' .
\end{equation*}
Indeed, its weight is at least $2S/\xi$, so $\xi w'$ is at least
$2S$ and hence at least $\alpha S$. For the remainder, the same
direct-test bound is at least $(\alpha-\xi)w'-2S$: subtracting the
latter expression leaves $\xi w'+(2-\alpha)S$, which is nonnegative.
Summing over the edge-disjoint pieces proves the single-scale cost bound.

For a tree containing the root, the weight coefficient $\alpha-\xi$
exceeds $b$ by $\xi$. If its weight is zero, nonnegative edge costs give
the assertion directly. If the weight is at least $2S/\xi$, this follows
from the single-scale cost bound, since the additional $\xi w$ absorbs $2S$.
For smaller weight, there are fewer than $K$ labels, and the direct
test including the root gives the stronger lower bound $\alpha w$.
\end{proof}

\begin{definition}[Attachments and walk offers]\label{def:offers}
An \emph{attachment at a vertex} $x$ is a minimum tree spanning $x$ and a
nonempty set $P$ of at most $K$ labels whose cost $c_P(x)$ is less
than $b h(P)$. Its \emph{adjusted cost} is $c_P(x)-b h(P)$. Allow
attachments at every visited vertex of a walk, including its ends,
and require their label sets to be pairwise disjoint. Write $L_0$
for the travel length plus the adjusted attachment costs, and $w$
for their total label weight. Offer ordinary travel at its original
cost and every such walk at price $F+L_0$, with $F=8S/\xi$. The new
distance $d'$ is the shortest-path distance in the graph of offers.
\end{definition}

\begin{lemma}[Attachment and walk bounds]\label{lem:walk-cost}
At a scale with upper label bound $S$ and negative direct tests,
each attachment $(x,P)$ satisfies
\begin{equation*}
 h(P)<2S/\xi,\qquad c_P(x)<4S/\xi.
\end{equation*}
A walk of total attachment weight $w$ with distinct labels has
adjusted length $L_0\ge\xi w-2S$.
\end{lemma}
\begin{proof}
For an attachment, \Cref{lem:scale-cost} and its negative
adjusted cost give
\begin{equation*}
 (\alpha-\xi)h(P)-2S\le c_P(x)<b h(P).
\end{equation*}
Since $b=\alpha-2\xi<2$, this gives $h(P)<2S/\xi$ and
$c_P(x)<4S/\xi$. For a walk, let $R$ be a spanning tree of the
union of its travel edges and attachment trees. The union is
connected and contains the credited labels of total weight $w$.
Nonnegative edge lengths give $c(R)\le L_0+bw$. Therefore
\begin{equation*}
 L_0\ge c(R)-bw\ge (\alpha-\xi-b)w-2S=\xi w-2S
\end{equation*}
by \Cref{lem:scale-cost}. This also applies to each subwalk with
distinct attachment labels.
\end{proof}

\begin{figure}[tbp]
\centering
\begin{tikzpicture}[paper diagram,x=1.2cm,y=.72cm]
 \draw[paper arrow] (-.15,0)--(8.45,0);
 \fill[pale,rounded corners=2pt] (2.48,-.32) rectangle (5.52,.32);
 \draw[paper edge] (0,0)--(8,0);
 \draw[paper blue] (2.49,0)--(5.51,0);
 \node[above=3pt,text=link] at (4,.32) {$\mathcal B$};
 \node[paper terminal,fill=white] at (0,0) {};
 \node[paper terminal,fill=white] at (8,0) {};
 \node[above=3pt] at (0,0) {$x$};
 \node[above=3pt] at (8,0) {$y$};
 \draw[paper dashed accent] (0,-.12) to[out=-35,in=180] (4,-1.66)
                             to[out=0,in=-145] (8,-.12);
 \node[paper marked vertex] at (4,-1.66) {};
 \node[below=3pt,text=figureaccent] at (4,-1.66) {$v$};
\end{tikzpicture}
\caption{Removing a repeated label from a relaxed walk. The
attachment at $x$ and the last repeating attachment at $y$ both use
the label at $v$. The positive adjusted length of the complete
block $\mathcal B$, shaded in blue, pays for the dashed orange path
through $v$.
Choosing the last repeat leaves all remaining repetitions in the
unchanged prefix.}
\label{fig:walk}
\end{figure}
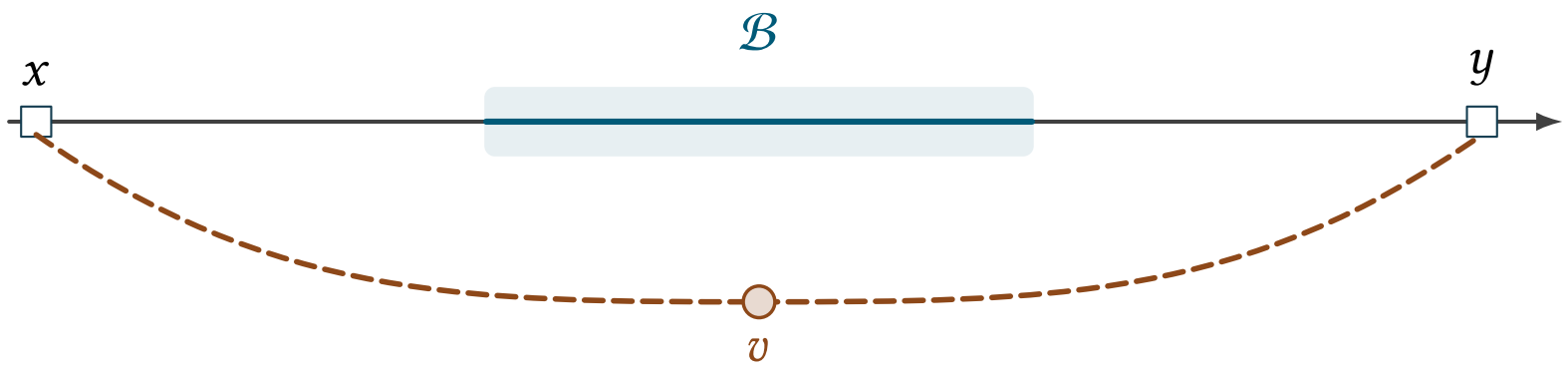

\begin{lemma}[Computing walk offers]\label{lem:offer-computation}
At a scale with negative direct tests and fixed $K$, minimum
walk offer prices and witnessing walks can be computed in
deterministic polynomial time. It suffices to check label
distinctness within any two consecutive blocks, where each block
ends at the first attachment bringing its label count to at least
$K$, unless the walk ends sooner. This relaxation preserves the
minimum adjusted walk length.
\end{lemma}

\begin{proof}
A walk with distinct attachment labels uses at most $n$ attachments.
Travel between consecutive attachment locations may be direct.
Partition the attachments into consecutive blocks, ending a block
as soon as it contains at least $K$ labels, counted with multiplicity.
Each block contains fewer than $2K$ labels, since the final
attachment contains at most $K$ labels.

Temporarily relax global distinctness. Require distinct labels
within each block and within every pair of consecutive blocks.
For each source vertex, a dynamic-programming state stores the
number of attachments used, the current vertex, and the label sets
in the preceding and current blocks. Initially the count is zero
and both sets are empty. A transition uses direct travel to an
attachment location and an attachment disjoint from both stored
sets. Add the attachment labels to the current set. Once that set
has at least $K$ labels, make it the preceding set and start an empty
current set. The stored value is the minimum adjusted length of a
walk reaching the state. Add final direct travel when evaluating
an offer to a specified destination. Since the two stored sets have
bounded size and the attachment count is at most $n$, there are
polynomially many states and transitions for fixed $K$.

To compare the minima, consider the last attachment in a relaxed walk that
repeats a label used by an earlier attachment, and choose an earlier
attachment sharing that label. Their blocks cannot be consecutive.
Between the two attachments there is consequently at least one
whole intervening block. Partition the travel edges between the
two attachment locations among that whole block, any further whole
blocks, and the two partial end blocks. Every piece is itself a
walk with distinct attachment labels. The intervening whole block
has adjusted length at least $\xi Ks-2S$ by \Cref{lem:walk-cost}.
The same bound makes every further whole block nonnegative
and each partial end block at least $-2S$. The portion to be removed
therefore has adjusted length at least
\begin{equation*}
          \xi Ks-6S\ge \frac{32S}{\xi}-6S
                          >\frac{8S}{\xi}.
\end{equation*}
The first inequality substitutes the definition of $K$. For the
strict inequality, subtract the right-hand side and use that
$\xi$ is smaller than one quarter.

Delete that portion, including its two endpoint attachments.
Connect their locations through the shared label, using the two
attachment trees. The connecting path has cost less than
$8S/\xi$ by \Cref{lem:walk-cost}. Thus the replacement
strictly decreases adjusted length. It introduces no new credited
label. Because the removed repeat was the last repeat in the walk,
every remaining repeat lies in the untouched prefix, with its
original block partition. Apply the same argument repeatedly to
that prefix. The result has globally distinct attachment labels
and no greater adjusted length. Shortening its travel directly can
only improve it further.

Every globally distinct walk is feasible for the relaxed dynamic
program, and every relaxed walk can be changed into a globally
distinct walk at no greater cost. The two minimum costs therefore
coincide. Store the transformations as witnesses, compute all
pairwise minimum offer prices, and take shortest paths to obtain
$d'$ as in \Cref{def:offers}.
\end{proof}

\begin{lemma}[Changing the metric]\label{lem:distance}
Let $d$ be a rational pseudometric on $V$. At a scale with upper
label bound $S$, reward rate $b=\alpha-2\xi$, and fixed $K$,
suppose all direct tests fail. One can construct in deterministic
polynomial time a rational pseudometric $d'$ on $V$. For fee
$F=8S/\xi$ and every nonempty vertex set $B$, the following
properties hold.
\begin{enumerate}[label=(\alph*)]
\item For every subset $X$ of the labels disjoint from $B$,
\begin{equation*}
 \st_{d'}(B)\le\st_d(B\cup X)-b h(X)+2F|B| .
\end{equation*}
When $B$ consists only of the root, the additive term may be omitted.
\item A $d'$-tree spanning $B$, of cost $c'$, can be expanded to a
$d$-tree spanning $B$ and a set $X$ of distinct labels at this scale,
with cost at most $c'+b h(X)$.
\end{enumerate}
\end{lemma}
\begin{proof}
The offers are symmetric by reversal and nonnegative by
\Cref{lem:walk-cost}, since $F>2S$. Thus $d'$ is a rational
pseudometric by \Cref{lem:metric-closure}. Its computation is
\Cref{lem:offer-computation}. We prove the two cost comparisons
separately.

\begin{enumerate}[label=(\alph*)]
\item
For property (a), first suppose that $B$ is a singleton. The left-hand
side is zero. \Cref{lem:scale-cost} gives
$\st_d(B\cup X)\ge b h(X)-2S$, and the fee allowance covers $2S$. If this singleton is the root,
the rooted lower bound $b h(X)$ proves the assertion without an
additive term.

Now suppose that $B$ contains at least two vertices. Take a minimum
tree spanning $B$ and $X$, and consider its minimal subtree spanning
$B$. Split this subtree at its vertices in $B$ and at its branching
vertices. There are at most $2|B|-3$ resulting paths, by the degree
bound for a tree whose leaves belong to $B$.

At each point of this subtree, group together all branches hanging
there and any local label in $X$. If their cost is at least $b$ times
their assigned weight, discard those branches. Their cost already
pays the desired credit. Otherwise their cost is below $b$ times their
assigned weight. \Cref{lem:scale-cost} then puts that weight
below $2S/\xi$. They therefore contain fewer than
$K$ assigned labels, and an attachment of no greater cost is
available. Assign it to one incident path. The resulting path offers
subtract the credit of every label of $X$ and pay one fee per path.
Their total cost is at most the original tree cost minus $b h(X)$
plus $F(2|B|-3)$. Since this last fee is at most $2F|B|$, taking a
spanning tree in the new metric proves (a).

\item For property (b), express each edge of the given $d'$-tree as a
sequence of offers and process those sequences outwards from a
starting vertex. Maintain a connected subgraph in the original metric
and a set of labels already credited. Ordinary travel is added
directly.

Consider a walk offer. If none of its attachment labels was previously
credited, add the whole walk and all its attachment trees. Its
additional cost is its adjusted length plus $b$ times its newly
credited weight, and is therefore covered by the offer price and
those credits.

Otherwise take the last attachment containing a previously credited
label. Discard the prefix through that attachment. The prefix has
adjusted length at least $-2S$ by \Cref{lem:walk-cost}. Reach the
attachment location from a shared label that is already connected,
using its attachment tree at cost less than $4S/\xi$. Then keep the
suffix and credit only the labels of that suffix. By the choice of
the last repeated attachment, all these suffix labels are new. The
fee covers both the connection and the discarded negative adjusted
cost, since
\begin{equation*}
                     \frac{4S}{\xi}+2S\le F .
\end{equation*}
Substitute the definition of $F$ and use that $\xi$ is smaller than
one quarter to obtain this inequality. The process therefore adds
cost at most the price of each offer plus the credits of distinct
new labels. Taking a spanning tree proves (b).

The expansion may start with any specified offer and proceed in both
directions from it, because the offers are reversible. In particular,
all labels of the first offer are credited. It may also retain a
specified nonloop edge when extracting a spanning tree. We will use
these two freedoms to preserve a changed label.
\end{enumerate}
\end{proof}

\subsection{Combining scales and preserving a changed label}

The metric change accounts for labels from one scale. We separate
successive scales by gaps to bound the fees charged to larger labels,
then shift the gaps so every label is retained in enough runs.

\begin{definition}[Levels and shifts]\label{def:level-shifts}
The level of a label $h_v>0$ is the unique integer $i$ satisfying
$2^i\le h_v<2^{i+1}$. Choose positive integers $g$ and $m$ so that
\begin{equation*}
              64\cdot 2^{-g}\le\xi^2,
              \qquad m\ge\frac{2g}{\xi}.
\end{equation*}
For each of the $m+g$ shifts, keep $m$ consecutive levels and omit
the next $g$, periodically. A kept run beginning at level $i$ is
one scale, with lower bound $2^i$ and upper bound $2^{i+m}$.
\end{definition}

\begin{lemma}[Comparing across scales]\label{lem:scale-comparison}
For the periodic shifts that keep $m$ levels and omit $g$ levels,
with $64\cdot 2^{-g}\le\xi^2$ and $m\ge 2g/\xi$, process the
nonempty scales of each shift in increasing order. Change the
metric after each failed scale test.
\begin{enumerate}[label=(\alph*)]
\item A successful test expands
to a tree of cost at most $\alpha W(E)$ for its final designated
endpoint set $E$.
\item If all shifted tests fail, every tree spanning
the root and a label set $X$ has cost at least
$(\alpha-4\xi)h(X)$.
\end{enumerate}
\end{lemma}
\begin{proof}
An empty scale makes no metric change.
\begin{enumerate}[label=(\alph*)]
\item If a direct test succeeds, expand its tree backwards through all
smaller scales by \cref{lem:distance}(b), designating every credited
label. All credited labels are smaller than the labels designated
at the successful scale, so the largest-label exemption in $W$
does not change. Each expansion pays $b$ per new label, which is
smaller than $\alpha$. The expanded tree consequently costs at most $\alpha W(E)$
for its final designated endpoint set $E$.
\item Suppose instead that every test fails. Fix a comparison tree
containing the root and a specified set $X$ of labels. For one
shift, project this tree through the scales using
\cref{lem:distance}(a). At each scale, retain as $B$ the root and
all specified labels in larger kept scales. At the last relevant
scale, $B$ consists only of the root, so there is no additive loss.
At every earlier scale, charge at most $4F$ to each larger
specified kept label. This covers the allowance $2F|B|$, since
$B$ then consists of the root and a nonempty set of such labels.

For a larger specified label at vertex $v$, the upper bounds $S$
of the smaller kept scales have sum at most
$2\cdot2^{-g}h_v$. This follows by summing a geometric series and
using the gap of $g$ omitted levels before the scale of $v$.
The total charge to this label is therefore at most
\begin{equation*}
              \frac{64\cdot2^{-g}}{\xi}\,h_v
                    \le \xi h_v .
\end{equation*}
The first expression substitutes the fee $8S/\xi$ and the
geometric-series bound. The inequality is the defining choice of
$g$. After subtracting these charges, the comparison tree has
cost at least $(\alpha-3\xi)$ times the weight retained by the
shift.

Every level is retained in exactly $m$ of the $m+g$ shifts.
Averaging the resulting bounds loses at most a further $\xi$
times the total specified weight, because
\begin{equation*}
                  \frac{\alpha g}{m+g}\le\xi .
\end{equation*}
The inequality follows from the choice of $m$ and from $\alpha$
being smaller than two. This proves the negative guarantee.
\end{enumerate}
\end{proof}

\begin{lemma}[Preserving a changed label]\label{lem:changed-label}
Run the metric test with two labelings of the same initial
pseudometric and root. If the earlier test is negative and the
current one succeeds, the successful tree can be expanded so that
its designated endpoint set $E$ includes a vertex whose label is
new or has changed. Its cost is at most $\alpha W(E)$.
\end{lemma}
\begin{proof}
Compare a successful current test with the earlier negative test
for the same shift. Index both constructions by the same
integer scales, treating a scale empty in one construction as
an identity change there. It suffices to traverse the union of
their nonempty scale indices. Scales empty in both are skipped.
If any designated endpoint has a new or
changed label, the required property already holds. Otherwise
the available weight of the designated endpoints is unchanged.
Some edge of the successful tree must then have strictly smaller
current distance. If no edge did, the same tree would have passed
the earlier test. Mark such an edge.

Expand the marked edge through the preceding metric change.
Among the offers on its shortest path, at least one has price
strictly smaller than the earlier distance between its endpoints.
Otherwise the triangle inequality in the earlier metric would
contradict the marked decrease. Expand that offer first as in \Cref{lem:distance}(b). If it
uses a new or changed label, all its labels are credited, and we
have the required designated vertex.

If all its attachment labels are unchanged, the same attachment
sets were available in the earlier test. If no travel or
attachment-tree edge had decreased in length, the earlier metric
could realize this offer at no greater price. Each attachment
would still have negative adjusted cost, and its labels would
still satisfy all distinctness requirements. This contradicts
the strict decrease. Hence some underlying edge has strictly
decreased. Retain and mark one such nonloop edge and continue to
the next smaller scale.

At the bottom, the original metric is identical for the two
labelings. Thus this tracing process must encounter a new or
changed label. The argument includes ordinary-travel offers and
scales that are empty in either labeling, so it permits arbitrary
insertions, deletions, and label changes.
\end{proof}

\begin{lemma}[Metric test running time]\label{lem:metric-test-runtime}
Fix rational constants $1<\alpha<2$ and $0<\xi<(\alpha-1)/4$.
On a rational pseudometric with positive rational labels,
the tests, metric changes, and witness expansions over all
periodic level shifts take deterministic polynomial time in the
binary input length.
\end{lemma}
\begin{proof}
For each shift the number of nonempty scales is at most $n$.
Writing a label $h_v=p/q$ with positive integers $p,q$, compare $p$
against the dyadic multiples $2^i q$ to find its level. Its encoding
length bounds the magnitude of this level. Each scale uses
\Cref{lem:direct-tests,lem:offer-computation} for a fixed $K$. Metric updates use sums and differences,
fixed rational multiples, and dyadic scale bounds. A common
denominator consists of the input denominators, fixed factors,
and one power of two for the smallest scale. Successive updates
increase its binary length by only a polynomial amount. At each scale, a stored distance is the sum of polynomially many
previous quantities. When expanding a witness backwards through the
scales, replacing each edge by a shortest path of offers and each offer
by its walk and attachment trees yields a connected subgraph of
polynomial size on $V$. Before proceeding to the next smaller scale,
reduce this subgraph to a spanning tree. When tracking a changed label,
retain the marked nonloop edge whose cost decreased. This leaves at most
$n-1$ edges per scale, so witness sizes and expansion work stay
polynomial across the at most $n$ nonempty scales. Their binary lengths
also remain polynomial.
\end{proof}

\begin{lemma}[Metric test with changing labels]\label{lem:scale}
Let $d$ be a rational pseudometric with root $r$ and positive rational
labels on a subset of nonroot vertices. Fix rational constants
$1<\alpha<2$ and $0<\xi<(\alpha-1)/4$.
A designated endpoint set $E$ consists of at least two labeled vertices or of the root
and at least one labeled vertex. Its available weight $W(E)$ is
the sum of its labels, minus the largest if $r\notin E$.
For a subset $X$ of the labeled vertices, $h(X)$ is the sum of its labels.
There is a deterministic polynomial-time test with the following
guarantees.
\begin{enumerate}[label=(\alph*)]
\item The test gives either a positive or a negative answer.
A positive answer returns a tree of cost at most $\alpha W(E)$
containing a designated endpoint set $E$. A negative answer certifies
that for every subset $X$ of the labeled vertices, every tree spanning
$r$ and $X$ costs at least $(\alpha-4\xi)h(X)$.
\item If the test was negative for an earlier labeling of the same
pseudometric and root, the current positive answer can designate
a vertex whose label is new or has changed. Labels may be
inserted, deleted, or changed arbitrarily.
\end{enumerate}
\end{lemma}
\begin{proof}
The time bound is \Cref{lem:metric-test-runtime}.
\begin{enumerate}[label=(\alph*)]
\item The two outcomes follow from \Cref{lem:scale-comparison}.
\item Given the earlier negative test, \Cref{lem:changed-label}
preserves a new or changed designated label in the positive outcome.
\end{enumerate}
\end{proof}

\begin{algorithm}[H]
\caption{Testing labeled vertices for a cheap connection}
\label{alg:metric-test}
\KwIn{Pseudometric, root, labels, and fixed parameters of \Cref{lem:scale}. Optionally, a prior negative test on the same metric.}
\KwOut{A connecting tree with designated endpoints, or the negative conclusion of \Cref{lem:scale}.}
Form the label levels and the $m+g$ choices of kept and omitted levels\;
\ForEach{choice}{
  Start with the input metric\;
  \ForEach{nonempty scale in increasing order}{
    Enumerate the sets in the single-scale test\;
    \If{the test succeeds}{
      Expand the result through the smaller scales\;
      \If{a prior negative test was supplied}{
        Track a decreased edge until a new or changed label is designated\;
      }
      \Return the expanded tree and its designated endpoints\;
    }
    Compute the adjusted metric by the dynamic program in \Cref{lem:distance}\;
  }
}
\Return the negative conclusion, using the average of the bounds over the shifts\;
\end{algorithm}

\section{Prize growth with reassignment of past time}\label{sec:prizes}

We use both outcomes of the metric test. A positive test supplies a
connection to purchase, and the final negative tests bound the cost
of every rooted comparison tree.

\begin{restatedtheorem}[Prize-collecting guarantee]{thm:prize}
\thmPrizeBody
\end{restatedtheorem}

\begin{definition}[Prize-growth parameters]\label{def:prize-parameters}
Fix $\alpha$ and $\xi$ satisfying the conditions of \Cref{lem:scale}.
Define the bonus fraction $\beta$, the
negative-test coefficient $\gamma$, and the resulting improvement
$\kappa$ by
\begin{equation*}
 \beta=1-\frac{\alpha}{2},\qquad
 \gamma=\alpha-4\xi,\qquad
 \kappa=\beta\left(1-\frac1\gamma\right).
\end{equation*}
\end{definition}

\begin{lemma}[Attainable prize savings]\label{lem:attainable-saving}
For rational $1<\alpha<2$ and $0<\xi<(\alpha-1)/4$, the saving
\begin{equation*}
 \kappa=\left(1-\frac\alpha2\right)
        \left(1-\frac{1}{\alpha-4\xi}\right)
\end{equation*}
satisfies $0<\kappa<3/2-\sqrt{2}<1/2$. Its supremum over these
rational pairs is $3/2-\sqrt{2}$.
\end{lemma}
\begin{proof}
The range $1<\alpha<2$ gives $0<\beta<1/2$, and
$0<\xi<(\alpha-1)/4$ gives $\gamma>1$. Hence
$0<\kappa<\beta<1/2$. Substituting the definitions of $\beta$
and $\gamma$ gives
\begin{align*}
  \kappa
  &=\left(1-\frac{\alpha}{2}\right)
    \left(1-\frac{1}{\alpha-4\xi}\right)\\
  &=\frac{3}{2}-\frac{\alpha}{2}-\frac{1}{\alpha}
    -\frac{4\xi(1-\alpha/2)}{\alpha(\alpha-4\xi)}.
\end{align*}
The second equality expands $(1-\alpha/2)(1-1/\alpha)$ and subtracts
$(1-\alpha/2)\bigl(1/(\alpha-4\xi)-1/\alpha\bigr)$, where both
denominators $\alpha$ and $\alpha-4\xi$ are positive by admissibility.
The part independent of $\xi$ rewrites as
\begin{equation*}
  \frac{3}{2}-\frac{\alpha}{2}-\frac{1}{\alpha}
  =\frac{3}{2}-\sqrt{2}-\frac{(\alpha-\sqrt{2})^2}{2\alpha},
\end{equation*}
which follows by expanding the square and canceling the terms in
$\sqrt{2}$. Because $(\alpha-\sqrt{2})^2/(2\alpha)\ge 0$ and the final
term involving $\xi$ is strictly positive, every admissible pair
satisfies $0<\kappa<3/2-\sqrt{2}<1/2$. Moreover, letting rational
$\alpha\to\sqrt{2}$ and rational $\xi\to 0^+$ drives $\kappa$
arbitrarily close to $3/2-\sqrt{2}$. For any fixed rational target
saving below this supremum, enumerate admissible rational pairs
until a pair meets or exceeds the target. This choice can be made
once before the input arrives.
\end{proof}

The graph, nonnegative edge costs $c$, root $r$, and nonnegative vertex
prizes $p$ are those of \cref{thm:prize}. The root prize is zero.
Let $n$ denote the number of vertices of this graph.
The algorithm will give an account to each vertex that combines past
growth with remaining funds. When a cheap connection identifies
several groups in the past, it removes some previously counted growth
and creates new funds. We reassign these two quantities together.
This is what permits the comparison argument to charge the net loss.

\subsection{Growth components and retrospective groups}\label{sec:groups}

An additional connection merges current components and identifies
some groups at earlier times. We keep the current partition for
ordinary growth and use the earlier identifications to measure the
growth saved by the connection.

\begin{definition}[Prize growth and retrospective groups]\label{def:groups}
Start with ordinary growth as in \Cref{def:growth} with the root as
the sole compulsory vertex, giving each nonroot vertex its prize as initial funds. Pool
funds whenever components merge. Each active nonroot component spends
at unit rate. The root component grows for free and permanently
freezes the funds it absorbs. Let $U$ denote the total frozen amount
at the end of the algorithm, including bonuses from additional connections. Record tight edges
using the ordinary growth rule of~\Cref{def:growth}.

In addition to ordinary tight-edge mergers, allow the following
operation at a current time $t$. Index such operations by their
selection order $j$. Select a tree $H_j$ and a designated endpoint
set $E_j$ that it connects. Merge the current components of these
endpoints. Components containing internal vertices of the connecting
tree are left unchanged unless they also contain a designated
endpoint. In particular, the growth partition is determined by
endpoint identifications, not by every vertex of the purchased tree.
The endpoints may already belong to one current component.

Call the components maintained by this actual growth process the
\emph{growth components}. To analyze a past time $u$, start with the
growth components at that time and additionally identify the endpoints
of every operation already selected, including operations selected
after $u$. Call the resulting equivalence classes \emph{retrospective groups}.
Equivalently, join two vertices if they were in the same growth component
at time $u$ or were endpoints of the same selected operation, and take
the connected components. A group is active
when it contains an active growth component. Statements about time
refer to interiors of positive-length intervals. Event instants have
no effect on the integrals.

An operation is permitted only if some designated endpoint has
belonged to active groups throughout the interval from zero to the
current time. Let $D_j$ be the integral, over that past interval,
of the decrease in the number of active groups caused by identifying
$E_j$. Require
\begin{equation*}
                       D_j>0,\qquad c(H_j)\le\alpha D_j .
\end{equation*}
Give the merged component an additional balance of $\beta D_j$,
freezing it immediately if the component contains the root.

Treat time zero as a growth event. At each growth event, first process all ordinary tight mergers and
exhaustions. Then apply the metric test of \Cref{lem:scale} to the
current labeling, repeating operations and tests at the same time
until every test is negative. Perform these
tests also at the final merger into the root.
\end{definition}

\begin{lemma}[Properties of retrospective groups]\label{lem:prize-groups}
Consider prize growth on a connected graph with $n$ vertices.
If every additional connection is admissible, there are at most
$n-1$ such operations, edge loads remain feasible, and growth
terminates with one root component. For a fixed list of selected
operations, retrospective groups coarsen as past time increases.
Any inactive retrospective group is a single inactive growth
component. Further identifications cannot make a vertex leave
an active group at a fixed past time.
\end{lemma}
\begin{proof}
Every operation connects two blocks that were distinct in the partition generated solely by
the previously selected endpoint sets: otherwise it could not
decrease any past active-group count. Consequently there are at most
$n-1$ operations. As in \Cref{lem:growth}, tight-edge mergers
prevent loads from exceeding edge lengths. The additional mergers
take no growth time and only stop future load on edges that become
internal, so they do not invalidate feasibility. The always-active
root component eventually absorbs every vertex by connectedness,
as in \Cref{lem:growth}.

For fixed selected operations, the groups coarsen as past time
increases. Moreover, an inactive group is a single inactive growth
component. Indeed, an operation selected after that past instant
identifies its endpoints with a group that is active there. An
operation selected earlier is already internal to a growth component.
Thus any group enlarged by a later selection is active. In particular,
membership in an active group at a fixed past time is never lost
when further endpoint sets are identified.
\end{proof}

\subsection{Representatives, accounts, and the metric test}
\label{sec:histories}

Representatives assign past growth and remaining funds to vertices.
The resulting accounts let us track the losses caused by purchases and
root mergers.

\begin{definition}[Representative histories and accounts]\label{def:histories}
Maintain a finite rational distribution on histories of representatives.
A \emph{row} stores one history and its rational probability. The
algorithm stores and updates these weights explicitly. A row assigns one representative to
each past active group and to each currently active component. The
root always represents its own group. The times for which any other
vertex represents a group form an initial interval, possibly empty.
A current representative has therefore represented continuously
since time zero. Call current representatives live and all other
vertices retired.

For a row, define its \emph{representative account vector} $x$ as follows. A nonroot
vertex receives its total time as a representative, together with
its component's remaining balance if it is live. The root account
is zero. For a vertex set or a tree, write $x$ of that object
for the sum of its vertex accounts.
Initially, represent the positive-balance singleton
components and the root.
\end{definition}

\begin{lemma}[Ordinary account updates]\label{lem:ordinary-accounts}
In prize growth the initial account vector is $x=p$. In any old
row $R$ with account vector $x$, let $x'$ be the account vector
after an ordinary update. Define $f_v$ to be the remaining
balance frozen from representative $v$ on a merger into the root,
and $f_v=0$ for all other updates and vertices. Then
\begin{equation*}
 \E[x'_v\mid R]=x_v-f_v
 \qquad\text{for every }v\in V .
\end{equation*}
\end{lemma}
\begin{proof}
Initially the representative times are zero and the balances
are $p_v$. During growth over a time interval of length $u$, each
paying representative's time increases by $u$ and its balance
decreases by $u$. At exhaustion its balance is zero, so retiring
it preserves its account.

At a nonroot merger, write $m_v$ for the incoming balance of
representative $v$, $a_v$ for its past representative time, and
$M=\sum_v m_v$ for the total incoming balance. If $M=0$, retire
all incoming representatives. Otherwise pick $v$ with probability
$m_v/M$ and assign it all $M$ units, leaving past times intact.
The conditional expectation for each incoming representative is
\begin{equation*}
 \E[x'_v\mid R]=a_v+\frac{m_v}{M}M=a_v+m_v=x_v .
\end{equation*}
At a root merger the incoming representative retires and
$x'_v=a_v=x_v-m_v$, with $f_v=m_v$. All other vertices are unchanged.
\end{proof}

\begin{definition}[Labels and prior negative test]\label{def:retired-labels}
In each row, use the positive past representative times of retired
vertices as labels for \cref{lem:scale}. The metric is always the
original shortest-path pseudometric of the graph. Compare this
labeling with the row's ancestor at the end of the last strictly
earlier event time, whose test was negative. At time zero the
comparison labeling is empty.
\end{definition}

\subsection{Reassigning a merged history}\label{sec:reassign}

The distribution of histories lets us extend a representative's
past interval without increasing any vertex's expected account.
The update in \Cref{lem:net} is the only one that changes past assignments.

\begin{figure}[tbp]
\centering
\begin{tikzpicture}[paper diagram,x=1.13cm,y=.66cm]
 \draw[paper guide] (0,.35)--(0,4.65) (6,.35)--(6,4.65);
 \draw[paper arrow] (-.04,0)--(6.65,0) node[right]{$u$};
 \node[below] at (0,0) {$0$};
 \node[below] at (6,0) {$t$};
 \draw[paper interval,black!60] (0,4.25)--(4.5,4.25);
 \draw[paper interval,link] (1.5,3.25)--(6,3.25);
 \draw[paper interval,figureaccent,dashed] (3,2.25)--(5.4,2.25);
 \node[left] at (-.18,4.25) {$v_1$};
 \node[left,text=link] at (-.18,3.25) {$v_2$};
 \node[left,text=figureaccent] at (-.18,2.25) {$v_3$};
 \draw[paper guide,draw=link!65] (1.5,3.25)--(1.5,0);
 \node[below,text=link] at (1.5,0) {$a_{v_2}$};
 \draw[paper interval,black!60] (0,1)--(1.5,1);
 \draw[paper interval,link] (1.5,1)--(6,1);
 \node[paper vertex,draw=link] at (1.5,1) {};
\end{tikzpicture}
\caption{The provisional representative during a history update.
The top three rows give the available intervals of $v_1,v_2,v_3$ over
past times $0\le u\le t$. The bottom row gives the provisional choice.
It uses $v_1$ at zero and switches to $v_2$ at its entry time
$a_{v_2}$, when an interval with a later end becomes available. The
dashed orange interval of $v_3$ ends before that of $v_2$, so the choice
stays with $v_2$.}
\label{fig:intervals}
\end{figure}
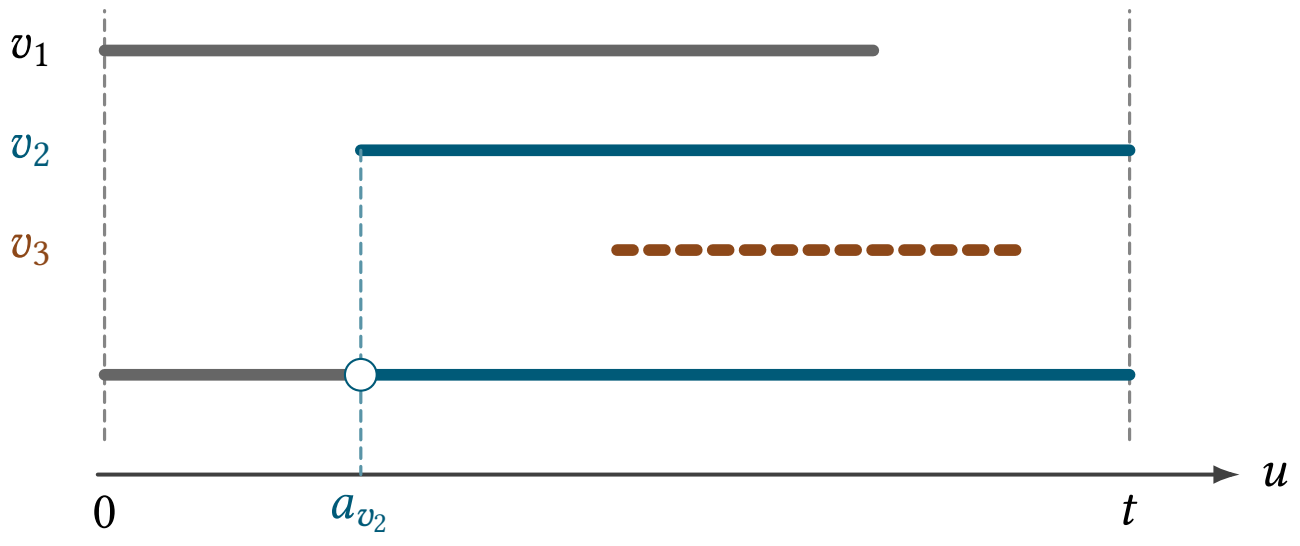

\begin{lemma}[Net loss]\label{lem:net}
Consider an admissible operation $j$ with integrated active-group
decrease $D_j$ and bonus $\beta D_j$. For every old row there is
an extension to a finite distribution on valid new histories
with the following properties.
\begin{enumerate}[label=(\alph*)]
\item Conditional on the old row, no expected account increases.
\item Every expected account loss is on a vertex of the merged
growth component. The losses sum to
\begin{equation*}
       (1-\beta)D_j+
       \text{the amount frozen in this operation}.
\end{equation*}
\item Each retired label created or changed in a new history
belongs to a vertex whose retrospective group is active throughout
the past interval after the update.
\end{enumerate}
\end{lemma}
\begin{proof}
Fix an old row and the current operation time $t$. At a past time
$u$, let $S(u)$ be the union of the groups meeting the endpoint set
of the operation. These sets are nested as $u$ increases. Their
new union group is active at every past time because the operation
has an always-active endpoint. All these sets are contained in the
merged growth component at the current time. Keep every
representative assignment outside them unchanged.

For each old representative $v$ involved in these sets, let $a_v$ be its
entry time and let $b_v$ be the end of its old representative
interval within them. Its contribution there is the interval
$[a_v,b_v)$. The interval has this form because membership in
$S(u)$ persists and the old representative times are an initial
interval. Before its entry, the vertex represented outside
$S(u)$. Include an incoming live representative that first enters
at the current time as a candidate with both endpoints of its
interval equal to $t$. For every other incoming live
representative, its interval ends at $t$.

These intervals cover every past instant at least once. Their
total length is $t+D_j$: after identification there is one active
group throughout the interval, and $D_j$ measures the active
representative time removed. This identity is the definition of
the decrease integrated over time.

First define a provisional choice. At each time, among the
representatives that have entered, use one with latest end
$b_v$, breaking ties by a fixed priority. Coverage ensures that
this candidate has not yet reached its old end. The selected
end, with its tie priority, can only increase when a new interval
starts. A representative therefore never returns after it has
been replaced. This provisional choice preserves the
initial-interval property. An arriving representative not
selected simply retires on entry.
\begin{enumerate}[label=(\alph*)]
\item The account update depends on whether the merged component contains
the root.

\begin{itemize}
\item If the merged component contains the root, make the
provisional choices until the root enters the sets, then keep the
root permanently. This includes the case when it enters only at
the current time. No nonroot representative interval is
lengthened beyond its old interval, so no account increases.

\item If the merged component avoids the root, use the following
distribution. For each candidate $v$, let $m_v$ be its incoming remaining
balance, using zero if it is retired. Define its old available
account $w_v$ on the affected sets, and the end $T$ of an extended
time interval, by
\begin{equation*}
 w_v=b_v-a_v+m_v,\qquad
 T=t+\sum_v m_v+\beta D_j .
\end{equation*}
The first definition includes exactly its old affected
representative time and balance. The second represents the
new merged balance, including the bonus, as time after the
current time. In particular, $T$ is larger than $t$ because
the bonus is positive.
Summing the old available accounts gives
\begin{align*}
 \sum_v w_v
 &= \sum_v(b_v-a_v)+\sum_v m_v\\
 &= t+D_j+\sum_v m_v\\
 &= T+(1-\beta)D_j.
\end{align*}
The second line uses the total old interval length $t+D_j$.
The last line uses the definition of $T$.

For each candidate $v$, form one possible new history: follow
the provisional choices until $a_v$, then use $v$ until $T$.
This history is valid because $v$ represented outside the
affected sets up to its entry, and its new representative
interval continues from there. The portion after the current
time records the entire remaining balance of the merged
component. Only the candidate selected for the suffix can
receive more than its old available account.

We now assign probabilities to these histories. Process the
candidates in nonincreasing order of entry time. Before
processing $v$, let $z_v$ be the expected time already assigned
to $v$ in the provisional prefixes of earlier processed
histories, and let $q$ be the probability mass still unassigned.
Give the history selecting $v$ probability
\begin{equation*}
                 \min\left\{q,\frac{w_v-z_v}{T-a_v}\right\}.
\end{equation*}
The numerator is the remaining capacity in its old available
account, and the denominator is the length of the new suffix
assigned to it by this choice. The numerator is nonnegative:
provisional prefixes use $v$ only inside its old interval, so
$z_v$ cannot exceed $b_v-a_v$. The denominator is positive
because the new end is after the current time.

No later processed choice contributes to $v$ on the affected
sets. Its provisional prefix ends no later than $a_v$.
Consequently the displayed rule never exceeds any old account.
It also assigns all probability mass. If positive mass remained
after the last candidate, every candidate's capacity would
have been filled. But every possible history assigns total
affected account $T$, while the sum of the filled capacities
is $T+(1-\beta)D_j$, strictly larger than $T$. A distribution
of total mass smaller than one cannot provide that amount.
This contradiction proves that the probabilities sum to one.
\end{itemize}
\item If the merged component contains the root, the reduction
of past nonroot representative time is exactly $D_j$. All incoming nonroot balances freeze, and so does the
new bonus $\beta D_j$. Thus the loss in old accounts is $D_j$
plus the incoming balances. This is the lemma's formula: its
frozen amount includes the incoming balances and the new bonus,
which combines with $(1-\beta)D_j$ to give $D_j$.

If the merged component avoids the root, the assignments outside the
affected sets are unchanged. The total expected new affected account
is $T$ from (a), so summing
the account decreases proves the stated loss formula.
\item Consider a vertex whose representative time changes in either case.
It either represented in one of the affected sets, or it is
chosen from its entry onwards. Before entry its own representative
history shows that it belonged to active groups. From entry to
the current time, its enlarged group is active. An incoming
representative retired at the current time has the same property.
Thus every changed or new retired label satisfies the required
activity condition. Further identifications at the same time
preserve that condition.
\end{enumerate}
\end{proof}

\subsection{Selecting a connection}

Apply the metric test to the retired representative times. Its
changed-label guarantee supplies an endpoint with enough past activity
to use a positive test as a connection.

\begin{lemma}[Admissible connection from a positive test]\label{lem:admissible-connection}
Suppose all previously selected prize connections are admissible.
In a row, label each retired vertex whose past representative
time is positive by that time, and compare with the ancestor
row's earlier negative labeling. A positive test supplies a tree $H_j$ spanning designated
endpoints $E_j$ and a vertex $v\in E_j$ whose retrospective group
is active throughout the past interval. If $D_j$ is the integrated
decrease in the active-group count when identifying $E_j$, then
\begin{equation*}
 D_j\ge W(E_j)>0,\qquad c(H_j)\le\alpha D_j .
\end{equation*}
\end{lemma}
\begin{proof}
Whenever a positive label is new or changed, its vertex has belonged
to active groups throughout the past interval. For a newly retired
live representative this follows from the initial-interval property.
\Cref{lem:net} gives the same assertion for labels changed
by an additional operation. The changed-label conclusion of
\cref{lem:scale} thus supplies the always-active endpoint required
by \Cref{def:groups}. Use the shortest-path expansion from the proof of
\Cref{lem:metric-closure}, then take a spanning tree $H_j$ of
the connected expansion. This retains every designated endpoint
without increasing cost.

Fix the witnessing row and let $m(u)$ count designated nonroot
vertices with label greater than $u$. Each such vertex represents
a different active group at time $u$. If $r\in E_j$, its group
is a further active group. Thus the decrease is at least $m(u)$
when $r\in E_j$, and at least $\max\{m(u)-1,0\}$ otherwise.
Over the past interval, $\int m(u)\dd u=h(E_j\setminus\{r\})$.
In the case without $r$, the integral of the indicator
$[m(u)>0]$ is $\max_{v\in E_j}h_v$. Consequently the integrated
decrease is at least $W(E_j)$ in either case. This is positive
because the endpoint set has at least two vertices, every nonroot
endpoint with a label has positive label, and at most one endpoint
is exempt. The positive test also gives
$c(H_j)\le\alpha W(E_j)$, so $c(H_j)\le\alpha D_j$. The always-active endpoint need not have the
largest label.
\end{proof}

\subsection{Comparison with an arbitrary rooted tree}\label{sec:rooted-comparison}

Edge loads bound how much a comparison tree can pay during growth.
The final negative tests bound its remaining accounts. We combine the
two estimates to charge its prizes against its edge cost and the frozen
funds.

\begin{lemma}[Comparison with a rooted tree]\label{lem:rooted-comparison}
In a completed prize growth run, let $U$ be the total frozen
funds, $p$ the prize vector, and $\kappa$ the saving. For every
tree $O$ in the input graph containing the root,
\begin{equation*}
                 p(O)-U\le(1-\kappa)c(O).
\end{equation*}
\end{lemma}
\begin{proof}
Fix a rooted comparison tree $O$. Let $D_O$ be the sum of $D_j$
over operations whose merged growth component meets $O$ at
selection time. Define the amount $X$ by
\begin{equation*}
                              X=p(O)-U .
\end{equation*}
This definition subtracts all frozen funds from the base prizes
of the comparison tree. Subtracting funds frozen outside the
tree can only weaken the lower bound that follows.

\begin{enumerate}
\item Every nonroot growth component meeting $O$ crosses at least
one edge of $O$, since the tree contains the root. Its growth
therefore contributes to the load of an edge of $O$. Edge loads
never exceed their costs by \Cref{lem:prize-groups}. For this proof only, and without changing the
algorithm, attach an origin label to every unit of funds, giving each
initial balance $p_v$ its vertex origin and each bonus $\beta D_j$
operation $j$ as its origin. Whenever a nonroot component spends from
its pooled funds, split its spending arbitrarily among the funds
currently present in that component. Call funds \emph{tracked} if they
come from base balances of vertices in $O$ or from bonuses counted in
$\beta D_O$. Every tracked unit begins in a component meeting $O$.
Because components only merge, every tracked unit stays in a component
meeting $O$ until it is spent in a nonroot component or frozen upon
absorption into the root component. A bonus is frozen immediately if
the merged component contains the root. Since
all vertices join the root component at termination, all tracked funds
are eventually spent in nonroot components meeting $O$ or frozen. Their
total is $p(O)+\beta D_O$, and at most $U$ of them are frozen, leaving
at least $p(O)+\beta D_O-U=X+\beta D_O$ spent in nonroot components
meeting $O$. Charging that spending to edges of $O$ gives
\begin{equation*}
                         c(O)\ge X+\beta D_O .
\end{equation*}

\item Let $\mathbb E$ denote expectation over the maintained
distribution of histories. \Cref{lem:ordinary-accounts,lem:net} give
\begin{equation*}
                  \mathbb E x(O)\ge X-(1-\beta)D_O .
\end{equation*}
Initially the accounts on $O$ sum to $p(O)$. Frozen funds account
for at most $U$ of their subsequent loss. Every other loss occurs
inside the merged component of an operation, and an operation
meeting $O$ loses at most $(1-\beta)D_j$ from accounts on $O$.
Summing these bounds gives the displayed inequality.

At termination, every nonroot representative is retired, and
every row has a negative metric test. Its positive accounts are
exactly its labels. Apply the negative outcome of
\cref{lem:scale} to $O$ in each row and average:
\begin{equation*}
 c(O)\ge\gamma\,\mathbb E x(O)
        \ge\gamma\bigl(X-(1-\beta)D_O\bigr).
\end{equation*}
The first inequality is the rowwise negative-test guarantee
followed by linearity of expectation. The second is the preceding
account bound, multiplied by the positive coefficient $\gamma$.
\end{enumerate}

Combine the edge-load bound and the metric bound with weights
$1-\beta$ and $\beta$. Both weights are nonnegative and sum to one,
so
\begin{align*}
 X&\le (1-\beta)\bigl(c(O)-\beta D_O\bigr)
       +\beta\bigl(c(O)/\gamma+(1-\beta)D_O\bigr)\\
  &=\bigl(1-\beta+\beta/\gamma\bigr)c(O).
\end{align*}
By the definition of $\kappa$ this gives
\begin{equation*}
             p(O)-U\le
             \left(1-\beta+\frac{\beta}{\gamma}\right)c(O).
\end{equation*}
Indeed, the two weighted operation terms are respectively
$-\beta(1-\beta)D_O$ and $+\beta(1-\beta)D_O$.
The coefficient on $c(O)$ is $1-\kappa$ by the definition
of $\kappa$ in \Cref{def:prize-parameters}.
\end{proof}

\subsection{Constructing and paying for the output tree}

The output bound uses the same frozen funds as the comparison bound.
To obtain the output, we prune inactive retrospective groups from a
recorded tree and expand the retained connections.

\begin{lemma}[Cost of the prize output]\label{lem:prize-output}
Given a completed prize growth run with prize vector $p$ and
total frozen funds $U$, pruning and expanding the recorded tree
and selected connections yields a rooted tree $H$ with
$c(H)\le 2(p(H)-U)$.
\end{lemma}
\begin{proof}
\begin{enumerate}
\item Join each designated endpoint set by artificial zero-length
links, retaining a spanning forest of the union of these links.
Then scan the recorded ordinary tight edges in chronological
order, adding an edge whenever its ends are in different
forest components. Let $F$ be the resulting spanning tree.

At a past time $u$, after scanning all ordinary edges recorded
by that time, the components are exactly the groups obtained
using all selected endpoint sets. Both descriptions take
connected components of the ordinary edges recorded by that
time together with every endpoint identification. Thus these
final groups form a laminar family, and each induces a
connected subtree of $F$.

Every inactive final group is a single inactive growth
component. To see this explicitly, an operation selected after
the past instant has an endpoint in a group active at that
instant, so identifying its endpoint set makes the entire
enlarged group active. An operation already selected by the
past instant is internal to a growth component. Therefore
an inactive final group contains no endpoint of a later
operation.

Prune $F$ by \Cref{def:pruning,lem:pruning-closure}: whenever a group that was
inactive during a positive interval has exactly one edge
leaving its remaining part, delete that part and the edge.
Let $R$ be the retained vertex set. Its complement is the
disjoint union of maximal removed groups. Denote any such
group by $Q$. Laminarity gives this disjoint decomposition.
No designated endpoint set is split, because every final
group either contains all of such a set or is disjoint from it.

\item Let $D$ denote the sum of all operation decreases $D_j$.
For a set $Z$ that is either $R$ or one of the maximal removed
groups, let $D(Z)$ be the sum over operations whose endpoint
sets lie in $Z$.
Write $a'(u)$ for the total number of active final groups at
time $u$, and $a_R(u)$ for the number meeting $R$.
The total nonroot spending before retrospective identification
is the initial prize sum plus all bonuses, minus frozen funds.
Identifying all operation endpoints removes exactly $D$ from
its integral. Hence
\begin{equation*}
       \int(a'(u)-1)\dd u=p(V)+\beta D-U-D .
\end{equation*}
The root is active throughout, explaining the subtraction
of one in the integral. The four terms on the right are,
in order, base funds, added bonuses, frozen funds, and the
decrease due to the endpoint identifications.

For a maximal removed group $Q$, choose a time $t_Q$ inside
a positive interval when it was inactive. Every endpoint
set meeting $Q$ lies inside it, and its operation was selected
by that time. Otherwise the preceding activity argument would
make $Q$ active. All its base funds and all these bonuses
are exhausted. Before $t_Q$, no growth component or final
group crosses $Q$, because the final groups coarsen with time.
Consequently the integral, up to $t_Q$, of the active-group
count inside $Q$ is
\begin{equation*}
                         p(Q)+\beta D(Q)-D(Q).
\end{equation*}
The first two terms are exactly the funds spent inside $Q$.
The third subtracts the active-count decreases of its internal
operations. Each such decrease acts only before its own
selection time.

All these active groups miss $R$. Subtracting their contributions
from the total nonroot growth of the final groups gives
\begin{equation*}
      \int(a_R(u)-1)\dd u
                   \le p(R)-U-(1-\beta)D(R).
\end{equation*}
The inequality allows any additional active groups missing
$R$ outside the charged intervals. The remaining prize and
operation sums are precisely those supported on $R$, since
no endpoint set is split by the pruning.

\item At each time, contract the nonempty intersections of the
final groups with the retained subtree of $F$. These
intersections are connected. Every inactive node has degree
at least two, by the pruning rule. The active degrees
therefore sum to at most $2(a_R(u)-1)$, by the degree sum
of a tree after discarding the contribution of the inactive
nodes.

An ordinary edge retained in $F$ that accrues load at this
time crosses two different final groups. If its endpoints
were already in one group, the artificial links and the
ordinary edges recorded by this time would connect them.
The chronological scan would therefore have skipped the
edge when it was recorded. Each original active side
charging a retained ordinary edge thus contributes an
active degree. Integrating bounds the total retained
ordinary-edge cost by $2\int(a_R(u)-1)\dd u$.

Replace the retained artificial links by all trees $H_j$
whose endpoint sets lie in $R$. Their total cost is at most
$\alpha D(R)$, since each purchased tree costs at most $\alpha D_j$. Their union with the
retained ordinary edges is connected and contains $R$.
Take a spanning tree $H$ of this union. Then
\begin{equation*}
 \begin{split}
 c(H)&\le
  2\bigl(p(R)-U-(1-\beta)D(R)\bigr)+\alpha D(R)\\
     &=2\bigl(p(R)-U\bigr)
       \le2\bigl(p(H)-U\bigr).
 \end{split}
\end{equation*}
The first inequality adds the two cost bounds just proved.
The equality uses the definition of $\beta$, for which
$2(1-\beta)$ is $\alpha$, so the operation terms cancel.
The final inequality uses that the expanded tree contains
$R$ and all vertex prizes are nonnegative.
\end{enumerate}
\end{proof}

\begin{algorithm}[H]
\caption{Prize-collecting growth with additional connections}
\label{alg:prize}
\KwIn{Rooted prize-collecting instance and fixed rational parameters $\alpha,\xi$ as in \Cref{def:prize-parameters}.}
\KwOut{A rooted tree satisfying \Cref{thm:prize}.}
Initialize ordinary growth, its initial representative history and accounts, and a record of growth events and endpoint identifications\;
Reduce the support after each distribution update, preserving the expected account vector\;
Process time zero first\;
\Repeat{every vertex has joined the root and all tests are negative}{
  Complete all ordinary tight mergers and exhaustions at the current time in the fixed order, updating the representative histories\;
  \While{\Cref{alg:metric-test} is positive for some row's retired labels using its earlier negative labeling}{
    Select the connection and compute its past active-group decrease\;
    Merge the designated components, add the bonus, and update the histories by \Cref{lem:net}\;
  }
  \If{some vertex has yet to join the root}{
    Advance to the next tight-edge or exhaustion event\;
  }
}
Build $F$ from artificial endpoint links and the chronological tight-edge scan\;
Prune inactive groups and expand retained artificial connections\;
\Return a spanning tree of the resulting connected graph\;
\end{algorithm}

\subsection[\texorpdfstring{Polynomial running time, binary precision, and proof of Theorem~\ref*{thm:prize}}{Polynomial running time and proof of the prize-collecting guarantee}]{Polynomial running time, binary precision, and proof of \Cref{thm:prize}}\label{sec:prize-runtime}

Each update can split the distribution into several histories.
We reduce its support while preserving every expected account, then
bound the binary length of the data that remain.

\begin{lemma}[History support reduction]\label{lem:history-support}
For an explicitly stored distribution of rational histories
and probabilities, one can retain at most $n+1$ of its rows
while preserving the expected $n$-dimensional account vector.
The surviving rows keep their histories and prior negative-test
data. The reduction takes polynomial time in the binary length
of the stored data.
\end{lemma}
\begin{proof}
After each update, reduce the distribution support to at most
$n+1$ rows while preserving the expectation of its full account
vector. If more rows are present, choose $n+2$ of them and
find a nonzero integer dependence of their account vectors
augmented by a final coordinate one. Clearing denominators
and using minors gives a dependence of polynomial binary
length. Vary the row probabilities in this direction until
one becomes zero, and remove that row. The final coordinate
preserves total probability, and the other coordinates
preserve the expected accounts. Repeat until the stated
support bound holds.

This reduction retains each surviving row's own history
and earlier negative-test information. The proof needs only
the current histories and the expected account bounds.
It imposes no fixed probability distribution on discarded
ancestors.

\end{proof}

\begin{lemma}[Prize algorithm running time]\label{lem:prize-runtime}
Fix rational constants $1<\alpha<2$ and $0<\xi<(\alpha-1)/4$.
On a connected undirected graph with nonnegative rational edge
costs and vertex prizes, prize growth and output reconstruction
take deterministic polynomial time in the binary input length.
\end{lemma}
\begin{proof}
\begin{enumerate}
\item There are at most $n-1$ proper component mergers and at most
$n-1$ additional operations by \Cref{lem:prize-groups}. Between events, a component's
positive balance can be exhausted only once. A later bonus
or merger is itself an event, so the total number of events
is polynomial.

Event times use remaining balances and edge slacks divided
by one or two. Replaying the past partitions computes each
$D_j$ as an integer linear combination of interval lengths,
with coefficient magnitudes at most $n$. A common denominator
of the growth data gains only a fixed factor per event, while
magnitudes increase by at most a polynomial factor per event.
Thus growth times, balances, and individual account vectors
have polynomial binary length.

\item Each row has at most $n$ children in one update by
\Cref{lem:ordinary-accounts,lem:net}. Use \Cref{lem:history-support}
after every update. For the
probabilities in \cref{lem:net}, clear a common denominator
of the time data. The product of the positive integer
denominators in the successive divisions by $T-a_v$ is then
a common denominator of the conditional probabilities.
Its binary length is polynomial and does not depend on
the old row probabilities. Updating all current rows
multiplies their common denominator by only polynomially
many such factors. Each dependence elimination adds at
most the absolute value of one nonzero dependence
coefficient as a factor, again of polynomial binary
length. There are polynomially many updates and
eliminations. Ordinary-merger probabilities obey the
same bound directly from their balance ratios.
\end{enumerate}

All choices, tests, dependence computations, and spanning
tree selections use fixed deterministic orders.
\Cref{lem:metric-test-runtime} supplies the remaining polynomial-time
subroutine, including the expansion of its witnesses. The reconstruction
in \Cref{lem:prize-output} uses polynomially many tree operations.
\end{proof}

\begin{proof}[Proof of \Cref{thm:prize}]
\Cref{lem:admissible-connection,lem:net} justify the selected connections
and their account updates. Combine the output bound in \Cref{lem:prize-output}
with $p(O)-U\le(1-\kappa)c(O)$ from \Cref{lem:rooted-comparison} to obtain
\begin{equation*}
        c(H)\le 2\bigl(p(H)-p(O)+(1-\kappa)c(O)\bigr)
\end{equation*}
for every rooted $O$. The bound holds with any smaller positive $\kappa$
since $c(O)$ is nonnegative. The attainable values of $\kappa$ follow from
\Cref{lem:attainable-saving}, and the time bound follows from
\Cref{lem:prize-runtime}.
\end{proof}

\section{One purchase suffices}\label{sec:reduction}

The prize comparison of \Cref{thm:prize} gives a saving at one price.
The reduction keeps part of that saving as the price changes, then uses
\Cref{lem:transition} to obtain exactly $k$ vertices. Each guess needs
at most one call to the prize subroutine.

\begin{restatedtheorem}[Reduction from the prize guarantee]{thm:reduction}
\thmReductionBody
\end{restatedtheorem}

Fix a rational saving parameter $\kappa$ strictly between zero and one
half for which the prize comparison can be achieved in deterministic
polynomial time. Let $d$ denote one third of this saving,
and fix a positive rational accuracy parameter $\eta$ smaller than one
tenth of $d$. These restrictions are fixed constants of the algorithm,
independent of the input. The saving in \cref{thm:reduction} is twice
the threshold decrement $d$, and the last term accounts for rounding
the edge costs, guessing the optimum, linking pieces, and adjusting
the tree size.

\subsection{The metric and the compulsory vertices}

We handle a zero optimum directly. For positive cost, guesses for the
optimum scale and compulsory set determine the retained metric and
bound the cost of linking purchased pieces to it.

\begin{lemma}[Zero-cost instances]\label{lem:zero-instance}
Let $G$ be an undirected graph with nonnegative rational edge costs
and let $k$ be an integer with $1\le k\le |V(G)|$. Let $G_0=(V(G),\{e\in E(G):c_e=0\})$. Then
\begin{equation*}
 \exists\, S\subseteq G\text{ a tree with }|V(S)|=k,\ c(S)=0
 \quad\Longleftrightarrow\quad
 \max_{U\text{ a component of }G_0}|U|\ge k.
\end{equation*}
On a yes-instance, a witnessing tree can be found in polynomial time.
\end{lemma}
\begin{proof}
Every edge of a zero-cost tree has cost zero by nonnegativity.
Conversely, take a spanning tree of the zero-cost component and
trim it by \Cref{lem:metric-closure}. A singleton handles $k=1$.
\end{proof}

After handling zero cost by \Cref{lem:zero-instance}, write $c^0$ for
the input costs, $\OPT$ for the original optimum, and $s=k-1\ge 1$.
Add edges in nondecreasing order of cost until a component has at
least $k$ vertices, and let $\tau_k$ be the cost of the last edge
added. Every feasible tree uses an edge of cost at least $\tau_k$,
and trimming a spanning tree of this component gives a tree with $s$
edges of cost at most $\tau_k$ each. Hence
\begin{equation*}
  0<\tau_k\le\OPT\le s\tau_k.
\end{equation*}
For the original costs, we could therefore try $B=\tau_k(1+\eta)^j$
for integers $j\ge 0$ with $(1+\eta)^j\le s$. The largest such $B$
with $B\le\OPT$ satisfies $\OPT\le(1+\eta)B$. We also round the costs
to bound the number of bits per edge independently of the input costs.

\begin{lemma}[Integer edge costs]\label{lem:integer-costs}
Let $M$ be the smallest power of two with $1/M\le 6\eta$. Set
\begin{equation*}
  \Delta=\frac{\tau_k}{Ms},\qquad
  \bar c_e=\min\left\{\left\lfloor\frac{c^0_e}{\Delta}\right\rfloor,
                       2Ms^2\right\}.
\end{equation*}
The optimum $C$ under $\bar c$ satisfies $Ms\le C\le Ms^2$.
For every $k$-vertex tree $F$ in $G$ with $\bar c(F)\le RC$ and $R<2$,
\begin{equation*}
  c^0(F)\le (R+1/M)\OPT.
\end{equation*}
\end{lemma}
\begin{proof}
Every feasible tree has an edge of rounded cost at least $Ms$.
The trimmed tree above has $s$ edges of rounded cost at most $Ms$
each. This proves the bounds on $C$. Rounding down the edges of an
original optimum gives $\Delta C\le\OPT$. Since
$\bar c(F)\le RC<2Ms^2$, no edge of $F$ reaches the cap. Thus
\begin{equation*}
  c^0(F)\le\Delta\bar c(F)+s\Delta
  \le R\,\OPT+\frac{\tau_k}{M}\le (R+1/M)\OPT. \qedhere
\end{equation*}
\end{proof}

Sorting the input costs and computing the capped floors by exact
rational arithmetic take polynomial time in the binary input length.
All subsequent arithmetic is exact. Let $V_0$ be the input vertex set
and $c$ the shortest-path pseudometric for $\bar c$. For fixed $\eta$,
each $\bar c_e$ uses $O(\log k)$ bits, and each distance uses
$O(\log |V_0|)$ bits since a simple path costs at most
$2Ms^2(|V_0|-1)$. By \Cref{lem:metric-closure}, an optimum metric tree $O$ on
exactly $k$ vertices has cost $c(O)=C$. Neither $O$ nor $C$ is used
in an algorithmic test.

\begin{definition}[Cost and compulsory-set guesses]\label{def:guess}
Use all terms $B_j\le Ms^2$ of the integer sequence
\begin{equation*}
  B_0=Ms,\qquad B_{j+1}=\lfloor(1+\eta)B_j\rfloor+1.
\end{equation*}
For a cost guess $B=B_j$, set
$\rho=\eta^2 B$ and $h=\eta B$.

The compulsory set $A$ ranges over all nonempty sets of size at
most $2+4(1+\eta)/\eta^2$. Choose its first vertex as $r$ and retain
the vertices within distance $\rho$ of $A$. Let $V$ be the retained
vertex set and $n=|V|$. Discard guesses with $|A|>k$ or $n<k$.
For each $v\in V\setminus A$, choose a designated compulsory edge
to $A$ in the sense of \Cref{def:growth-instance}.
\end{definition}

\begin{lemma}[Correct guess]\label{lem:guess}
For fixed $\eta$, there are $O(1+\eta^{-1}\log s)$ cost guesses,
each of $O(\log k)$ bits. All pairs of cost and compulsory-set guesses
can be enumerated in polynomial time.
At least one guess, with cost estimate $B$, compulsory set
$A$, and retained set $V$, satisfies $B\le C\le(1+\eta)B$ and
$A\subseteq V(O)\subseteq V$. Every branch vertex of the minimal
subtree of $O$ spanning $A$ belongs to $A$ for this guess.
\end{lemma}
\begin{proof}
Since $B_{j+1}>(1+\eta)B_j$, there are at most
$1+\log_{1+\eta}s$ guesses, each bounded by $Ms^2$. By
\Cref{lem:integer-costs}, there is a last $B_j\le C$. Since $C$ is
an integer, $B_j\le C\le B_{j+1}-1\le(1+\eta)B_j$.
The bound on $|A|$ is constant, so enumerating the sets takes
polynomial time. The designated compulsory edges exist by the
definition of $V$.

For $B=B_j$, take a maximal subset of the vertices of $O$ whose pairwise
metric distances exceed $\rho$. Its $\rho$-neighborhood contains
$O$ by maximality. If it has at least two members, a closed walk
traversing every edge of $O$ twice encounters them in cyclic
order with distance more than $\rho$ between consecutive members.
The walk has length $2C$, so the number of members is at most
$2C/\rho$.

Add every branch vertex of their connecting subtree. Such a tree
has fewer branch vertices than leaves, so the number of vertices
added is at most the number of selected vertices. Since
$C\le(1+\eta)B$ and $\rho=\eta^2 B$, the size bound in \Cref{def:guess}
covers this set, including the singleton case. Adding these vertices
does not change the connecting subtree. The guess survives because
$A\subseteq V(O)$ and $V$ contains $V(O)$.
\end{proof}

Call a guess satisfying \Cref{lem:guess} \emph{correct}. Fix such a
guess for the remaining cost analysis.

\subsection{Carrying a purchase to a higher price}\label{sec:carry}

We compare growth at two prices using the same optimum tree $O$.
This comparison will let the reduction reuse a purchase when the price
increases. Write $e_\lambda=C-L_\lambda$ for the slack in the ordinary
lower bound.

\begin{lemma}[Assigned-growth bounds]\label{lem:assigned-growth}
Fix a correct guess with retained vertex set $V$ and compulsory set
$A\subseteq V(O)$, where $O$ is the metric optimum tree. In ordinary
growth at price $\lambda$, let $Y_\lambda$ be the nonroot growth and
$L_\lambda$ the quota lower bound. The assigned-growth vector $w_\lambda$
satisfies
\begin{equation*}
 w_\lambda(V)=Y_\lambda,\qquad w_\lambda(O)\ge L_\lambda,\qquad
 w_\lambda(v)\le\lambda\quad\text{for }v\notin A.
\end{equation*}
\end{lemma}
\begin{proof}
The identity assigns every unit of nonroot growth exactly once. The first
inequality follows because all compulsory vertices belong to $O$ and
vertices outside $O$ can receive at most their initial funds. The last
inequality holds because a noncompulsory vertex receives only its actual
payment.
\end{proof}

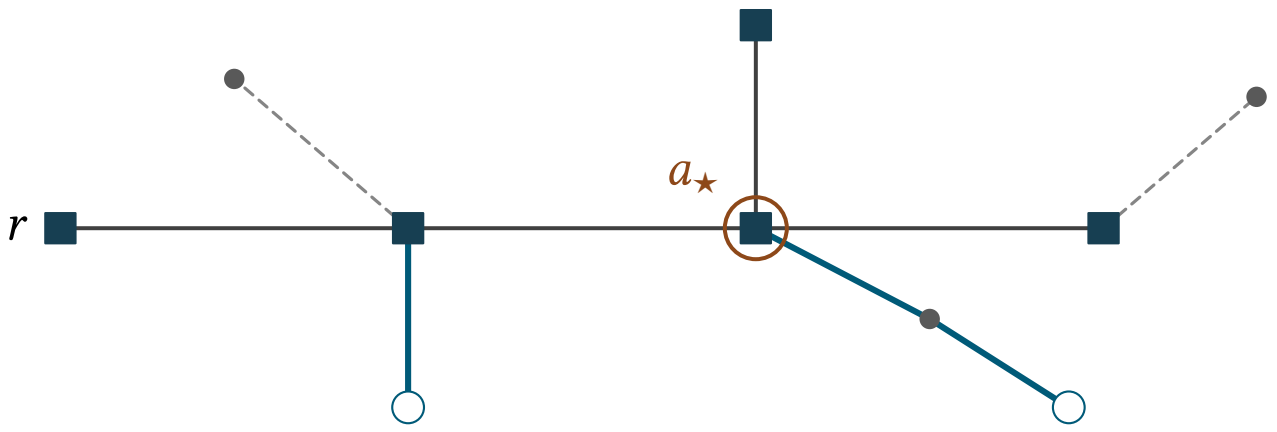
\begin{figure}[tbp]
\centering
\begin{tikzpicture}[paper diagram,x=1.15cm,y=.79cm]
 \draw[paper edge] (0,0)--(2,0)--(4,0)--(6,0) (4,0)--(4,1.7);
 \draw[paper blue] (2,0)--(2,-1.5) (4,0)--(5,-.76)--(5.8,-1.5);
 \draw[paper guide] (2,0)--(1,1.25) (6,0)--(6.88,1.1);
 \foreach \x/\y in {0/0,2/0,4/0,6/0,4/1.7}
   {\node[paper terminal] at (\x,\y) {};}
 \foreach \x/\y in {2/-1.5,5.8/-1.5}
   {\node[paper vertex,draw=link] at (\x,\y) {};}
 \foreach \x/\y in {5/-.76,1/1.25,6.88/1.1}
   {\node[paper dot] at (\x,\y) {};}
 \draw[figureaccent,line width=.75pt] (4,0) circle[radius=2.05mm];
 \node[above left=4pt,text=figureaccent] at (4,0) {$a_\star$};
 \node[left=2pt] at (0,0) {$r$};
\end{tikzpicture}
\caption{The two-price comparison uses the minimal subtree $P$ of
$O$ spanning $A\cup(I\cap V(O))$. The dark edges span the compulsory
vertices $A$, shown as squares. The marked vertex $a_\star$ is a
compulsory branch vertex of that dark subtree. Blue edges extend the
subtree to the additional vertices
of $I\cap V(O)$, shown as hollow circles. Dashed branches of $O$ lie
outside $P$.}
\label{fig:subtree}
\end{figure}

\begin{lemma}[Comparing growth at two prices]\label{lem:compare-prices}
Fix a correct guess and nonnegative prices $\mu\le\lambda$.
Let $C$ be the optimum metric $k$-MST cost, $L_\lambda$ the quota
lower bound, and $e_\lambda=C-L_\lambda$ the slack.
For every retained vertex set $I$, its covered paid growth
$Z_\lambda(I)$ and earlier assigned growth $w_\mu(I)$ satisfy
\begin{equation*}
 L_\lambda-Z_\lambda(I)\le C+e_\lambda-w_\mu(I).
\end{equation*}
\end{lemma}
\begin{proof}
Let $P$ be the minimal subtree of $O$ spanning the compulsory vertices
and the vertices common to $I$ and $O$. At price $\mu$, each nonroot
component assigning growth to one of these common vertices crosses an
edge of $P$, since $P$ also contains the root. Vertices of $I$ outside $O$
are noncompulsory and receive at most their initial funds. Hence
\begin{equation*}
             w_\mu(I)\le c(P)+\mu |I\setminus V(O)|.
\end{equation*}
The two terms bound the assignments to vertices inside and outside $O$,
respectively, using feasible edge loads on $P$ for the former.

At the later price, partition the contributions to
$Y_\lambda-Z_\lambda(I)$ by which comparison subtree they meet.

\begin{enumerate}[label=(\roman*)]
\item Components missing $O$ also miss $I$, since the subtraction
removes all paid growth meeting $I$. Their total growth is at most
$\lambda|V\setminus(V(O)\cup I)|$, the available funds on vertices in
neither set.

\item Components meeting $O$ but missing $P$ cross an edge of $O$
outside $P$. Their total growth is at most $C-c(P)$ by feasibility
of the loads on those edges.

\item For the remaining components, compare growth with load on $P$.
At a fixed time, let $a$
count components meeting $A$, let $b$ count the other active components
meeting $P$ and missing $I$, and let $f$ count the remaining active
components meeting $P$. We claim that the load rate on $P$ is at least
\begin{equation*}
                              2(a-1)+2b+f.
\end{equation*}
The rate has three contributions.

\begin{itemize}
\item Suppress the degree-two vertices outside $A$ in the subtree
spanning $A$. Every branch vertex is in $A$ by the choice of the guess,
so the resulting tree has vertex set $A$. Color its vertices by their
compulsory components. Identifying vertices of the same color gives a
connected graph on $a$ colors, so at least $a-1$ edges of the tree
have endpoints of different colors. The paths in $O$ represented by
those edges are edge-disjoint, and each path receives a unit of load
from the component at each end. This gives $2(a-1)$.
\item A component counted by $b$ contains no required vertex of $P$
and hence no leaf of $P$. Since it meets $P$, it has at least two
boundary edges in $P$, giving $2b$.
\item Every component counted by $f$ avoids the root and crosses at
least one edge of $P$, giving $f$.
\end{itemize}

Each charge is to a specified component's side of an edge, so charges
on opposite sides can be added.

Let $g$ count the active nonroot components that meet $O$ and
miss $P$. Each contributes at least one to the load rate on
$E(O)\setminus E(P)$. The rate of growth counted in $Y_O$ is
$(a-1)+b+f+g$, since the root component is excluded. If
$\dot y_O(t)$ is the total load rate on $E(O)$ at time $t$, then
\begin{align*}
 \dot y_O(t)-\bigl((a-1)+b+f+g\bigr)
 &\ge \bigl(2(a-1)+2b+f+g\bigr)-\bigl((a-1)+b+f+g\bigr)\\
 &=a-1+b.
\end{align*}
The surviving growth of components meeting $P$ is $\int(a-1+b)\dd t$.
Feasible loads and \Cref{lem:ordinary-lower} give
\begin{equation*}
 \int(a-1+b)\dd t\le C-Y_O\le C-L_\lambda=e_\lambda.
\end{equation*}

\end{enumerate}

Subtract $\lambda(n-k)$ from the sum of the three bounds to obtain
\begin{align*}
 L_\lambda-Z_\lambda(I)
 &\le \lambda|V\setminus(V(O)\cup I)|+C-c(P)+e_\lambda-\lambda(n-k)\\
 &= C+e_\lambda-c(P)-\lambda|I\setminus V(O)|\\
 &\le C+e_\lambda-w_\mu(I).
\end{align*}
The equality uses $|V(O)|=k$. The last inequality uses $\mu\le\lambda$ and the bound
$w_\mu(I)\le c(P)+\mu|I\setminus V(O)|$.

\end{proof}

\begin{lemma}[Growth after adding edges]\label{lem:augmented-growth}
In an ordinary growth instance with compulsory set $A$, fix a
price $\lambda\ge 0$ and a vertex set $I$. Let $L_\lambda$ and
$Z_\lambda(I)$ denote the quota lower bound and the covered paid
growth in this run. Add nonnegative-length
edges incident to $A$, including a zero-length edge to $A$ for
each vertex of $I\setminus A$. The augmented lower bound satisfies
\begin{equation*}
 \widehat L_\lambda\le L_\lambda-Z_\lambda(I).
\end{equation*}
\end{lemma}
\begin{proof}
Synchronize the ordinary and
augmented runs by absolute time and induct over the combined sequence
of event times. We maintain three invariants after closing all
tight-edge mergers at each event time.

\begin{enumerate}
\item Every ordinary block is contained in an augmented block.
\item Every augmented block disjoint from $A$ coincides with an
ordinary block and has the same vertex balances.
\item Each vertex has at least as much cumulative active time in the
augmented run as in the ordinary run. Equality holds for vertices in
augmented blocks disjoint from $A$.
\end{enumerate}

At time zero before mergers, all blocks are singletons with equal
balances and zero active time. On any positive interval between
consecutive events, every vertex already absorbed into an augmented
compulsory block stays active at rate one, so its cumulative active
time increases at least as fast as in the ordinary run. Every
unabsorbed vertex belongs to a common noncompulsory block with
identical balances and the same fixed vertex payment order, so its
activity, payer, and remaining balances stay identical in both runs.
All three invariants therefore persist up to the next event time.

At an event time, both runs merge entire connected components of the
graph of tight crossing edges before any positive time elapses,
regardless of how ties among binary mergers are resolved. By
\Cref{lem:growth}, the load of a crossing edge is the sum of its
endpoints' cumulative active times and cannot exceed its length. Consider an ordinary tight edge whose endpoints
currently lie in distinct augmented blocks. By the active-time
invariant, its augmented load is at least its ordinary load (hence at
least its length), and feasibility prevents an overload, so it is also
tight in the augmented run. Every ordinary tight merger therefore stays
inside a single augmented block after the event, preserving the first
invariant.

Now consider any augmented block $S$ that remains disjoint from $A$
after the event. Every additional edge is incident to $A$, and
compulsory blocks stay compulsory as they merge, so the augmented tight
paths building $S$ use only original edges and previously unabsorbed
blocks. On those blocks, the two runs have identical endpoint active
times, so every edge along those tight paths is also tight in the
ordinary run. Any ordinary tight edge leaving $S$ would also be tight
in the augmented run and enlarge $S$. Thus after the event $S$ coincides
with an ordinary block, with identical pooled balances and cumulative
active times. This completes the
induction for arbitrary additional nonnegative edge lengths, zero-length
edges, and simultaneous events.

Write $c(t)$ and $\widehat c(t)$ for the numbers of compulsory
blocks in the two runs. The first invariant gives
$\widehat c(t)\le c(t)$. Write $p(t)$ and $\widehat p(t)$ for the
numbers of paying blocks, and $p_I(t)$ for the number of ordinary
paying blocks meeting $I$. The zero-length edges absorb $I$ into
compulsory blocks at time zero, so the second invariant gives
$\widehat p(t)\le p(t)-p_I(t)$. Both runs have one root block.
Integrate the nonroot counts, taking their values to be zero after
termination. This yields
\begin{align*}
 \widehat Y_\lambda
 &=\int(\widehat c(t)-1+\widehat p(t))\dd t\\
 &\le\int(c(t)-1+p(t)-p_I(t))\dd t
 =Y_\lambda-Z_\lambda(I).
\end{align*}
Subtracting $\lambda(n-k)$ gives the claimed bound.
\end{proof}

\begin{lemma}[Two-price comparison]\label{lem:carry}
Fix a correct guess, nonnegative rational prices $\mu\le\lambda$,
and a subset $I$ of the retained vertices. Let $C$ be the metric
optimum cost and let $L_\lambda$ be the quota lower bound, with
slack $e_\lambda=C-L_\lambda$.
\begin{enumerate}[label=(\alph*)]
\item The growth covered by $I$ at price
$\lambda$ and the growth assigned to $I$ at price $\mu$ satisfy
\begin{equation*}
 L_\lambda-Z_\lambda(I)\le C+e_\lambda-w_\mu(I).
\end{equation*}
\item Add nonnegative-length edges incident to compulsory vertices,
including a zero-length edge to a compulsory vertex for each vertex
of $I$ outside the compulsory set. The augmented lower bound
$\widehat L_\lambda$ satisfies
\begin{equation*}
                 \widehat L_\lambda\le L_\lambda-Z_\lambda(I).
\end{equation*}
\end{enumerate}
\end{lemma}
\begin{proof}
\begin{enumerate}[label=(\alph*)]
\item \Cref{lem:compare-prices} gives the comparison at $\mu$ and $\lambda$.
\item \Cref{lem:augmented-growth} gives the bound after adding edges.
\end{enumerate}
\end{proof}

\subsection{Buying the tree in pieces}\label{sec:pieces}

The two-price comparison bounds the growth removed by an entire
purchase. To pass between the empty and full purchases at the size
transition, we also need a bound while one piece is being switched.

\begin{definition}[Purchase price and prize tree]\label{def:purchase}
The threshold for the ordinary lower bound is $T=(1-d)B$. At a
purchase price $\mu$ with $L_\mu\ge T$, call the prize subroutine
with prizes $(1-\eta)w_\mu$. Denote its returned tree by $H$ and its
vertex set by $X$.
\end{definition}

\begin{lemma}[Cost of the prize tree]\label{lem:purchase-cost}
Fix a correct guess. Let $C$ be the optimum metric $k$-MST cost
and $T$ the purchase threshold. Fix a purchase price $\mu$ with
$L_\mu\ge T$. Let $H$ be the rooted prize
tree for prizes $(1-\eta)w_\mu$ and saving $\kappa$, and let
$X=V(H)$. Its cost satisfies
\begin{equation*}
 \frac{c(H)}2\le
 (1-\eta)w_\mu(X)-(1-\eta)L_\mu+(1-\kappa)C.
\end{equation*}
\end{lemma}
\begin{proof}
The prizes are nonnegative and their root coordinate is zero by
\Cref{def:assigned-growth} and $0<\eta<1$. Apply the prize comparison
of \Cref{thm:prize} with comparison tree $O$, and use
$w_\mu(O)\ge L_\mu$ from \Cref{lem:assigned-growth}.
\end{proof}

\begin{lemma}[Piece costs]\label{lem:piece-costs}
Fix a correct guess with $h=\eta B$ and $\rho=\eta^2 B$, and let
$H$ be the purchased tree. In polynomial time one can cover its
vertices by connected pieces using disjoint subsets of its edges,
assign each vertex to a piece containing it, and link each piece
to $A$ at cost at most $\rho$. A piece's \emph{purchase bill} is
the sum of its edge costs and the link cost. Each bill is at most
$3h+\rho$, their sum $b$ is at most $(1+\eta)c(H)+\rho$, and there
are at most $1+c(H)/h$ pieces.
\end{lemma}
\begin{proof}
Delete every edge of $H$ whose cost is at least $h$. Each piece
constructed below connects independently to $A$ through its own link.
Root each remaining component arbitrarily and partition its edges into
connected pieces with cost at least $h$ and less than $3h$, together
with one remainder of cost less than $h$. To obtain this partition,
process vertices from the leaves upwards. At a vertex, accumulate child
remainders with their incident edges one at a time, closing a piece as
soon as its cost reaches $h$. Each item has cost less than $2h$, so a
newly closed piece has cost less than $3h$. Start the next piece at the
same vertex and pass the final remainder upwards. Include singleton
remainders and isolated vertices. The pieces have disjoint edge sets
but may share vertices. Assign every vertex of $H$ to one piece
containing it, using any fixed order.

For each piece, choose a link from one of its vertices to a nearest
compulsory vertex. Its cost is at most $\rho$. Let $j$ be the number of discarded edges of
cost at least $h$, and let $p_{\mathrm{full}}$ be the number of full
pieces. Deleting $j$ edges splits $H$ into $j+1$ connected components,
yielding at most $j+1$ remainders. Each of the $j$ discarded edges and
each full piece uses a disjoint edge subset of $H$ of cost at least
$h$, so $j+p_{\mathrm{full}}\le c(H)/h$. The total number of pieces is
therefore at most $(j+1)+p_{\mathrm{full}}\le 1+c(H)/h$. Let $b$ denote
the sum of the bills for all pieces. Then
\begin{equation*}
 b\le c(H)+\rho\bigl(1+c(H)/h\bigr)=(1+\eta)c(H)+\rho.
\end{equation*}
The equality uses the definitions of $h$ and $\rho$. Each individual
bill is at most $3h+\rho$, by the cost bound for a piece and its link.
\end{proof}

\begin{definition}[Enabled and switching pieces]\label{def:piece-switch}
For each piece from \Cref{lem:piece-costs}, give each assigned vertex
outside $A$ one additional edge to its compulsory link endpoint.
An enabled piece has all these edges at length zero. Keep all such
additional edges present throughout the search. When an edge is disabled, give it length $B$ plus the largest retained metric
distance. This is strictly longer than its ordinary parallel edge. To
switch a piece on or off, vary all of its additional lengths together
along a rational segment between this disabled length and zero. During
the switch, count the full bill of that piece, and retain that bill
even when returning a limiting trace at a switch endpoint or interior
parameter.
\end{definition}

\begin{lemma}[Expanding purchased connections]\label{lem:expand-purchases}
Disabled additional edges leave ordinary growth unchanged. For
a candidate tree $S$ with charged pieces $\mathcal P$, let $b_P$
be the bill of piece $P$. Expansion gives a connected metric
subgraph $R$ satisfying
\begin{equation*}
 V(S)\subseteq V(R),\qquad
 c(R)\le\ell(S)+\sum_{P\in\mathcal P} b_P.
\end{equation*}
\end{lemma}
\begin{proof}
A disabled edge has the same cut loads as its shorter ordinary
parallel edge. Its endpoints merge by the time the ordinary edge
becomes tight, so the disabled edge does not participate in growth.
Each additional edge belonging to an enabled or switching
piece is replaced by a path inside its own purchased piece together
with that piece's link to $A$. Each disabled additional edge in a
candidate is replaced by its ordinary parallel edge. These replacements
preserve connectivity and retain $V(S)$. For each charged piece,
the union of the replacement paths is contained in that piece and
its link, of total cost $b_P$. Each remaining replacement costs at
most the length of the edge it replaces. Summing gives the asserted
inequality.
\end{proof}

\begin{lemma}[Empty and full purchase bounds]\label{lem:purchase-endpoints}
Fix a correct guess, saving $\kappa$, and threshold
$T=(1-d)B$ with $d=\kappa/3$ and $0<\eta<d/10$. Let $C$ be the
optimum metric $k$-MST cost.
\begin{enumerate}[label=(\alph*)]
\item At a price with
ordinary lower bound $L_\lambda\le T$, the empty purchase has
lower bound at most $(1-d)C$.
\item Let $X$ be the vertex set of the prize tree bought at price $\mu$
with $L_\mu\ge T$, and let $b$ be its full bill. If $\lambda\ge\mu$
and $L_\lambda\ge T$, the fully purchased lower bound
$\widehat L_\lambda$ satisfies
\begin{equation*}
 \widehat L_\lambda+b/2
 \le L_\lambda-Z_\lambda(X)+b/2
 \le (1-d+5\eta)C .
\end{equation*}
\end{enumerate}
\end{lemma}
\begin{proof}
\begin{enumerate}[label=(\alph*)]
\item For the empty purchase, $L_\lambda\le T=(1-d)B\le(1-d)C$
by \Cref{def:purchase,lem:guess}. Disabled edges do not change
that bound by \Cref{lem:expand-purchases}.
\item Consider any later price $\lambda$ that is no smaller than $\mu$ and
whose ordinary lower bound is at least $T$. Bound the augmented
lower bound by the two-price comparison and the purchase bill by
the cost of $H$ and its links to $A$. This gives
\begin{align*}
 L_\lambda-Z_\lambda(X)+b/2
 &\le C+e_\lambda-w_\mu(X)+(1+\eta)c(H)/2+\rho/2\\
 &\le C+e_\lambda-(1-\eta^2)L_\mu
       +(1+\eta)(1-\kappa)C+\rho/2\\
 &\le (1-d+5\eta)C.
\end{align*}
The first line uses \Cref{lem:carry,lem:piece-costs}. The second uses
\Cref{lem:purchase-cost} and drops $-\eta^2w_\mu(X)$. For the last
line, substitute $L_\mu=C-e_\mu$, with $e_\mu\ge 0$ by
\Cref{lem:ordinary-lower}, so that the second line
equals
\begin{equation*}
 e_\lambda+e_\mu+\eta^2 L_\mu+(1-\kappa+\eta-\eta\kappa)C+\rho/2.
\end{equation*}
Both slacks satisfy $e_\lambda,e_\mu\le(d+\eta)C$, because each
relevant lower bound is at least $(1-d)B\ge\frac{1-d}{1+\eta}C$ and
$1-\frac{1-d}{1+\eta}=\frac{d+\eta}{1+\eta}\le d+\eta$. Bounding
$L_\mu$ by $C$, dropping $-\eta\kappa C\le 0$, and
using $\rho=\eta^2 B\le\eta^2 C$ yields
\begin{equation*}
 \bigl(1+2d-\kappa+3\eta+\tfrac{3}{2}\eta^2\bigr)C
 \le (1-d+5\eta)C,
\end{equation*}
where the last inequality uses $d=\kappa/3$ and $\eta<1$.

\Cref{lem:carry}(b) bounds the augmented lower bound by
$L_\lambda-Z_\lambda(X)$, proving the stated full-purchase bound.
\end{enumerate}
\end{proof}

\begin{lemma}[Switching at the threshold]\label{lem:piece-order}
Let $X$ be the vertices of a purchased tree split into pieces
with total bill $b$ and individual bill at most $3h+\rho$. At a
price $\lambda$ where the ordinary lower bound $L_\lambda$ equals
the threshold $T$, one can switch from the empty to the full
purchase one piece at a time in a polynomial-time computable order.
At every state of the forward or reverse order, if $\widehat L$ is
the augmented lower bound and $B_*$ the bill including any piece
in motion, then
\begin{equation*}
 \widehat L+B_*/2\le
 \max\{L_\lambda,L_\lambda-Z_\lambda(X)+b/2\}+(3h+\rho)/2.
\end{equation*}
\end{lemma}
\begin{proof}
Assign each contribution to
$Z_\lambda(X)$ to a piece that is assigned a vertex of its contributing
component. Such a piece exists by the definition of $Z_\lambda(X)$.
For piece $j$, let $z_j$ be its assigned growth and $b_j$ its bill.

Order the $m$ pieces with $z_i-b_i/2\ge0$ first, then those
with $z_i-b_i/2<0$. For $0\le j\le m$, let $I_j$ be the
vertices assigned to the first $j$ pieces, $B_j=\sum_{i\le j}b_i$
their bill, and $G_j=\sum_{i\le j}(z_i-b_i/2)$ their gain.
The sign order implies
\begin{equation*}
 G_j\ge\min\{G_0,G_m\}
 =\min\{0,Z_\lambda(X)-b/2\}.
\end{equation*}
Every contribution assigned to the prefix meets $I_j$, so
$Z_\lambda(I_j)\ge\sum_{i\le j} z_i$. During the switch of
piece $j+1$, the first $j$ pieces are enabled and
$B_*\le B_j+b_{j+1}$. The additional-edge bound of
\Cref{lem:carry}(b) applies to $I_j$ even with the partially
shortened edges. Thus
\begin{align*}
 \widehat L+B_*/2
 &\le L_\lambda-Z_\lambda(I_j)+B_j/2+b_{j+1}/2\\
 &\le L_\lambda-G_j+b_{j+1}/2\\
 &\le \max\{L_\lambda,L_\lambda-Z_\lambda(X)+b/2\}+(3h+\rho)/2 .
\end{align*}
When a prefix is complete and no piece is in motion, omit
$b_{j+1}/2$. The same states are traversed in reverse, so the
bound holds in either direction. The $z_i$ are sums of observed
growth contributions and the order costs polynomial time to compute.
\end{proof}

\begin{figure}[tbp]
\centering
\begin{tikzpicture}[paper diagram,x=1.47cm,y=.68cm]
 \draw[paper arrow] (-.15,0)--(4.52,0) node[right]{$j$};
 \draw[paper arrow] (0,-1.35)--(0,3.55);
 \draw[paper guide] (0,-1)--(4,-1);
 \node[left] at (0,-1) {$-1$};
 \draw[paper blue] (0,0)--(1,2)--(2,3);
 \draw[paper dashed accent] (2,3)--(3,2)--(4,-1);
 \node[above left=1pt,text=link] at (.5,1) {$+2$};
 \node[above=3pt,text=link] at (1.5,2.5) {$+1$};
 \node[above=3pt,text=figureaccent] at (2.5,2.5) {$-1$};
 \node[above right=2pt,text=figureaccent] at (3.5,.5) {$-3$};
 \node[below left,inner sep=2pt] at (0,0) {$0$};
 \foreach \x/\y in {1/2,2/3,3/2,4/-1}{
   \node[paper dot,fill=ink] at (\x,\y) {};
   \draw[paper edge] (\x,-.075)--(\x,.075);
   \node[below,inner sep=3pt] at (\x,-.075) {$\x$};
 }
\end{tikzpicture}
\caption{Cumulative gain after buying the first $j$ pieces in
\Cref{lem:piece-order}. Each signed label gives one piece's gain
$z_j-b_j/2$, and the height gives the cumulative gain. The four gains
are $2,1,-1,-3$. The solid blue segments buy the positive-gain pieces,
and the dashed orange segments buy the rest. Every completed prefix has gain at least
the smaller of the empty and full purchase gains, here $-1$. During a
switch, the half-bill of the piece in motion is charged separately.}
\label{fig:purchase-order}
\end{figure}
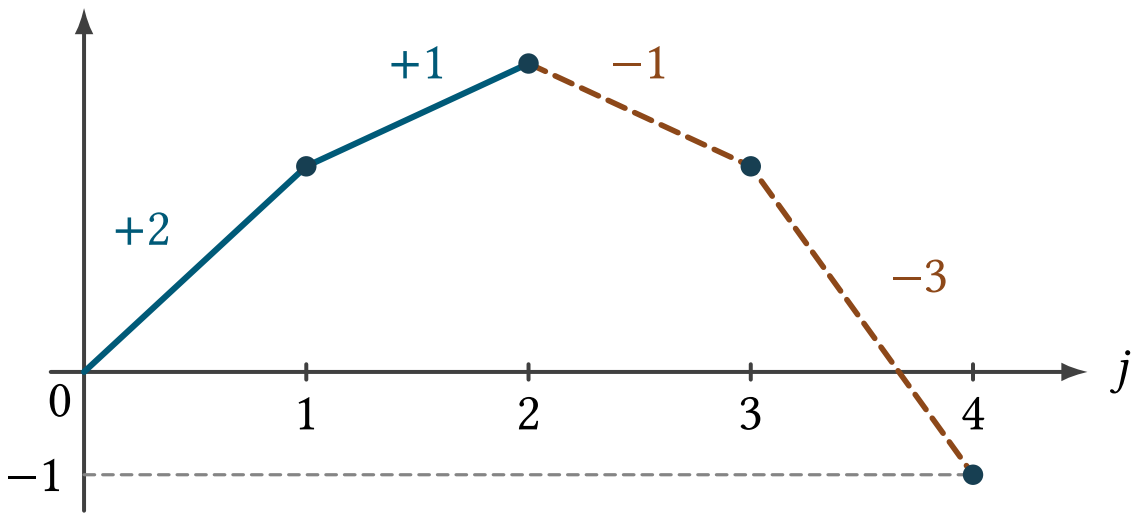

\subsection{Two searches and reconstruction}\label{sec:sweep}

The first search either finds a candidate without a purchase or sets
the price for the prize subroutine. If a purchase is needed, the second
search reuses its pieces to find a size transition.

\begin{definition}[Candidate record]\label{def:candidate}
A candidate is a pair $(S,\mathcal P)$ of a recorded tree and the
pieces charged for its purchase, including any piece in motion
according to \Cref{def:piece-switch}. For an empty purchase,
$\mathcal P=\varnothing$.
\end{definition}

\begin{lemma}[Candidates from the two price searches]\label{lem:price-search}
For every correct guess, the two searches return a candidate
$(S,\mathcal P)$ at a price $\lambda\ge 0$. If $N$ is the number of
calls to the prize subroutine for this guess, then
\begin{equation*}
 N\le 1,
 \qquad
 |V(S)|\ge k,
 \qquad
 \lambda>0\ \Longrightarrow\ |V(S)|=k.
\end{equation*}
The charged set $\mathcal P$ is empty, is the full set of purchased
pieces, or equals $\{P_1,\ldots,P_j\}$ for a prefix of the threshold
order $P_1,\ldots,P_m$. In the last case, only $P_j$ can be in motion.
\end{lemma}
\begin{proof}
Put $\Lambda=4(1+\eta)B$. Let $s_0(\lambda)$ be the ordinary pruned
size. Once a tree is purchased, let $s_1(\lambda)$ be the fully
purchased pruned size. Since $\Lambda>\rho$, the payment bound of
\Cref{lem:growth}(c) prevents exhaustion at $\Lambda$. Thus no
component is pruned there, and each available size at $\Lambda$ is
$n\ge k$.

\begin{enumerate}
\item For the first search, if $L_0\ge T$, set $\mu=0$. If
$L_0<T$ and $s_0(0)\ge k$, return the empty-purchase candidate
at zero. In the remaining case, define
\begin{equation*}
 P(\lambda)\coloneqq
 [\,s_0(\lambda)\ge k\,]\lor[\,L_\lambda\ge T\,].
\end{equation*}
Here brackets denote truth values. We have $P(0)=0$ and
$P(\Lambda)=1$. By \Cref{lem:trace-search}, find a common limiting
price $\mu$ and denote its false and true limiting sizes by
$s_-$ and $s_+$, respectively. The false trace has $s_-<k$.
By \Cref{lem:growth-continuity}, its values of $L$ converge to
$L_\mu$, so $L_\mu\le T$. If $s_+\ge k$,
\Cref{lem:transition} yields $|V(S)|=k$ in the ordinary graph.
If $s_+<k$, the true trace satisfies $L_\mu\ge T$, so
$L_\mu=T$ and the empty-purchase trace of size $s_-$ is available
at the threshold.

\item In either case reaching a purchase, $L_\mu\ge T$. Call the
prize subroutine once and form its pieces. If the purchase was made
because $L_0\ge T$ and $s_1(0)\ge k$, return the fully purchased
zero-price candidate. In the threshold case, traverse the switches
from the empty trace of size $s_-<k$ to the fully purchased run.
Use \Cref{lem:piece-order} for the order. Whenever consecutive
endpoint sizes bracket $k$, \Cref{lem:transition} returns a
$k$-vertex candidate on that segment. Apply the fixed-input part
of the same lemma if a limiting trace at an endpoint and its
deterministic run bracket $k$. Hence if the algorithm has not
returned, then $s_1(\mu)<k$.

\item For the second search, use the predicate $[\,s(\lambda)\ge k\,]$
on $[\mu,\Lambda]$, where
\begin{equation*}
 s(\lambda)=
 \begin{cases}
 s_0(\lambda),& L_\lambda<T,\\
 s_1(\lambda),& L_\lambda\ge T.
 \end{cases}
\end{equation*}
The lower endpoint has $s(\mu)=s_1(\mu)<k$ and the upper
endpoint has $s(\Lambda)=n\ge k$. Record both runs and the
threshold comparison in the trace search. If the search has
not already returned an exact-size candidate, it gives a price
$\lambda_*$ with limiting sizes $s_-<k\le s_+$. When both
traces select the same graph, use the fixed-input case of
\Cref{lem:transition}. When they select different graphs,
\Cref{lem:growth-continuity} gives
$L_{\lambda_*}\le T\le L_{\lambda_*}$, hence $L_{\lambda_*}=T$.
Connect the two traces by the forward or reverse order of
\Cref{lem:piece-order}. The finite sequence of sizes starts
below $k$ and ends at or above $k$, so some adjacent endpoint
sizes bracket $k$. Apply \Cref{lem:transition} on that segment,
or at its endpoint if the two sizes are limiting and deterministic
sizes at the same input.
\end{enumerate}

Only step 2 calls the subroutine, so $N\le1$. In each switch the
charged pieces are the completed prefix together with the switching
piece. If there is no switch, the charged set is empty or full.
The returns that permit $|V(S)|>k$ are pruned trees at price zero.
For these outputs, \Cref{lem:pruned-cost} gives
$\ell(S)\le 2\widehat L_0$ in the candidate graph, where
$\widehat L_0=L_0$ for an empty purchase. Expansion and trimming
are as in \Cref{lem:expand-purchases,lem:metric-closure}. The
continuity of $Z_\lambda(X)$ from \Cref{lem:growth-continuity}
gives the same threshold bound for limiting traces.
\end{proof}

\begin{algorithm}[H]
\caption{The reduction to one prize tree per guess}
\label{alg:reduction}
\small
\KwIn{Connected undirected graph $G=(V_0,E_0)$ with nonnegative rational edge costs $c^0$, quota $1\le k\le |V_0|$, fixed rational parameters $0<\kappa<1/2$, $d=\kappa/3$, $0<\eta<d/10$, and a deterministic polynomial-time subroutine for the prize comparison of
\Cref{thm:prize} with parameter $\kappa$.}
\KwOut{A tree on exactly $k$ vertices in $G$.}
\If{a component of zero-cost edges has at least $k$ vertices}{
  \Return its spanning tree trimmed to $k$ vertices\;
}
Find $\tau_k$ by adding edges in nondecreasing order of $c^0$ and compute $\bar c$ by \Cref{lem:integer-costs}\;
Compute the shortest-path pseudometric $c$ for $\bar c$ and set $\mathcal C\gets\varnothing$\;
\ForEach{cost guess $B$ of \Cref{def:guess} and nonempty $A\subseteq V_0$ with $|A|\le 2+4(1+\eta)/\eta^2$}{
  Set $\rho\gets\eta^2 B$, $h\gets\eta B$, $T\gets(1-d)B$, and let $V$ be the $\rho$-neighborhood of $A$\;
  \If{$|A|>k$ or $|V|<k$}{\Continue to the next guess\;}
  Take the first vertex of $A$ as $r$ and choose a designated edge of length at most $\rho$ to $A$ for each $v\in V\setminus A$\;
  Run the first search on $[0,4(1+\eta)B]$ using \Cref{alg:trace-search}\AlgoComment*[r]{Stop or locate $\mu$}
  \If{the search returns a tree $S$ without a purchase}{
    Record $(S,\varnothing)$ in $\mathcal C$ and \Continue to the next guess\;
  }
  Compute $w_\mu$ and call the prize subroutine on $(1-\eta)w_\mu$ to obtain $H$\;
  Partition $H$ into pieces using $h$, assign each vertex of $H$ to one piece, and link each piece to $A$. Form the additional edges\;
  \eIf{$\mu=0$ because $L_0\ge T$}{
    \If{the fully purchased tree $S$ at $\mu=0$ has at least $k$ vertices}{
      Record $(S,\mathcal P_{\mathrm{all}})$ in $\mathcal C$ with all pieces active and \Continue to the next guess\;
    }
  }{
    Switch the pieces on at $\mu$ in the order of \Cref{lem:piece-order} and check each switch endpoint\;
    \If{a size transition across $k$ occurs}{
      Interpolate by \Cref{lem:transition} to obtain $S$. Record $(S,\mathcal P)$ in $\mathcal C$ with the active pieces and any piece in motion, and \Continue to the next guess\;
    }
  }
  Run the second search on $[\mu,4(1+\eta)B]$ using \Cref{alg:trace-search}, with full purchase when $L_\lambda\ge T$ and empty purchase otherwise\;
  Interpolate by \Cref{lem:transition} at the size transition. If the limiting traces choose different graphs, switch pieces in the order of \Cref{lem:piece-order}. Record $(S,\mathcal P)$ with the active pieces and any piece in motion\;
}
\ForEach{recorded pair $(S,\mathcal P)\in\mathcal C$}{
  Replace each additional edge from a piece in $\mathcal P$ by its path through the piece and link to $A$. Replace other additional edges by their ordinary parallel edges\;
  Expand metric edges along shortest paths under $\bar c$ in $G$, take a spanning tree, and trim it to $k$ vertices\;
}
\Return a resulting tree of minimum $\bar c$-cost\;
\end{algorithm}

\subsection[\texorpdfstring{Proof of Theorem~\ref*{thm:reduction}}{Proof of the reduction theorem}]{Proof of \Cref{thm:reduction}}

\begin{proof}[Proof of \Cref{thm:reduction}]
The zero-cost case follows from \Cref{lem:zero-instance}. Otherwise,
fix a correct guess from \Cref{lem:guess}, and take the candidate from
\Cref{lem:price-search}. Expand its connections as in
\Cref{lem:expand-purchases}. Its cost has three charges.

\begin{itemize}
\item Twice the half-cost bound for either purchase, at most
$2(1-d+5\eta)C$ by \Cref{lem:purchase-endpoints}.
\item At most $3h+\rho$ for the single piece in motion, by
\Cref{lem:piece-order}.
\item At most $2\rho$ for size interpolation, by \Cref{lem:transition}.
\end{itemize}

Restoring the purchased connections therefore yields cost at most
\begin{align*}
 2(1-d+5\eta)C+(3h+\rho)+2\rho
 &= 2(1-d+5\eta)C+3\eta B+3\eta^2B\\
 &\le (2-2d+13\eta+3\eta^2)C\\
 &\le (2-2d+14\eta)C.
\end{align*}
The equality uses $h=\eta B$ and $\rho=\eta^2 B$. The inequalities
use $B\le C$ and $3\eta<1$. A switch-free output omits the
switching charge, and a zero-price output can be trimmed without
a cardinality charge since the size term in the pruning estimate
vanishes at price zero by \Cref{lem:pruned-cost}. By
\Cref{lem:metric-closure}, expansion and trimming preserve this upper
bound on the rounded cost. Thus the returned tree $F$ satisfies
$\bar c(F)\le RC$ for $R=2-2d+14\eta<2$, since $\eta<d/10$.
Applying \Cref{lem:integer-costs} and using $1/M\le 6\eta$ gives
\begin{equation*}
  c^0(F)\le (R+1/M)\OPT
  \le (2-2\kappa/3+20\eta)\OPT.
\end{equation*}

After preprocessing, the searches use only the rounded metric, the
quota, the guess $(B,A)$, and observed growth data.
\Cref{lem:guess} gives the enumeration and bit bounds. The partition
in \Cref{lem:piece-costs} has only linearly many pieces, since each
piece either contains an edge of $H$ or is the remainder of a distinct
component. Each price or switch search is polynomial by
\Cref{lem:trace-search}, and each guess invokes the prize algorithm
at most once by \Cref{lem:price-search}. Trying all guesses and retaining the cheapest
feasible candidate proves \cref{thm:reduction}.
\end{proof}

\section[\texorpdfstring{Choice of parameters and proof of Theorem~\ref*{thm:main}}{Choice of parameters and proof of Theorem 1}]{Choice of parameters and proof of \Cref{thm:main}}\label{sec:parameters}

The prize comparison in \Cref{thm:prize} supplies the saving
parameter in \Cref{thm:reduction}. We first approach the limiting
factor, then verify one rational choice of parameters for the explicit
factor $1.94281$.

\begin{restatedtheorem}{thm:main}
\thmMainBody
\end{restatedtheorem}

\subsection{The limiting family of guarantees}

We use the attainable savings of \Cref{lem:attainable-saving}.

\begin{proof}[Proof of \Cref{thm:main} (general $\delta$)]
Fix any positive constant $\delta$. By \Cref{lem:attainable-saving},
choose admissible rational parameters $\alpha\in(1,2)$
and $\xi\in(0,(\alpha-1)/4)$ whose resulting saving $\kappa$ satisfies
\begin{equation*}
  \left(\frac{3}{2}-\sqrt{2}\right)-\kappa<\frac{3\delta}{4}.
\end{equation*}
Since $(\alpha,\xi)$ is admissible, we have
$0<\kappa<3/2-\sqrt{2}<1/2$ by \Cref{lem:attainable-saving}, so
the subroutine of \Cref{thm:prize} is available for this value of $\kappa$. Next choose a positive
rational $\eta$ satisfying
\begin{equation*}
  \eta<\min\left\{\frac{\delta}{40},\,\frac{\kappa}{30}\right\}.
\end{equation*}
Setting $d=\kappa/3$, we have $\eta<d/10$, so all hypotheses of
\Cref{thm:reduction} hold. Its combination with \Cref{thm:prize}
yields a tree on exactly $k$ vertices in the input graph whose
approximation factor is
at most
\begin{align*}
  2-\frac{2\kappa}{3}+20\eta
  &=1+\frac{2\sqrt{2}}{3}
    +\frac{2}{3}\left(\frac{3}{2}-\sqrt{2}-\kappa\right)+20\eta\\
  &<1+\frac{2\sqrt{2}}{3}+\frac{\delta}{2}+\frac{\delta}{2}
  =1+\frac{2\sqrt{2}}{3}+\delta.
\end{align*}
The first equality adds and subtracts two thirds of $3/2-\sqrt{2}$. The
strict inequality substitutes the chosen bounds on
$(3/2-\sqrt{2})-\kappa$ and $\eta$. Because $\alpha$, $\xi$, and $\eta$
are fixed constants independent of the input, \Cref{thm:prize} and
\Cref{thm:reduction} guarantee that the combined algorithm is
deterministic and runs in time polynomial in the total binary input
length.
\end{proof}

\subsection{An explicit factor of 1.94281}\label{sec:explicit-factor}

\begin{proof}[Proof of \Cref{thm:main} (explicit factor $1.94281$)]
To establish the explicit decimal bound without passing to a limit,
choose the rational constants
\begin{equation*}
  \alpha=\frac{7071}{5000},\qquad
  \xi=\frac{1}{100000000},\qquad
  \eta=\frac{1}{100000000}.
\end{equation*}
Here $\alpha=1.4142$ approximates $\sqrt{2}$, $\xi=10^{-8}$ fixes the
accuracy of the metric test, and $\eta=10^{-8}$ fixes the accuracy of
the reduction. In \Cref{lem:integer-costs} this gives $M=2^{24}$,
since $2^{-24}\le 6\eta<2^{-23}$. The rounding loss is thus included
in the $20\eta$ term. Substituting these exact values into the definitions of
$\beta$, $\gamma$, and $\kappa$ yields
\begin{equation*}
  \beta=\frac{2929}{10000},\qquad
  \gamma=\frac{35354999}{25000000},\qquad
  \kappa=\frac{30329792071}{353549990000}.
\end{equation*}
Direct comparison of these positive fractions verifies both prize
admissibility conditions $1<\alpha<2$ and $0<\xi<(\alpha-1)/4$.
Moreover,
\begin{equation*}
  \kappa>\frac{85786}{1000000}>30\eta.
\end{equation*}
The first inequality follows by cross-multiplying positive denominators
($30329792071\cdot 1000000 > 85786\cdot 353549990000$), and the second
holds because $30\eta=3/10000000$. Thus the reduction accuracy
condition $0<\eta<\kappa/30$ also holds, and both \Cref{thm:prize} and
\Cref{thm:reduction} apply.

Substituting these exact fractions for $\kappa$ and $\eta$ into the
approximation ratio of \Cref{thm:reduction} and clearing a common
denominator yields
\begin{equation*}
  2-\frac{2\kappa}{3}+20\eta
  =\frac{1030320283993997}{530324985000000}
  <\frac{194281}{100000}.
\end{equation*}
The resulting ratio is approximately
$1.9428092455308267\ldots$, and the strict inequality follows by
cross-multiplying the positive denominators
($1030320283993997\cdot 100000 < 194281\cdot 530324985000000$). Because
these rational parameters are fixed independently of the input,
\Cref{thm:reduction} with the subroutine of \Cref{thm:prize} runs
deterministically in time polynomial in the total binary input length.
It returns a $k$-vertex tree in the input graph with approximation ratio at most
$1.94281$.
\end{proof}

\section*{AI use statement}
The authors used OpenAI Astra, Codex, and Gemini~4~Neon to help
develop and refine mathematical ideas, review the literature, and
check mathematical arguments and numerical parameters. They also
used these tools to improve the manuscript's organization, exposition,
and LaTeX formatting. The authors directed the research and take full
responsibility for the content of the paper.

\clearpage
\bibliographystyle{alpha}
\bibliography{references}

\clearpage
\appendix
\crefalias{section}{appendix}
\crefalias{subsection}{appendix}

\section{Keeping the scale width out of the polynomial degree}
\label{sec:colors}

Use the metric test data of \Cref{def:metric-test} and the scale
bound $K$ of \Cref{def:scale}. We improve the arithmetic-operation
bound for \Cref{lem:direct-tests,lem:offer-computation} by using the
color sets below.

\subsection{A family of maps that separates small sets}

\begin{lemma}[Separating color maps]\label{lem:color-family}
For $K\ge 2$ and an $n$-vertex set $V$, there is a family of at
most $2^{O(K\log K)}n$ maps from $V$ to at most $2^{4K}$ colors.
For every $U\subseteq V$ with $|U|\le4K$, the family contains
a map $f$ for which $|f(U)|=|U|$. The family can be enumerated in time
polynomial in its size and $n$.
\end{lemma}
\begin{proof}
Number the $n$ vertices in binary. Consider every projection
to at most $4K$ bit positions, and regard the resulting bit
string as a color. For every set of at most $4K$ vertices,
some projection is injective on that set: while two vertices
share a projected string, add a position on which they differ.
Each added position increases the number of distinct strings,
so fewer than $4K$ positions suffice.

Each map uses at most $2^{4K}$ colors. The number of maps
is at most
\begin{equation*}
 (1+\lceil\log_2 n\rceil)^{4K}
                  \le 2^{O(K\log K)}n .
\end{equation*}
The first expression bounds all choices of at most $4K$
positions, allowing repetitions and unused choices. For the
inequality, change the logarithm base and apply the elementary
bound that the term of degree $4K$ in the exponential series
is at most the whole series. The single-vertex case can be
handled directly.
\end{proof}

\subsection{Minimum trees specified by color sets}

The separating maps allow the algorithm to specify a set of labels by
its colors. We compute the least adjusted cost of a tree for each such
specification.

\begin{definition}[Color-specified tree costs]\label{def:color-tree}
Fix two maps $f$ and $g$ from \Cref{lem:color-family}, a set of eligible
labeled vertices, and a nonnegative reward rate $\theta$.
Fix a vertex $x$ and nonempty color sets $A$ and $B$ of the same
size, at most $K$. Consider trees containing $x$ and a set $P$ of
eligible labels that $f$ and $g$ map bijectively onto $A$ and $B$,
respectively. Let $D_x(A,B)$ be the minimum, over such trees and
sets $P$, of the tree cost minus $\theta h(P)$. An infeasible
state has value positive infinity.
\end{definition}

\begin{lemma}[Computing color-specified trees]\label{lem:color-trees}
Fix two color maps, each using at most $2^{4K}$ colors, and a
nonnegative reward rate. For each state of \Cref{def:color-tree},
compute the minimum adjusted cost $D_x(A,B)$ and, when feasible,
a witnessing tree. All states can be computed in
$2^{O(K^2)}n^{O(1)}$ arithmetic operations. With the separating
family of maps, the same bound suffices for all direct tests on
at most $K$ labels and an optional root.
\end{lemma}
\begin{proof}
For singleton color sets, let $v$ range over eligible vertices with
the two prescribed colors and minimize $d(x,v)-\theta h_v$.
For larger sets, let $y$ range over vertices.
Let $(A_1,A_2)$ and $(B_1,B_2)$ range over partitions
of $A$ and $B$ into two nonempty parts, respectively,
with corresponding parts of the same size. Use the recurrence
\begin{equation*}
 D_x(A,B)=
 \min\left\{d(x,y)+D_y(A_1,B_1)+D_y(A_2,B_2)\right\}.
\end{equation*}
The equality follows in two directions. Combining the two
smaller trees and the edge from $x$ to $y$ gives a connected
graph with disjoint credited labels, whose spanning tree is
feasible. Conversely, prune every leaf of a minimum tree
that is neither $x$ nor a designated label. If $x$ is designated or
at least two branches leave $x$, take $y$ to be $x$. Otherwise,
follow the unique initial path from $x$ to the first designated
label or branching vertex, and denote that vertex by $y$. If $y$
is designated, split off the singleton label $y$ from all
remaining designated labels. Otherwise, partition the
branches beyond $y$ into two nonempty groups, each containing
a designated label. The initial path and the two resulting
subtrees give one of the recurrence's choices. The
pseudometric can replace the initial path by direct travel
without increasing cost.

Compute these values in increasing order of color-set
size and store witnessing trees. For fixed maps, the
number of color sets, pairs, and partitions is
$2^{O(K^2)}$. Indeed, each color is a string of at most $4K$ bits,
and every state and transition uses only a constant
number of sets of size at most $K$.

For the direct tests, take reward rate $\alpha$ and use
the same map in both positions. There are two cases.
For a test containing the root, take $x$ to be the root
and permit up to $K$ labeled vertices. For an unrooted
test, guess a heaviest designated label as $x$, exclude
it and all heavier labels from eligibility, and permit
at most $K-1$ further labeled vertices. A nonempty
color set has nonpositive dynamic-programming value
exactly when its tree passes the corresponding
single-scale test. The reward subtracts precisely
the labels counted by $W$, and some map is injective
on every possible designated set by \Cref{lem:color-family}.
\end{proof}

\subsection{Computing the walks with color sets}

In the walk computation, the labels tracked in two consecutive blocks
can be replaced by their colors under a separating map. The
color-specified tree costs give the corresponding attachment costs.

\begin{lemma}[Computing walk offers with colors]\label{lem:color-offers}
Minimum walk offers and their witnesses can be computed in
$2^{O(K^2)}n^{O(1)}$ arithmetic operations, with the exponent on
$n$ independent of $K$. The binary-precision bound for the metric
test is preserved.
\end{lemma}
\begin{proof}
Use every label in the scale as eligible and take reward
rate $b$ from \Cref{def:scale}. Recall the relaxed walk
calculation from \Cref{lem:offer-computation}: attachment labels
must be distinct within each block and within each
pair of consecutive blocks.

At each block boundary choose a map from \Cref{lem:color-family}
that separates the labels in its two adjacent blocks. Empty blocks are
allowed before the first and after the last block.
When processing one block, let $f$ be the already chosen
map for its left boundary and $g$ the map for its right
boundary. Store the $f$-colors in the previous and
current blocks together, and the $g$-colors in the
current block. The first set has at most $4K$ colors
and the second at most $2K$, because each block has
fewer than $2K$ labels. Also store both maps, the
current vertex, and the attachment count.

At an attachment location $y$, choose fresh color sets
$A$ and $B$ disjoint from the corresponding stored
sets. Permit the attachment exactly when $D_y(A,B)$ from
\Cref{lem:color-trees} is negative, as required by \Cref{def:offers}. Pay the current pseudometric distance from
the current vertex to $y$, use $D_y(A,B)$ as the
attachment's adjusted cost, and
add its colors to the stored sets. The number of
stored $g$-colors is the number of labels in the
current block. Once that number reaches $K$, move
$g$ and its set to the first position, choose a new
second map, and initialize its set to empty.
Initially both sets are empty and both maps may be
chosen arbitrarily. After the last attachment, pay the
current pseudometric distance to the prescribed target.
The number of attachments is at most $n$, as in the
relaxed walk calculation of \Cref{lem:offer-computation}.

Every represented walk satisfies the relaxed
distinctness requirements: a repeated label would
repeat its color in the relevant boundary map.
Conversely, every feasible relaxed walk admits
boundary maps that are injective on its adjacent
blocks. Replacing an attachment by a minimum tree
with the same two color sets preserves all color
checks and block boundaries and can only decrease
adjusted cost. Thus this dynamic program has the
same minimum value as the relaxed walk calculation
in \Cref{lem:offer-computation}.

The state uses two maps, two bounded color sets,
a location, and a step number. Their counts give
the claimed arithmetic-operation bound with a
polynomial degree independent of $K$. Witnesses
are recovered by the same stored choices, and
the binary-precision analysis of \Cref{lem:metric-test-runtime}
applies to the same metric values and witnesses.
\end{proof}

\section{Sketch of the 1.93135-approximation}\label{sec:boost-sketch}

The one-purchase argument of \Cref{thm:reduction} balances the
empty and full purchases at $d=\kappa/3$. Increasing $d$ improves
the empty-purchase bound, but one tree can then exceed the budget
at a higher price. We obtain a $1.93135$-approximation by allowing
an exchange between two purchased trees. This appendix sketches
how the exchange works.

For this sketch use the original costs and the guesses
$B=\tau_k(1+\eta)^j$ described before \Cref{lem:integer-costs},
so there is no rounding loss. Keep the compulsory sets $A$ and
pieces of \Cref{def:guess,lem:piece-costs}. Divide
costs and prices by $(1+\eta)B$, so the normalized optimum $C$ lies
in $[1/(1+\eta),1]$. Use the normalized threshold $a=1-d$ with
$d>\kappa/3$. Consider a purchase at price $\mu>0$ with $L_\mu=a$.
Write $w=w_\mu$ for the assigned-growth vector and $\nu=w(A)$ for
its compulsory weight. For a candidate tree $T$, let $I=V(T)\cup A$,
let $\omega=w(I\setminus A)$, and let $\mathcal B$ be half its purchase bill.
Its assigned gain is $g=\omega-\mathcal B$. At a later
price $\lambda\ge\mu$, the budget check asks whether
$L_\lambda-Z_\lambda(I)+\mathcal B\le a$. Call the tree \emph{small}
if $\omega<a$ and \emph{large} if $\omega\ge a$.
Synchronizing ordinary growth at $\mu$ and
$\lambda=(1+u)\mu$ yields the scaling bound
$L_\lambda-Z_\lambda(I)\le(1+u)(a-\omega)$.
The higher-price components contain lower-price components with
at most their funds divided by $1+u$. This balance comparison
persists when charges stop on reaching $I$. At $\mu$, the covered
paid growth is at least $\omega$. Thus a large tree with $g\ge 0$
satisfies the budget check, since $(1+u)(a-\omega)+\mathcal B\le a$
for $\omega\ge a$ and $\mathcal B\le\omega$.

To generate candidate trees, call \Cref{thm:prize} on scaled prizes
$(1+t)w/(1+\eta)$ for a nonnegative \emph{premium} $t$ and run the
second search on each response. In the prize comparison, the premium shifts
the lower bound on $g$ by $t(a-\omega)$ together with compulsory-weight
terms in $\nu$. For small trees, $a-\omega>0$, so the first term
increases with $t$. Conditional on the individual searches failing, $t=0$ yields a
small tree while a high premium leaves only a large tree unresolved.
Bisecting on $t$ either finds a sufficient single tree or brackets
closely spaced premiums $t<t'$. No monotonicity assumption is needed.
In the latter case the responses are a small tree and a large tree,
with vertex sets $I$ and $I'$ after adjoining $A$ to each.
The large response has $\omega'=w(I'\setminus A)\ge a$ and
$g'=\omega'-\mathcal B'<0$, where $\mathcal B'$ is its half-bill.

When the small tree fails the budget check at a violating price
$\lambda=(1+u)\mu>\mu$, the sets $Q$ with $A\subseteq Q\subseteq I$
serve as predictions for vertices of the optimum $O$.
Use prize $w(v)$ on $Q$ and zero elsewhere. Run
the growth rule of \Cref{def:growth} with $r$ as the sole
compulsory vertex and initial
funds proportional to these prizes. Each active nonroot component
shares its unit spending rate among its members in proportion to
their remaining funds. The first candidate is
the pruned growth tree. For the second, apply a graph Steiner tree
approximation~\cite{BGRS} to the root and the vertices with positive
remaining funds when they join the root component. This pairing
adapts the comparison of Ahmadi et al.~\cite[Sections~1.1 and~3]{AH}.
If neither candidate meets the budget check, the resulting estimates
constrain the predicted weight outside $O$ and the load on edges of $O$.

At the violating price, filter $I$ by minimizing
$Z_\lambda(Q)-(1+\theta)w(Q\setminus A)$ over $A\subseteq Q\subseteq I$,
with a small nonnegative $\theta$ depending on $u$. The expression
charges covered paid growth and credits predicted weight. A bottom-up
computation on the laminar paid components (\Cref{lem:growth,def:assigned-growth})
finds a minimizing set $J$. Try both prediction trees for each of $I$
and $J$. If all four fail, their failure bounds and the minimality of
$J$ sharpen the bound on $L_\lambda-Z_\lambda(I)$.

The exchange chooses an intermediate price $\lambda_*=(1+v_*)\mu$
with $v_*>0$ so the small tree is affordable on $[\mu,\lambda_*]$
and the large tree's pruned size reaches $k$. Set $x_*=L_{\lambda_*}-a$.
For $x_*\le0$, switch through the empty purchase. For $x_*>0$, let
$Z=Z_{\lambda_*}(I)$ and $Z'=Z_{\lambda_*}(I')$ be the covered paid
growths and let $\sigma=Z-\mathcal B$ and $\sigma'=Z'-\mathcal B'$
be the savings. If all
prediction trees at $\lambda_*$ fail, the filtering bounds give
\begin{equation*}
  \sigma\ge x_*,\qquad \sigma'>x_*,\qquad
  \sigma(\sigma'-x_*)\ge x_*\mathcal B.
\end{equation*}
Let $o\le Z=\sigma+\mathcal B$ be the paid growth hitting both trees.
Assign each piece $i$ of the large tree its standalone gain $g_i$
(summing to $\sigma'$) and its incremental gain $g_i^-$ outside the
small tree (summing to $\sigma'-o$). The common fraction
$q_i=x_*/\sigma'\in(0,1)$ gives $\sum_i q_i g_i=x_*$ and
\begin{align*}
  \sigma+\sum_i q_i g_i^-
  &=\sigma+\frac{x_*}{\sigma'}(\sigma'-o)\\
  &\ge x_*+\frac{\sigma(\sigma'-x_*)-x_*\mathcal B}{\sigma'}
  \ge x_*.
\end{align*}
At an extreme point of the box $0\le q_i\le1$ subject to these two
fixed gain sums, at most two pieces are fractional. Rounding them
up costs at most two half-bills. Add those selected pieces, remove the
small tree, then add the rest of the large tree. The ordering rule
of \Cref{lem:piece-order} controls the cost between these stages, and
\Cref{lem:transition} gives exactly $k$ vertices.

\end{document}